\pdfoutput=1
\documentclass[fleqn,12pt]{wlscirep}

\usepackage[utf8]{inputenc}
\usepackage[T1]{fontenc}
\usepackage[version=4]{mhchem}
\usepackage[flushleft]{threeparttable}
\usepackage{booktabs}
\usepackage{makecell}
\usepackage{siunitx}
\usepackage{setspace}
\usepackage{array}
\usepackage{silence}
\usepackage{bm}
\usepackage{placeins}
\usepackage{fix-cm}
\usepackage{xurl}
\usepackage{tabularx}
\usepackage{colortbl}
\usepackage{multirow}

\definecolor{tblMint}{RGB}{228,246,232}
\definecolor{tblCream}{RGB}{252,248,224}
\definecolor{tblBlue}{RGB}{231,234,251}
\definecolor{tblPeach}{RGB}{252,238,226}
\definecolor{tblRowHi}{RGB}{240,247,243}
\newcolumntype{Y}{>{\raggedright\arraybackslash}X}
\newcommand{\tblbanner}[3]{\multicolumn{#1}{c}{\cellcolor{#2}\textbf{#3}}}
\DefineSpuriousJournalWord{The}
\DefineJournalException{Journal of Physics: Condensed Matter}{J. Phys.: Condens. Matter}
\DefineJournalException{ACM Transactions on Algorithms}{ACM Trans. Algorithms}
\newcommand{\PreserveBackslash}[1]{\let\temp=\\#1\let\\=\temp}
\newcolumntype{C}[1]{>{\PreserveBackslash\centering}p{#1}}
\newcolumntype{R}[1]{>{\PreserveBackslash\raggedleft}p{#1}}
\newcolumntype{L}[1]{>{\PreserveBackslash\raggedright}p{#1}}


\title{Force-guided flow matching unlocks transition-state kinetics for heterogeneous catalyst discovery}

\author[1]{Wentao Li}
\author[1]{Honghao Chen}
\author[1]{Jiangjie Qiu}
\author[1]{Zemeng Wang}
\author[1]{Yijun Li}
\author[1]{Leyi Zhao}
\author[1,*]{Xiaonan Wang}

\affil[1]{Beijing Key Laboratory of Artificial Intelligence for Advanced Chemical Engineering Materials, State Key Laboratory of Chemical Engineering and Low-Carbon Technology, Department of Chemical Engineering, Tsinghua University, Beijing 100084, P.~R.~China}
\affil[*]{Correspondence: wangxiaonan@tsinghua.edu.cn}

\begin{abstract}
Heterogeneous catalyst discovery depends on activation barriers across thermodynamically exposed facets and competing active sites, yet computational kinetics remains split between slow trajectory searches and fast, structure-free barrier regressors. Here we introduce CatPass, a physics-in-the-loop generative framework trained on CatPass-239k---239,000 periodic climbing-image nudged elastic band (CI-NEB) pathways spanning 3,296 exposed intermetallic facets, four adsorption-site modes, 88 templates, and 55 elements. Extending weight-tied looping from reasoning and structural-biology transformers, CatPass-Unified (13.26M parameters) runs two flow-matching passes through one shared $O(3)$-equivariant ($\ell_{\max}=2$) Flow-DiT backbone, querying a frozen interatomic potential between passes so online forces resolve metallic geometry--energy decoupling---lowering validation median barrier error from 0.335 to 0.106~eV across passes and to 0.050~eV after single-step refinement. By pairing 3D saddle physics with $\sim 100$~ms throughput, CatPass-Unified expands the accuracy--speed Pareto frontier, achieving 0.070~eV four-domain out-of-distribution median error (44.0\% lower MAE and 69.7\% lower MedAE than the best direct predictor), 0.125~eV zero-shot error on external DFT pathways, and 609-fold screening speedup over historical CI-NEB production. Across 64 panels, multi-site CatPass-Unified recovers 90.2\% of lowest-barrier catalysts at a 20\% budget, orders multistep networks ($\rho = 0.926$--0.980), reproduces selected literature DFT rankings, ranks \ce{Ni55Co10Fe35} first among tested oxygen-evolution alloys, and retrieves all three leading methane-cracking catalysts in the Top~50 of 783 candidates ($\rho = +0.850$ across nine tested catalysts).
\end{abstract}

\begin{document}

\flushbottom
\maketitle
\thispagestyle{empty}

% =============================================================================
\section*{Main}
% =============================================================================

Heterogeneous catalyst discovery requires navigating a combinatorial space of alloy compositions, exposed crystallographic facets, and local active-site geometries in which elementary activation barriers govern turnover, selectivity, and stability\cite{eyring1935activated,norskov2009towards}. Because reaction rates vary exponentially with barrier height, identifying active catalysts demands resolving transition states directly at the active site. Linear Br{\o}nsted--Evans--Polanyi (BEP) relations correlate barriers with reaction energies\cite{norskov2002universality}, yet linear trends average over site-specific variations across multimetallic surfaces and can obscure active-site differences or invert candidate rankings. Explicit saddle-point searches---such as climbing-image nudged elastic band (CI-NEB)\cite{henkelman2000climbing}, dimer\cite{henkelman1999dimer}, and quasi-Newton optimization\cite{hermes2022sella}---resolve atomic pathways accurately, but running hundreds of density functional theory (DFT)\cite{hohenberg1964inhomogeneous,kohn1965self} force evaluations per elementary step prohibits dense kinetic exploration across realistic reaction networks.

Artificial intelligence is reshaping catalyst discovery through modular physicochemical representation learning\cite{li2026catai} and multiscale generative design\cite{li2026engineering}, while attacking the elementary kinetic bottleneck along two largely separate fronts. Machine-learning interatomic potentials (MLIPs) and software frameworks---including EquiformerV2\cite{liao2024equiformerv2}, MACE\cite{batatia2022mace}, and the DPA and DeePMD-kit ecosystem\cite{zhang2024dpa2,zhang2026dpa3,li2026dpa4,zeng2025deepmdv3}, alongside large catalysis corpora such as OC20 and OC22\cite{chanussot2021open,tran2023open}---accelerate automated CI-NEB workflows including CatTSunami\cite{wander2025cattsunami} and CaTS\cite{yin2025cats}, yet iterative MLIP path optimization still requires tens of seconds per reaction in production. At the opposite extreme, direct barrier predictors estimate activation energies from reaction graphs, three-dimensional endpoint structures, or reaction-energy descriptors\cite{grambow2020deep,heid2022cgr,vangerwen20243dreact,morandi2026gamenet,verma2026aere}; in our periodic-surface benchmarks, however, direct regressors omit three-dimensional transition-state geometry and incur larger errors across unseen alloys or reaction classes. Generative transition-state (TS) models---trained on molecular reaction datasets such as Transition1x\cite{schreiner2022transition1x}---offer a bridge by mapping reactants and products directly onto 3D saddle structures through diffusion, optimal-transport flow matching, and learned refiners\cite{duan2023accurate,kim2024diffusion,duan2025optimal,luo2026tsdfm,tuo2026flow,xu2026units,darouich2026aefm,darouich2026robust,zeng2026transts,baek2026recurveflow}, recently extending to periodic solids and surfaces in MaterialsSaddles and SaddleFlow\cite{baghishov2026materialssaddles}.

Turning generative TS prediction into a quantitative catalyst-discovery engine requires overcoming a linked pair of physical obstacles. First, kinetic rankings on multimetallic crystals depend jointly on which crystal facets are thermodynamically exposed\cite{yin2025surff} and which local adsorption sites host the lowest barrier: evaluating even exact CI-NEB at only a single site per exposed slab misses nearly a third of top-performing catalysts across multi-site panels. Second, once multi-site reactions on metallic slabs are assembled, coordinate proximity and energetic accuracy decouple sharply: clamped subsurface layers fix periodic registry while steep short-range metal--adsorbate repulsion amplifies sub-angstrom overlaps into multi-electronvolt barrier errors, causing purely geometric generators to misrank active sites (Fig.~\ref{fig:decoupling}a,b).

Weight-tied iterative looping provides a principled architecture to break this decoupling without multiplying parameters. Across language reasoning and structural modeling, reapplying shared layers deepens computation: looped reasoning Transformers\cite{saunshi2025looped,zhu2025looplm}---exemplified by GLM-5.4's gated weight-shared Loop Transformer blocks\cite{zai2026loop}---iterate hidden representations across repeated passes, AlphaFold2 recycles structure-derived representations and pair features through one trunk\cite{jumper2021highly}, and Uni-Mol+ iteratively refines 3D molecular conformations via shared weights\cite{lu2024unimolplus}. On catalytic surfaces, intermediate 3D structures unlock an explicit physical loop: evaluating a draft saddle on an interatomic potential returns atomic forces that directly expose steric clashes invisible in coordinate space alone.

\begin{figure}[tbp]
  \centering
  \includegraphics[width=\linewidth, height=0.69\textheight, keepaspectratio]{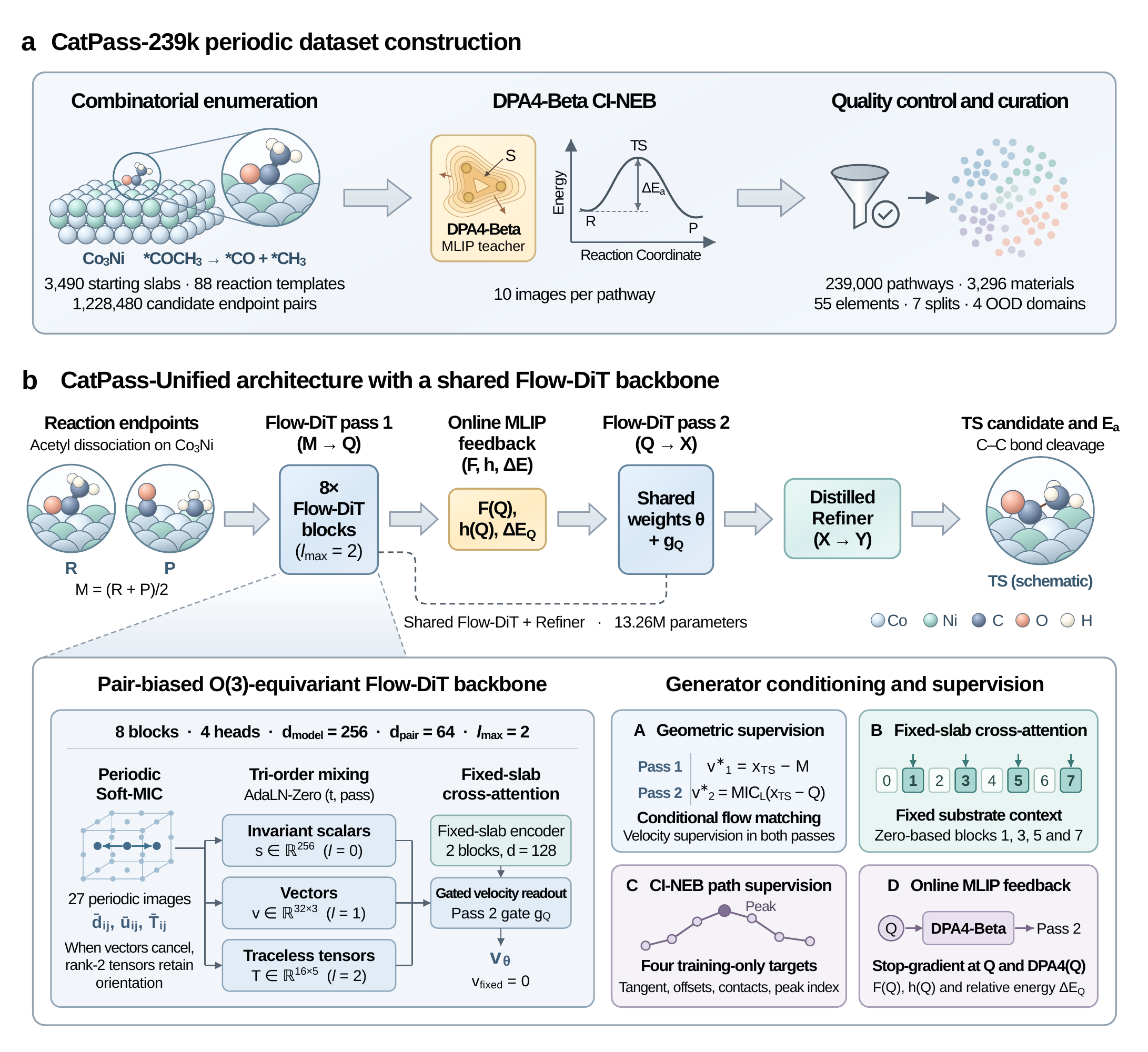}
  \caption{\textbf{CatPass-239k periodic dataset construction and CatPass-Unified force-guided architecture.}
  \textbf{a}, Combinatorial dataset pipeline starting from 3,490 SurFF-selected dominant exposed intermetallic slabs, four adsorption-site modes, and 88 reaction templates (1,228,480 candidate endpoint pairs), followed by 10-image DPA4-Beta CI-NEB searches and physical curation yielding 239,000 pathways across 3,296 materials, 55 elements, seven disjoint splits, and four OOD domains.
  \textbf{b}, CatPass-Unified architecture (13.26M deployed parameters). A shared 8-block pair-biased $O(3)$-equivariant ($\ell_{\max}=2$) Flow-DiT backbone maps the midpoint $M=(R+P)/2$ to a Pass-1 draft $Q$, queries frozen DPA4-Beta online for atomic forces $\mathbf{F}(Q)$, descriptors $\mathbf{h}(Q)$, and relative energy $\Delta E_Q$, and returns the physical features to the same generator for a gated Pass~2 ($Q \to X$) before a single-step distilled $E(3)$ polar-vector Refiner ($X \to Y$). Bottom left: periodic 27-image Soft-MIC, AdaLN-Zero tri-order ($\ell=0,1,2$) mixing, fixed-slab cross-attention, and zero-clamped velocity readout. Bottom right: conditional flow-matching targets across both passes (A), fixed-slab cross-attention at zero-based blocks 1, 3, 5, and 7 (B), four training-only CI-NEB path targets discarded at inference (C), and stop-gradient online MLIP feedback (D).}
  \label{fig:overview}
\end{figure}

Here we introduce CatPass, a physics-in-the-loop generative framework trained on CatPass-239k---239,000 CI-NEB pathways spanning 3,296 thermodynamically exposed intermetallic facets\cite{yin2025surff}, four adsorption-site modes, 88 reaction templates, and 55 elements (Fig.~\ref{fig:overview}a). Our unified 13.26M-parameter model (CatPass-Unified) executes two flow-matching passes through one shared pair-biased $O(3)$-equivariant ($\ell_{\max}=2$) Flow-DiT backbone\cite{lipman2023flow,peebles2023scalable}: Pass~1 maps the midpoint to a draft saddle $Q$, a frozen DPA4-Beta potential returns online atomic forces, local descriptors, and relative energy at $Q$, Pass~2 re-enters the identical weights with this physical feedback to generate $X$, and a single-step $E(3)$-equivariant Refiner\cite{satorras2021n} delivers the refined saddle $Y$ (Fig.~\ref{fig:overview}b). By coupling explicit 3D saddle generation to physical force evaluation, CatPass-Unified opens a generative-accelerated simulation regime that extends the accuracy--speed Pareto frontier between direct scalar regressors and full trajectory searches---cutting four-domain out-of-distribution (OOD) barrier MAE by 44.0\% and MedAE by 69.7\% relative to the strongest direct predictor while running in 105.74~ms per scored reaction on an H800 GPU (609-fold faster than historical RTX~4090 CI-NEB data production for screening throughput, excluding saddle-point and IRC verification) to drive high-recall multi-site catalyst prioritization under tight verification budgets and direct alignment with experimental discovery.

% =============================================================================
\section*{A periodic surface reaction dataset spanning exposed facets and active sites}
% =============================================================================

Reliable kinetic generalization begins with physically grounded dataset construction centered on thermodynamic surface exposure and active-site diversity. Starting from 3,490 binary and multimetallic Materials Project crystals\cite{jain2013commentary}, we applied SurFF\cite{yin2025surff}---a foundation model for intermetallic surface exposure and equilibrium Wulff morphology---to select each crystal's dominant exposed facet (predicted exposed-area fraction $\ge 0.50$, median 0.755 across 3,287 unique strict slabs), yielding 27 physically relevant Miller orientations up to index~2 led by (1,1,0) (50.8\%), (0,0,1), (1,1,2), and (1,1,1) alongside stepped terminations (Fig.~\ref{fig:overview}a).

Because coordination number, surface ensemble composition, and steric environment vary sharply across local motifs on the same facet, evaluating one nominal site conceals the low-barrier active sites governing turnover. On every SurFF-selected slab, we therefore enumerated four initial adsorption-site modes across 88 elementary templates spanning dissociation, surface hydrogen transfer, and desorption: bridge (29.7\%), threefold hollow (28.4\%), fourfold hollow or step-edge (25.7\%, comprising 22.2\% fourfold hollow and 3.5\% step-edge atop), and atop (16.2\%). Across 48,446 multi-proposal surface--reaction groups, changing only the adsorption site on the identical exposed facet shifts the activation barrier by a median of 0.23~eV (mean 0.39~eV, P90 0.99~eV), with 43.5\% shifting by $\ge 0.30$~eV and 29.1\% by $\ge 0.50$~eV. This site sensitivity directly alters catalyst prioritization: across the 52 OOD panels containing at least 30 multi-site catalysts (8,022 material--reaction entries, 18,994 pathways), evaluating even exact CI-NEB at a single randomly selected adsorption site per exposed slab misses 31.4\% of true lowest-barrier decile catalysts (36.8\% of top-three candidates; 21.7\% missed even at a 20\% screening budget, Spearman $\rho = 0.843$, averaged over 1,000 draws; Methods).

\begin{figure}[tbp]
  \centering
  \includegraphics[width=\linewidth, height=0.61\textheight, keepaspectratio]{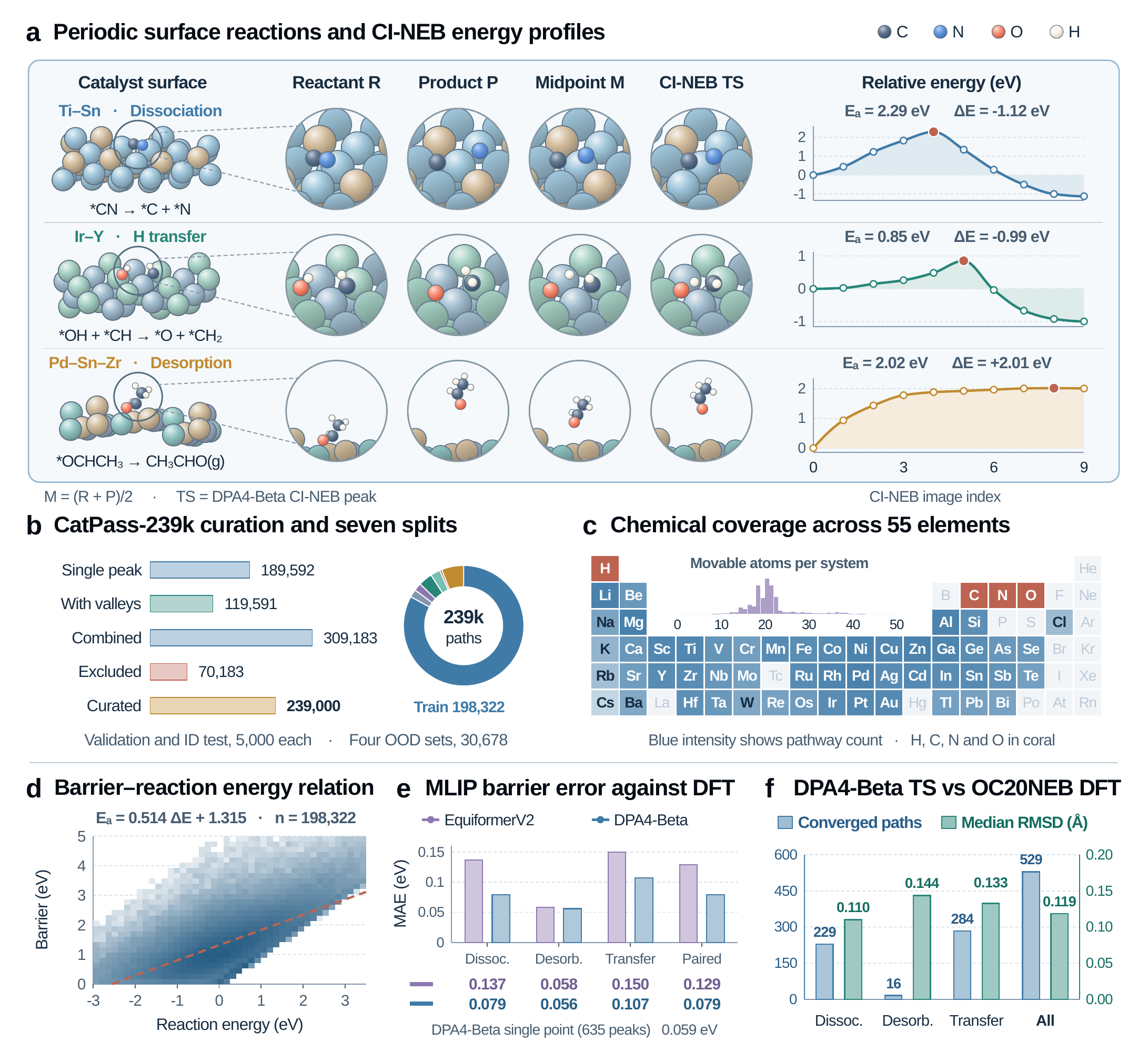}
  \caption{\textbf{CatPass-239k reactions, curation, chemical coverage, barrier spread, and MLIP teacher validation.}
  \textbf{a}, Representative periodic surface reactions from dissociation (\ce{CN^* -> C^* + N^*} on \ce{Ti-Sn}), H~transfer (\ce{OH^* + CH^* -> O^* + CH2^*} on \ce{Ir-Y}), and desorption (\ce{OCHCH3^* -> CH3CHO(g)} on \ce{Pd-Sn-Zr}), showing catalyst slabs, zoomed reactant ($R$), product ($P$), linear midpoint ($M$), and DPA4-Beta CI-NEB transition state (TS) with 10-image energy profiles.
  \textbf{b}, Pathway curation from single-peak (189,592) and shallow-valley (119,591) trajectories minus 70,183 excluded bands to 239,000 curated reactions across seven splits.
  \textbf{c}, Coverage across 55 elements (51 slab elements shaded by pathway count; H, C, N, and O adsorbates in coral) and movable-atom count distribution (8--42 atoms).
  \textbf{d}, Training barrier--reaction energy landscape ($n = 198{,}322$; global BEP line $E_a = 0.514\,\Delta E + 1.315$~eV).
  \textbf{e}, MLIP teacher barrier MAE against DFT CI-NEB across the full 932-path OC20NEB corpus (including barrierless desorptions), comparing each potential's independently converged CI-NEB subset (EquiformerV2/DPA4: dissociation 246/235, desorption 253/241, transfer 282/267; 781 vs.\ 743 total) and the strictly paired 206-path dissociation overlap, plus DPA4-Beta single-point MAE across all 635 scored positive-barrier DFT peaks (0.059~eV).
  \textbf{f}, Converged pathway counts and median periodic adsorbate RMSD of DPA4-Beta CI-NEB teacher peaks against OC20NEB DFT peaks restricted to the 635 scored positive-barrier paths with internal DFT peaks (excluding 291 barrierless/endpoint-peak paths, predominantly desorptions: $n = 529/635$ converged overall [229/261 dissociation, 16/16 desorption, 284/358 transfer], median 0.119~\AA{}).}
  \label{fig:dataset}
\end{figure}

Combinatorial enumeration generated 1,228,480 candidate endpoint pairs and 449,802 force-converged 10-image DPA4-Beta OC20M\cite{li2026dpa4,zeng2025deepmdv3} CI-NEB trajectories. Representative pathways across dissociation (\ce{CN^* -> C^* + N^*} on \ce{Ti-Sn}, $E_a = 2.29$~eV), hydrogen transfer (\ce{OH^* + CH^* -> O^* + CH2^*} on \ce{Ir-Y}, $E_a = 0.85$~eV), and desorption (\ce{OCHCH3^* -> CH3CHO(g)} on \ce{Pd-Sn-Zr}, $E_a = 2.02$~eV) illustrate the geometric divergence between linear midpoints $M=(R+P)/2$ and converged surface saddles (Fig.~\ref{fig:dataset}a). Energy-profile screening first excluded 140,619 force-converged trajectories that exhibited multiple internal maxima, monotonic/barrierless or flat profiles, or valley-bearing profiles whose internal peak did not exceed the reactant energy (9,487 paths), retaining 309,183 unimodal candidates: 189,592 strict single-peak bands and 119,591 eligible shallow-valley pathways. Subsequent physical curation, deduplication, and split-isolation filters removed 70,183 bands (Methods), yielding 239,000 pathways partitioned into seven disjoint splits (Fig.~\ref{fig:dataset}b and Table~\ref{tab:dataset}): training (198,322), in-distribution validation and test sets (5,000 each), and four OOD domains totaling 30,678 pathways across unseen alloy pairs (8,904), unseen H-transfer templates (6,270), unseen dissociation intermediates (14,194), and joint unseen alloys and templates (1,310).

CatPass-239k spans 55 elements (51 slab elements plus H, C, N, and O adsorbates) across systems of 34--106 atoms (mean 86.4; 8--42 movable atoms, mean 19.9; Fig.~\ref{fig:dataset}c) covering dissociation (70.6\%), transfer (21.9\%), and desorption (7.5\%) with a median forward barrier of 1.250~eV in training (1.265~eV overall). A global BEP linear fit ($E_a = 0.514\,\Delta E + 1.315$~eV, $r = 0.701$; Fig.~\ref{fig:dataset}d) leaves 0.474~eV MAE (0.384~eV MedAE), confirming wide kinetic spread beyond thermodynamic reaction energies.

Benchmarking the DPA4-Beta teacher against DFT validates both energetic and structural fidelity (Fig.~\ref{fig:dataset}e,f). Across the full 932-path OC20NEB DFT CI-NEB corpus (including barrierless desorptions)\cite{wander2025cattsunami}, DPA4-Beta achieves lower barrier MAE than EquiformerV2-31M across each model's converged subsets for desorption (0.056 vs.\ 0.058~eV; $n=241$ vs.\ 253), dissociation (0.079 vs.\ 0.137~eV; $n=235$ vs.\ 246), and transfer (0.107 vs.\ 0.150~eV; $n=267$ vs.\ 282), and cuts barrier MAE by 38.6\% on the strictly paired 206-path dissociation intersection (0.079 vs.\ 0.129~eV). Single-point DPA4-Beta evaluation across all 635 scored positive-barrier OC20NEB DFT peaks reaches 0.059~eV MAE (0.047~eV MedAE, mean bias $-0.007$~eV), matching our 46-path internal DFT snapshot (0.059~eV MAE). Re-running full DPA4-Beta CI-NEB on the 635 positive-barrier paths that define an internal DFT transition state (excluding 291 barrierless trajectories where internal saddle geometry is undefined) converges on 529/635 paths and reproduces DFT saddle geometries to 0.119~\AA{} median periodic adsorbate RMSD across all three reaction classes (0.110--0.144~\AA{}; Fig.~\ref{fig:dataset}f).

\begin{table}[tbp]
\centering
\footnotesize
\renewcommand{\arraystretch}{1.20}
\setlength{\tabcolsep}{4.5pt}
\begin{threeparttable}
\caption{\textbf{Composition and forward barrier medians of the CatPass-239k dataset.}}
\label{tab:dataset}
\begin{tabularx}{\textwidth}{l|rrr|r|Y}
\toprule
\multirow{2}{*}{\textbf{Split}} & \multicolumn{3}{c|}{\textbf{Dataset scale}} & \textbf{Barrier} & \multirow{2}{*}{\textbf{Path composition \& evaluation role}} \\
 & Reactions & Materials & Templates & Med.\ $E_a^{\mathrm{fwd}}$ (eV) & \\
\midrule
\tblbanner{6}{tblMint}{In-distribution splits\;\normalfont(\textit{training, model selection, and held-out ID evaluation})} \\
Training & 198,322 & 3,130 & 80 & 1.250 & Strict (138,042; med.\ 1.383~eV) + valley (60,280; 0.946~eV) \\
ID validation & 5,000 & 1,932 & 76 & 1.403 & Strict; in-distribution model selection \\
ID test & 5,000 & 1,879 & 75 & 1.411 & Strict; held-out in-distribution test set \\
\midrule
\tblbanner{6}{tblBlue}{Out-of-distribution generalization domains\;\normalfont(\textit{30,678 held-out reactions across four shift axes})} \\
H-transfer OOD & 6,270 & 2,542 & 2 & 1.187 & Unseen H-transfer templates (templates 5 and 7) \\
Intermediate OOD & 14,194 & 2,932 & 6 & 1.307 & Unseen dissociation intermediates (templates 11--13, 23, 24, 27) \\
Alloy-pair OOD & 8,904 & 166\tnote{a} & 76 & 1.422 & Eight held-out binary alloy element pairs\tnote{a} \\
Joint OOD & 1,310 & 162 & 8 & 1.195 & Joint unseen alloy element pairs and templates \\
\midrule
\rowcolor{tblPeach}
\textbf{CatPass-239k total} & \textbf{239,000} & \textbf{3,296}\tnote{b} & \textbf{88} & \textbf{1.265} & \textbf{55 elements (51 slab + H, C, N, O); mean 86.43 atoms} \\
\bottomrule
\end{tabularx}
\begin{tablenotes}
\footnotesize
\item[a] 166 held-out material IDs spanning 91 unique slab-element sets containing any of \ce{Cu-Ni}, \ce{Fe-Ni}, \ce{Ni-Zn}, \ce{Cu-In}, \ce{In-Pd}, \ce{Cu-Zn}, \ce{Ni-Sb}, or \ce{Cu-Pd}.
\item[b] Constructed from 3,490 SurFF-selected dominant exposed Materials Project slabs\cite{yin2025surff} (predicted exposed-area fraction $\ge 0.50$, 27 Miller orientations across 3,287 strict slabs; 9 additional materials appear in valley training bands) $\times$ 88 templates $\times$ 4 initial site modes.
\end{tablenotes}
\end{threeparttable}
\end{table}

% =============================================================================
\section*{Physics-in-the-loop recycling and refinement resolve geometry--energy decoupling}
% =============================================================================

To navigate this multi-site barrier landscape without falling into coordinate-only steric traps, CatPass adapts the weight-tied looping paradigm of looped reasoning Transformers\cite{zai2026loop,saunshi2025looped,zhu2025looplm}, AlphaFold2 structural recycling\cite{jumper2021highly}, and Uni-Mol+ conformational refinement\cite{lu2024unimolplus} to periodic catalytic surfaces by inserting an online physical oracle directly inside the loop (Fig.~\ref{fig:overview}b and Methods Table~\ref{tab:provenance}). Eight pair-biased $O(3)$-equivariant Flow-DiT blocks ($d_{\mathrm{model}} = 256$, 4 heads, $d_{\mathrm{pair}} = 64$) operate directly in periodic coordinates without center-of-mass subtraction. A 27-image periodic Soft-MIC layer averages distances ($\ell=0$), unit directions ($\ell=1$), and traceless symmetric rank-2 tensors ($\ell=2$), preserving axis orientation even when opposite periodic images cancel; coupled scalar, vector, and tensor streams receive substrate context from a two-block fixed-slab encoder via cross-attention at blocks 1, 3, 5, and 7 while clamping fixed subsurface velocities strictly to zero.

Starting from midpoint $M$, Pass~1 integrates five deterministic flow steps to propose a saddle draft $Q$. Whereas purely neural loops recycle only latent activations or coordinates, CatPass evaluates frozen DPA4-Beta online at $Q$ to obtain atomic forces $\mathbf{F}(Q)$, descriptors $\mathbf{h}(Q)$, and relative energy $\Delta E_Q$, feeding this physical diagnostic back into the identical backbone weights $\theta$ via Pass-2 gate $g_Q$ to generate $X$ (stopping gradients across $Q$ and DPA4($Q$)). Four training-only CI-NEB path heads supervise the local tangent, adjacent-image offsets, transition-state contacts, and peak index before being discarded at inference (11.97M deployed parameters). A three-layer $E(3)$-equivariant polar-vector Refiner (1.29M parameters at width~256) then applies one bounded update $X \to Y$ using local forces and displacement cues, yielding the 13.26M CatPass-Unified model.

\begin{figure}[tbp]
  \centering
  \includegraphics[width=\linewidth, height=0.66\textheight, keepaspectratio]{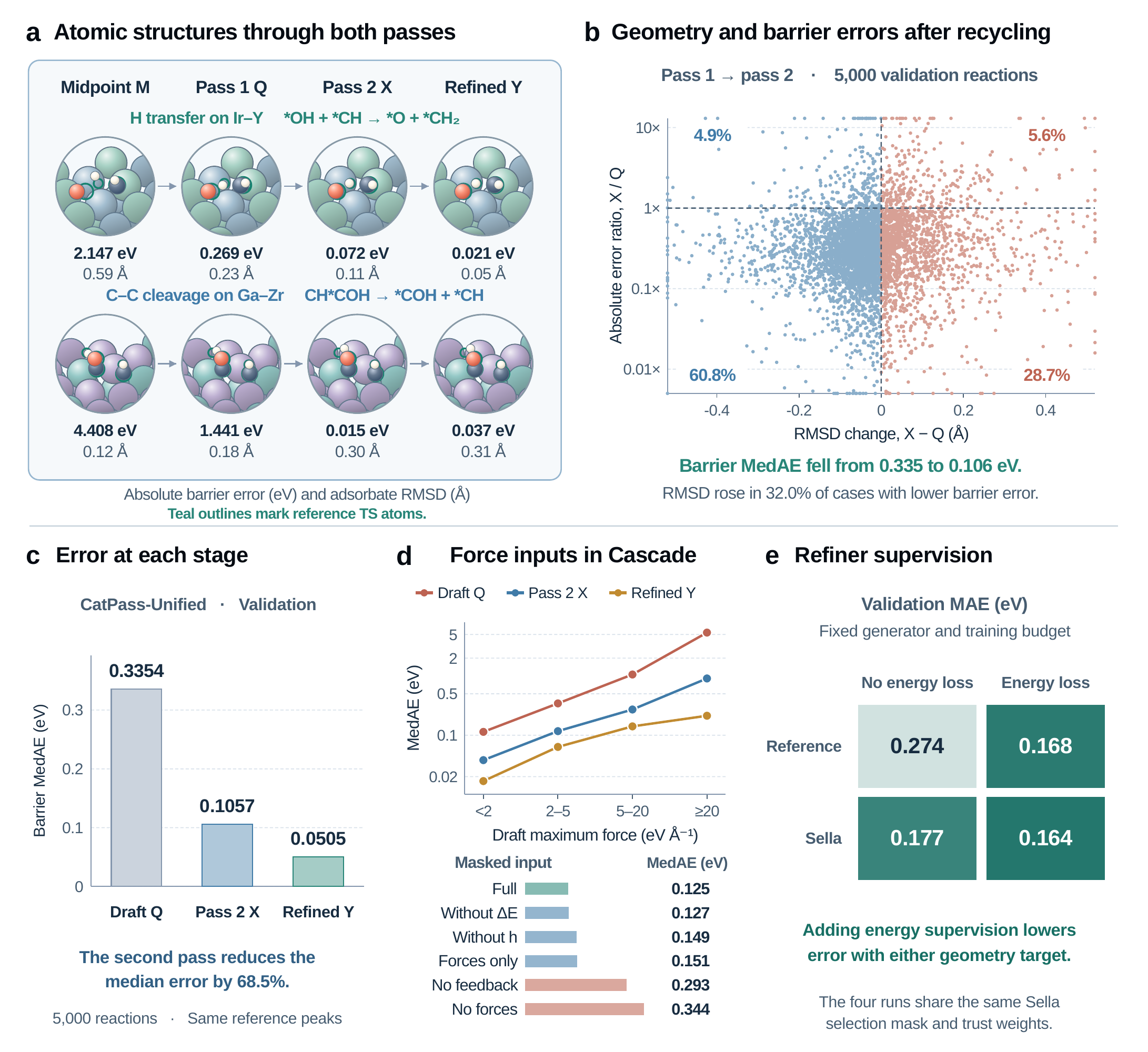}
  \caption{\textbf{Multi-pass atomic trajectories, geometry--energy decoupling, force guidance, and refiner supervision.}
  \textbf{a}, Atomic trajectories through midpoint $M$, Pass~1 ($Q$), Pass~2 ($X$), and refined candidate ($Y$) on \ce{Ir-Y} H~transfer (concordant energy and geometry improvement) and \ce{Ga-Zr} C--C cleavage (barrier error collapses from 4.408 to 0.015~eV while adsorbate RMSD rises from 0.12 to 0.30~\AA{}). Teal outlines mark reference CI-NEB adsorbate atoms.
  \textbf{b}, Joint distribution of adsorbate RMSD change ($X-Q$) and barrier-error ratio ($X/Q$) across 5,000 validation reactions after Pass~2 recycling: barrier MedAE falls from 0.335 to 0.106~eV, while RMSD rises in 32.0\% of barrier-improved pathways (28.7\% of all reactions).
  \textbf{c}, Stage-by-stage CatPass-Unified validation MedAE showing a 68.5\% drop from Pass~1 ($Q$, 0.3354~eV) to Pass~2 ($X$, 0.1057~eV) and a further 52.2\% drop after single-step refinement ($Y$, 0.0505~eV).
  \textbf{d}, Top: barrier MedAE stratified by draft maximum force $F_{\max}(Q)$ on CatPass-Cascade showing 25-fold reduction ($5.39 \to 0.21$~eV) in the $\ge 20$~eV~\AA{}$^{-1}$ clash regime. Bottom: six-way inference-time masking of Pass-2 physics feedback.
  \textbf{e}, Controlled 2$\times$2 Refiner supervision matrix (5 epochs, width 256, identical frozen generator and Sella mask/trust policy) isolating reference versus Sella geometry targets and explicit analytical energy loss (validation MAE in eV; paired 95\% confidence intervals in Supplementary Fig.~\ref{fig:s3}).}
  \label{fig:decoupling}
\end{figure}

Atomic-scale trajectories expose why inserting physical forces inside the loop is decisive on metallic surfaces (Fig.~\ref{fig:decoupling}a). On \ce{Ir-Y} H~transfer (\ce{OH^* + CH^* -> O^* + CH2^*}), Pass~1, Pass~2, and refinement improve geometry and energy together (barrier error $2.147 \to 0.021$~eV; adsorbate RMSD $0.59 \to 0.05$~\AA{}). On \ce{Ga-Zr} C--C cleavage (\ce{CHCOH^* -> COH^* + CH^*}), however, the midpoint $M$ lies just 0.12~\AA{} from the reference saddle yet incurs a 4.408~eV steric barrier error; online force feedback in Pass~2 relieves the metal--adsorbate overlap, collapsing barrier error to 0.015~eV (0.037~eV after refinement) even as adsorbate RMSD moves outward to 0.30~\AA{}. Across all 5,000 validation reactions (Fig.~\ref{fig:decoupling}b), Pass~2 lowers barrier error in 89.5\% of pathways and slashes MedAE by 68.5\% from 0.3354 to 0.1057~eV (P90 $2.166 \to 0.766$~eV), yet coordinate and energetic shifts remain nearly uncorrelated ($\rho = 0.041$), with 32.0\% of barrier improvements increasing adsorbate RMSD. Among the 1,965 tight Pass-1 drafts already within 0.30~\AA{} of the reference peak, 11.3\% (222) still err by $\ge 0.50$~eV; Pass~2 reduces these energetic failures more than twelvefold to 18 (0.92\%).

Controlled ablations isolate the gain from every stage (Fig.~\ref{fig:decoupling}c--e). Single-step refinement halves validation MedAE a second time from 0.1057 to 0.0505~eV (0.1639~eV MAE, 76.9\% $\le 0.20$~eV, 0.332~\AA{} median RMSD, zero $>100$~eV failures, and zero test-time Sella steps; Fig.~\ref{fig:decoupling}c). At a matched 26-epoch generator budget (Supplementary Section~S2.1, Supplementary Fig.~\ref{fig:s2}, and Supplementary Table~\ref{tab:s2}), two-pass geometry-only recycling cuts MedAE from 0.3229 to 0.1760~eV and static endpoint/midpoint MLIP features stay flat at 0.1768~eV, whereas injecting online draft physics at $Q$ drives MedAE down to 0.1173~eV and adding all four path heads reaches 0.1105~eV---halving deployed generator parameters versus untied two-pass weights (11.97M vs.\ 23.59M) with statistically indistinguishable accuracy at epoch~27. High-force stratification confirms that force guidance specifically clears steric clashes ($5.39 \to 0.91 \to 0.21$~eV MedAE when $F_{\max}(Q) \ge 20$~eV~\AA{}$^{-1}$; Fig.~\ref{fig:decoupling}d, top), and inference-time channel masking pinpoints atomic forces as the dominant feedback signal: masking $\Delta E_Q$ barely moves MedAE ($0.125 \to 0.127$~eV), whereas removing forces degrades error nearly threefold to 0.344~eV (Fig.~\ref{fig:decoupling}d, bottom).

Finally, a matched 2$\times$2 Refiner supervision matrix isolates analytical DPA4 energy gradients ($\nabla_{\mathbf{Y}}\tilde{E}(\mathbf{Y}) = -\mathbf{F}(\mathbf{Y})$) from five-step Sella distillation (Fig.~\ref{fig:decoupling}e, Supplementary Figs.~\ref{fig:s3}--\ref{fig:s4}, and Supplementary Tables~\ref{tab:s3}--\ref{tab:s4}). Adding energy supervision to reference geometry delivers the largest MAE drop ($-105.91$~meV, $0.274 \to 0.168$~eV), five-step Sella targets alone contribute $-96.61$~meV ($0.274 \to 0.177$~eV), and combining both yields 0.164~eV MAE (0.050~eV MedAE), retaining a significant gain over completely Sella-free training on both validation ($-4.99$~meV) and all 30,678 OOD pathways ($-3.45$~meV). A matched Refiner capacity sweep further identifies width~256 (1.29M parameters) as the efficiency optimum over widths 128 and 512 (Supplementary Fig.~\ref{fig:s18} and Supplementary Table~\ref{tab:s10}).

% =============================================================================
\section*{Out-of-distribution generalization, Pareto-frontier expansion, and physical verification}
% =============================================================================

\begin{figure}[tbp]
  \centering
  \includegraphics[width=\linewidth, height=0.59\textheight, keepaspectratio]{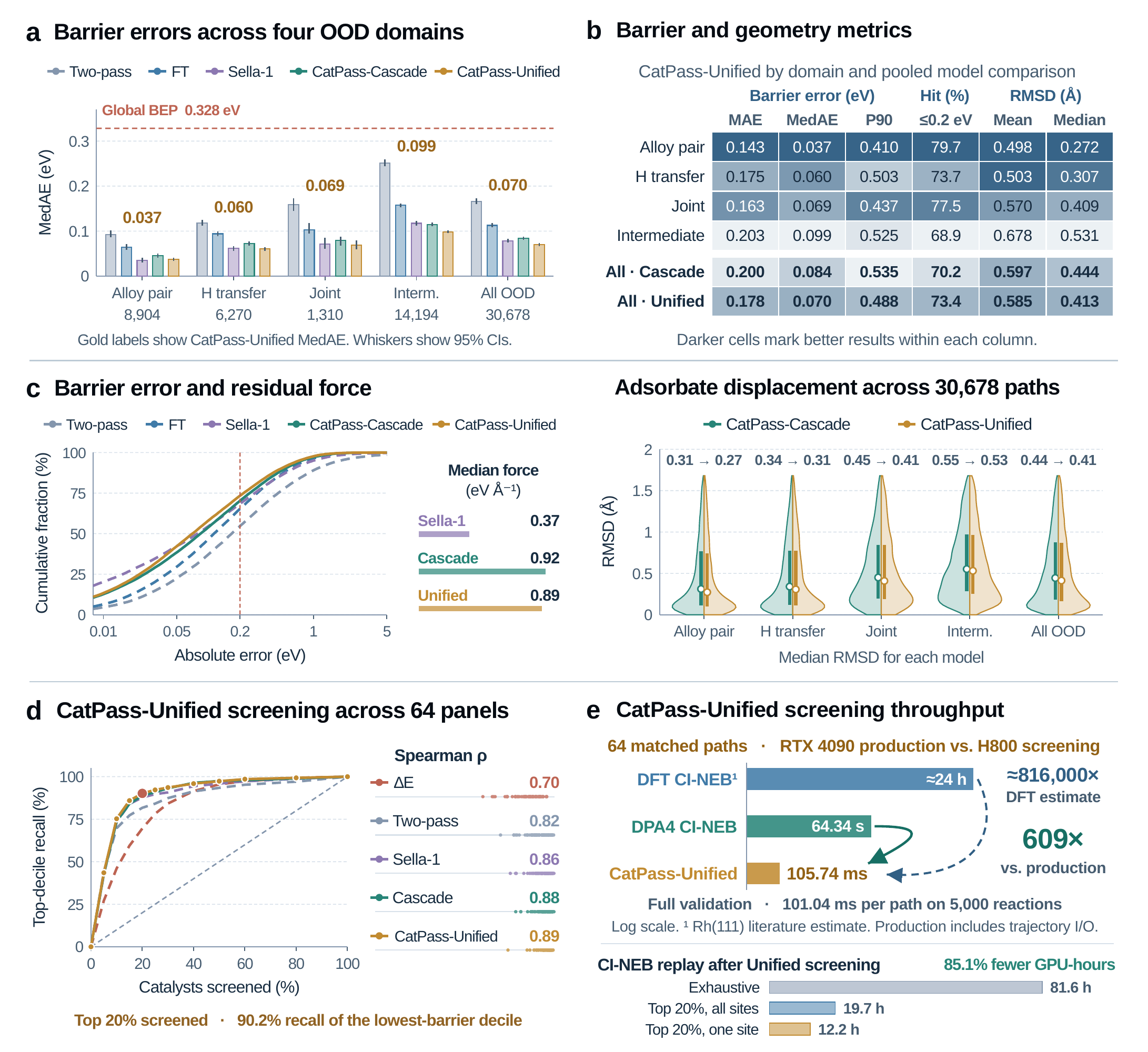}
  \caption{\textbf{Four-domain OOD generalization, site-resolved catalyst screening, and computational acceleration.}
  \textbf{a}, Barrier MedAE across four held-out OOD domains and their union ($n = 30{,}678$) comparing unrefined two-pass generation, fine-tuning (FT), one-step Sella (Sella-1), CatPass-Cascade, and CatPass-Unified against the global BEP baseline (0.328~eV); whiskers show material-clustered 95\% confidence intervals.
  \textbf{b}, Domain-level error and periodic adsorbate RMSD metrics for CatPass-Unified alongside pooled Cascade versus Unified comparisons.
  \textbf{c}, Left: cumulative barrier error curves across 30,678 OOD paths and median residual maximum forces. Right: split-violin periodic adsorbate RMSD distributions showing tighter medians for CatPass-Unified across every OOD domain (pooled $0.44 \to 0.41$~\AA{}).
  \textbf{d}, Screening enrichment curves and per-panel Spearman $\rho$ across 64 OOD catalyst panels (30,118 paths): screening the top 20\% of CatPass-Unified candidates recovers 90.2\% of the lowest-barrier decile ($\rho = 0.890$).
  \textbf{e}, Top: screening throughput across 64 matched first-pass production successes comparing historical RTX~4090 DPA4-Beta CI-NEB production (64.34~s per path, starting from 10 images including trajectory I/O and file finalization) against single-H800 batch-16 CatPass-Unified screening (105.74~ms per path from prepared endpoints and energies, including online features, refinement, and final energy-only scoring while excluding Sella saddle-point and IRC verification; 609$\times$ cross-hardware screening speedup; 101.04~ms per path separately across all 5,000 validation reactions) and the CatTSunami Rh(111) DFT estimate\cite{wander2025cattsunami} ($\approx 24$~h, $\approx 816{,}000\times$ cross-study estimate). Bottom: retrospective CI-NEB replay compute over 9,480 timed OOD paths after CatPass-Unified screening (81.6 to 19.7~GPU-h all-site and 12.2~GPU-h single-site, an 85.1\% reduction).}
  \label{fig:ood}
\end{figure}

Across all 30,678 held-out OOD pathways spanning four chemical shift axes, CatPass-Unified achieves the lowest zero-Sella barrier error in every domain, outperforming global BEP (0.328~eV MedAE) and the 23.93M two-network CatPass-Cascade across all domains as well as one-step Sella on pooled OOD (Fig.~\ref{fig:ood}a--c and Table~\ref{tab:ood}). Error is sharpest on unseen alloy compositions (Alloy-pair OOD: 0.037~eV MedAE, 79.7\% $\le 0.20$~eV), followed by unseen H-transfer templates (0.060~eV), joint unseen alloys and templates (0.069~eV), and unseen dissociation intermediates (0.099~eV). Pooled over all 30,678 OOD reactions, CatPass-Unified lowers MAE from 0.200 to 0.178~eV, MedAE from 0.084 to 0.070~eV, and median adsorbate RMSD from 0.444 to 0.413~\AA{} while lifting the $\le 0.20$~eV hit rate to 73.4\% with zero $>100$~eV failures. On the independent 5,000-reaction held-out in-domain test set, CatPass-Unified closely tracks validation at 0.0535~eV MedAE (0.1748~eV MAE) under $5+5$ evaluations and tightens to 0.0487~eV MedAE at $10+10$ evaluations (Supplementary Fig.~\ref{fig:s6} and Supplementary Table~\ref{tab:s6}).

Across all 64 OOD catalyst panels containing at least 50 distinct materials (30,118 paths; Fig.~\ref{fig:ood}d), ranking unseen alloys by site-minimized predicted barrier lifts panel-weighted Spearman correlation from $\rho = 0.697$ ($\Delta E$) to 0.890 (CatPass-Unified). Screening the top 20\% of ranked alloys recovers 90.2\% of the true lowest-barrier decile (vs.\ 69.5\% for $\Delta E$), and verifying only the single predicted-best site per top-20\% alloy (12.6\% of paths) still captures 87.7\% ($+25.5$ percentage points over $\Delta E$). Crucially, on the 52 multi-site panels, multi-site CatPass-Unified screening ($\rho = 0.920$, 76.3\% top-decile recall at 10\% budget, and 92.2\% at 20\% budget) surpasses even exact single-site CI-NEB ($\rho = 0.843$, 68.6\%, and 78.3\%) without executing a single NEB calculation.

Hardware profiling establishes the practical screening throughput of CatPass (Fig.~\ref{fig:ood}e, Supplementary Fig.~\ref{fig:s7}, and Supplementary Table~\ref{tab:s7}). Across 64 matched first-pass successful production reactions, historical RTX~4090 DPA4-Beta CI-NEB production (starting from 10-image bands including trajectory output and file finalization) averaged 64.34~s per reaction. On one NVIDIA H800 PCIe GPU at batch size~16---combining atom-count batching, DPA4 descriptor reuse, both flow passes, refinement, and energy-only final barrier scoring (excluding Sella saddle-point and IRC verification)---CatPass-Unified runs in 105.74~ms per path (609-fold screening speedup over historical production), with CatPass-Cascade at 106.21~ms (606$\times$) and CatPass-Fast at 71.32~ms (902$\times$), spanning 606--902$\times$ across the CatPass family (reflecting both hardware and screening-vs.-trajectory workflow differences). A cross-study comparison against published Rh(111) DFT CI-NEB ($\approx 24$~h per path, derived from 52~GPU-years across 19,000 NEBs)\cite{wander2025cattsunami} indicates an $\approx 816{,}000$-fold ratio. Separately, across all 5,000 validation reactions on one H800, lossless runtime optimization reduces CatPass-Unified latency to 101.04~ms per path ($|\Delta\mathrm{MAE}| < 10^{-6}$~eV; Supplementary Fig.~\ref{fig:s16}), and retrospective CI-NEB replay over 9,480 timed OOD paths cuts compute by 85.1\% from 81.6 to 12.2~GPU-hours.

\begin{table}[tbp]
\centering
\scriptsize
\renewcommand{\arraystretch}{1.20}
\setlength{\tabcolsep}{3.8pt}
\begin{threeparttable}
\caption{\textbf{Generalization of CatPass models and baselines across CatPass-239k OOD ($n=30{,}678$) and external DFT OC20NEB ($n=635$).}}
\label{tab:ood}
\begin{tabularx}{\textwidth}{Yr|rrr|rrrc}
\toprule
\multirow{2}{*}{\textbf{Benchmark / stratum}} & \multirow{2}{*}{\textbf{$n$}} & \multicolumn{3}{c|}{\textbf{Comparator MedAE (eV)}} & \multicolumn{4}{c}{\textbf{Evaluated model\tnote{c} (eV, \AA{})}} \\
 & & Two-pass & FT/Fast\tnote{a} & Sella-1/Casc.\tnote{b} & MAE & MedAE & $\le 0.2$\,\% & Ads.\ RMSD \\
\midrule
\tblbanner{9}{tblCream}{CatPass-239k OOD endpoint-only baselines\;\normalfont(\textit{n = 30,678 paths; eV})} \\
Constant training median & 30,678 & -- & -- & -- & 0.6472 & 0.5113 & 20.89 & -- \\
Global BEP linear fit & 30,678 & -- & -- & -- & 0.4158 & 0.3283 & 32.11 & -- \\
\midrule
\tblbanner{9}{tblMint}{CatPass-239k four-domain OOD --- CatPass-Unified\;\normalfont(\textit{13.26M; zero $>100$~eV failures; eV, \AA{}})} \\
Alloy-pair OOD & 8,904 & 0.0926 & 0.0642 & 0.0351 & 0.1426 & \textbf{0.0371} & 79.72 & 0.498 / 0.272 \\
H-transfer OOD & 6,270 & 0.1183 & 0.0940 & 0.0614 & 0.1751 & \textbf{0.0603} & 73.75 & 0.503 / 0.307 \\
Joint OOD & 1,310 & 0.1591 & 0.1032 & 0.0712 & 0.1627 & \textbf{0.0689} & 77.48 & 0.570 / 0.409 \\
Intermediate OOD & 14,194 & 0.2515 & 0.1572 & 0.1174 & 0.2035 & \textbf{0.0986} & 68.94 & 0.678 / 0.531 \\
\rowcolor{tblRowHi}
\textbf{All OOD (CatPass-Unified)} & \textbf{30,678} & 0.1661 & 0.1128 & 0.0788 & \textbf{0.1783} & \textbf{0.0703} & \textbf{73.41} & \textbf{0.585 / 0.413} \\
\midrule
\tblbanner{9}{tblBlue}{CatPass-239k four-domain OOD --- CatPass-Cascade\;\normalfont(\textit{23.93M; zero $>100$~eV failures; eV, \AA{}})} \\
Alloy-pair OOD & 8,904 & -- & -- & -- & 0.1606 & 0.0452 & 76.90 & 0.511 / 0.311 \\
H-transfer OOD & 6,270 & -- & -- & -- & 0.1928 & 0.0724 & 70.96 & 0.507 / 0.340 \\
Joint OOD & 1,310 & -- & -- & -- & 0.1777 & 0.0790 & 75.04 & 0.581 / 0.450 \\
Intermediate OOD & 14,194 & -- & -- & -- & 0.2290 & 0.1149 & 65.31 & 0.692 / 0.552 \\
All OOD (CatPass-Cascade) & 30,678 & -- & -- & -- & 0.1996 & 0.0840 & 70.24 & 0.597 / 0.444 \\
\midrule
\tblbanner{9}{tblPeach}{External DFT OC20NEB zero-shot transfer\;\normalfont(\textit{n = 635 scored positive-barrier paths; eV, \AA{}})} \\
OC20NEB: Dissociation & 261 & 0.1694 & 0.1500 & 0.1015 & 0.2215 & 0.1065 & 67.05 & 0.558 / 0.403 \\
OC20NEB: Transfer & 358 & 0.3287 & 0.2434 & 0.1790 & 0.3502 & \textbf{0.1439} & 56.42 & 0.793 / 0.596 \\
OC20NEB: Desorption & 16 & 0.1488 & 0.0984 & 0.0797 & 0.1969 & \textbf{0.0712} & 93.75 & 0.431 / 0.348 \\
OC20NEB: Seen pair & 92 & 0.1859 & 0.1238 & 0.0871 & 0.2331 & 0.0966 & 68.48 & 0.607 / 0.367 \\
OC20NEB: New pair & 75 & 0.2410 & 0.2071 & 0.1408 & 0.2530 & \textbf{0.1354} & 68.00 & 0.745 / 0.535 \\
OC20NEB: Unseen material (431) & 468 & 0.2570 & 0.2067 & 0.1472 & 0.3118 & \textbf{0.1271} & 59.40 & 0.694 / 0.490 \\
All OC20NEB (CatPass-Cascade) & 635 & -- & -- & -- & 0.3157 & 0.1373 & 58.11 & 0.703 / 0.527 \\
\rowcolor{tblRowHi}
\textbf{All OC20NEB (CatPass-Unified)} & \textbf{635} & 0.2368 & 0.1960 & 0.1373 & \textbf{0.2934} & \textbf{0.1250} & \textbf{61.73} & \textbf{0.687 / 0.481} \\
\bottomrule
\end{tabularx}
\begin{tablenotes}
\scriptsize
\item[a] MedAE (eV) of fine-tuned cascade (FT) on CatPass-239k OOD splits and CatPass-Fast on external DFT OC20NEB.
\item[b] MedAE (eV) of one-step Sella (Sella-1) on CatPass-239k OOD splits and CatPass-Cascade on external DFT OC20NEB.
\item[c] Rightmost four columns report endpoint baselines in block~1, CatPass-Unified in blocks~2 and~4 (except the CatPass-Cascade summary row), and CatPass-Cascade in block~3; Ads.\ RMSD gives mean / median exact ASE minimum-image periodic adsorbate RMSD.
\end{tablenotes}
\end{threeparttable}
\end{table}

\begin{figure}[tbp]
  \centering
  \includegraphics[width=\linewidth, height=0.65\textheight, keepaspectratio]{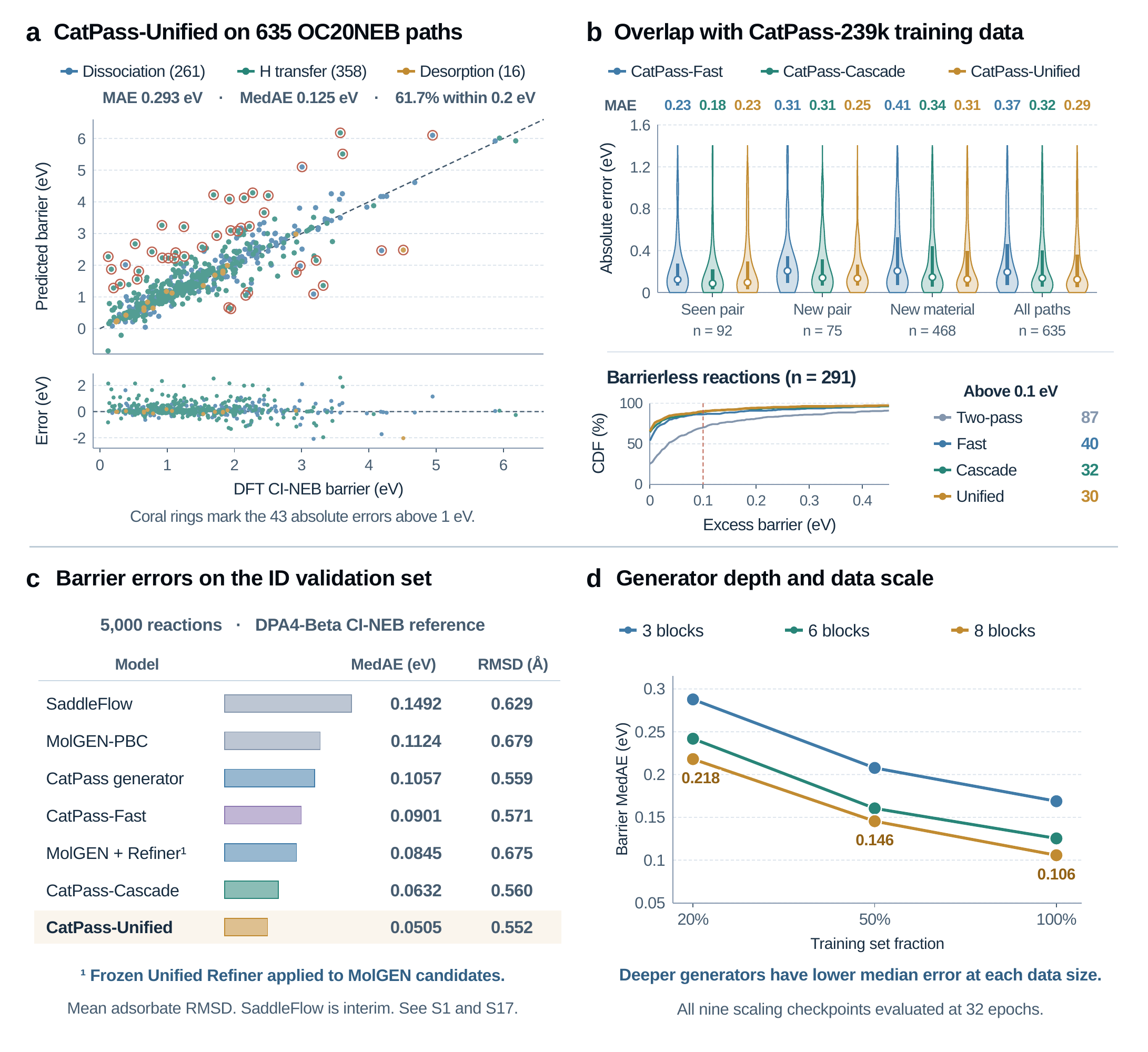}
  \caption{\textbf{External DFT OC20NEB transfer, periodic-surface model comparison, and generator depth--data scaling.}
  \textbf{a}, Parity plot and signed residual strip ($[E_{\mathrm{DPA4}}(\mathbf{Y}) - E_{\mathrm{DPA4}}(\mathbf{R})] - E_a^{\mathrm{DFT}}$) for CatPass-Unified across 635 scored DFT OC20NEB pathways (MAE 0.293~eV, MedAE 0.125~eV, 61.7\% within 0.20~eV; coral rings mark the 43 absolute errors $>1$~eV).
  \textbf{b}, Top: error distributions comparing CatPass-Fast, CatPass-Cascade, and CatPass-Unified stratified by training overlap (seen pair $n=92$, new pair $n=75$, unseen material $n=468$ across 431 surfaces, and all 635 paths). Bottom: excess-barrier CDF across 291 barrierless DFT paths showing excess barriers $>0.10$~eV falling from 87 (two-pass) to 30 (CatPass-Unified).
  \textbf{c}, Validation barrier MedAE and mean adsorbate RMSD across representative periodic-surface generative models on 5,000 validation reactions, including interim SaddleFlow (epoch~90), completed MolGEN-PBC, zero-shot transfer of the frozen CatPass-Unified Refiner to MolGEN-PBC candidates (MolGEN + Refiner), and the CatPass family (full 12-model benchmark and OOD Refiner transfer in Supplementary Figs.~\ref{fig:s1} and~\ref{fig:s17}, and Supplementary Tables~\ref{tab:s1} and~\ref{tab:s10}).
  \textbf{d}, Generator validation MedAE (unrefined Pass-2 output $X$, 32 epochs) across backbone depths (3, 6, and 8 Flow-DiT blocks) and nested training-set fractions (20\%, 50\%, and 100\%, corresponding to 39,664, 99,161, and 198,322 pathways; fixed-update control in Supplementary Fig.~\ref{fig:s5}).}
  \label{fig:scaling}
\end{figure}

Having established internal OOD generalization, multi-site enrichment, and screening acceleration on CatPass-239k, we next evaluated external DFT transfer, cross-paradigm Pareto positioning, scaling, and physical saddle fidelity (Fig.~\ref{fig:scaling}). Zero-shot validation against independent DFT transition states from OC20NEB\cite{wander2025cattsunami} (635 scored positive-barrier and 291 barrierless paths; Fig.~\ref{fig:scaling}a,b and Table~\ref{tab:ood}) confirms external transfer: CatPass-Unified achieves 0.293~eV MAE, 0.125~eV MedAE, 61.7\% within 0.20~eV, and 0.481~\AA{} median adsorbate RMSD with zero $>100$~eV failures, improving all three metrics over CatPass-Cascade (0.316~eV MAE, 0.137~eV MedAE, 58.1\%) with 44.6\% fewer parameters. Across 431 entirely unseen OC20NEB materials ($n=468$), CatPass-Unified maintains 0.127~eV MedAE, while cutting excess barriers $>0.10$~eV on the 291 barrierless DFT trajectories from 87 (unrefined two-pass) to 30.

Comparing CatPass-Unified across both generative and direct-prediction paradigms shows how generative-accelerated simulation expands the accuracy--speed Pareto frontier of computational catalysis. Among 12 periodic-surface generative architectures evaluated on the 5,000-reaction validation set (Fig.~\ref{fig:scaling}c, Supplementary Figs.~\ref{fig:s1} and~\ref{fig:s13}--\ref{fig:s15}, and Supplementary Table~\ref{tab:s1}; six external generators are reported at interim checkpoints spanning 45--90 epochs), CatPass-Unified is the unique joint accuracy Pareto optimum across the evaluated checkpoints (0.0505~eV MedAE, 0.3323~\AA{} median RMSD, 13.26M parameters), outperforming completed MolGEN-PBC\cite{tuo2026flow} (0.1124~eV, 0.4714~\AA{}) and UMA-backed SaddleFlow\cite{baghishov2026materialssaddles} (interim epoch~90: 0.1492~eV, 291.62M parameters---22-fold larger). Transferring our frozen Unified Refiner zero-shot to MolGEN-PBC cuts its validation MedAE to 0.0845~eV and pooled OOD MAE by 25.1\% ($0.3573 \to 0.2676$~eV; Supplementary Fig.~\ref{fig:s17}), yet with the identical frozen Refiner CatPass-Unified still maintains 33.4\% lower OOD MAE (0.1783 vs.\ 0.2676~eV), proving complementary gains from force-guided recycling and refinement.

Benchmarking against six periodic-adapted direct barrier predictors trained on the identical 198,322 reactions---EquiReact-M\cite{vangerwen20243dreact}, Chemprop-CGR\cite{heid2022cgr}, Grambow D-MPNN\cite{grambow2020deep}, GAME-Net-UQ\cite{morandi2026gamenet}, AE-RE CatBoost\cite{verma2026aere,prokhorenkova2018catboost}, and Graph Transformer~S\cite{ying2021graphormer}---demonstrates the practical value of generating and scoring explicit physics-grounded 3D transition states (Supplementary Section~S5, Supplementary Figs.~\ref{fig:s10}--\ref{fig:s12}, and Supplementary Table~\ref{tab:s9}). Here we compare complete inference workflows with different access to MLIP-derived information: CatPass-Unified queries frozen DPA4-Beta for online feedback and barrier scoring, whereas the five neural direct predictors consume endpoint geometry and topology alone and AE-RE CatBoost additionally receives the DPA4-Beta reaction energy. Relative to the strongest direct regressor on each split, CatPass-Unified lowers held-out ID test MAE by 35.3\% (0.2703 to 0.1748~eV vs.\ Graph Transformer~S) and MedAE by 69.5\% (0.1755 to 0.0535~eV), and widens that advantage under chemical and compositional shift across all 30,678 OOD reactions, cutting MAE by 44.0\% (0.3184 to 0.1783~eV vs.\ Chemprop-CGR) and MedAE by 69.7\% (0.2317 to 0.0703~eV; up to 47.9\% MAE reduction on Joint OOD) while lifting the $\le 0.20$~eV hit rate by 28.9 percentage points (44.5\% to 73.4\%). Viewed across computational regimes on the matched 64-path H800 panel (Supplementary Sections~S5.3 and~S6.2), direct predictors run in 0.39--0.47~ms per barrier (Chemprop-CGR and Graph Transformer~S) but sacrifice structural interpretability and OOD precision (0.176--0.207~eV validation MedAE), whereas explicit path searches require 64.34~s (historical RTX~4090 CI-NEB production) or $\approx 24$~h (cross-study DFT CI-NEB). By operating at 71.32--105.74~ms per scored reaction (CatPass-Fast to CatPass-Unified), generative-accelerated simulation occupies a newly expanded Pareto frontier---uniting screening-scale throughput, explicit physical saddle candidates, and near-CI-NEB energetic accuracy.

Finally, both scaling behavior and physical saddle verification support broad deployment. Across backbone depths (3, 6, and 8 Flow-DiT blocks) and nested training fractions (20\%, 50\%, and 100\% at 32 epochs), deeper shared backbones monotonically lower unrefined Pass-2 MedAE at every data scale, dropping for the 8-block model from 0.218 to 0.146 and 0.106~eV (Fig.~\ref{fig:scaling}d; fixed-update control in Supplementary Fig.~\ref{fig:s5}). In mass-weighted Hessian and bidirectional intrinsic reaction coordinate (IRC) audits across 120 stratified pathways on DPA4-Beta (Supplementary Section~S4 and Supplementary Figs.~\ref{fig:s8}--\ref{fig:s9}), CatPass-Unified candidates refined with $\le 20$ local Sella steps yield 83/120 (69.2\%) verified first-order saddles, 71/120 (85.5\% of verified saddles) matching the target bond-motion eigenvector, and 56/120 bidirectional IRC matches to target reactant--product connectivity (37/60 dissociations, 19/60 transfers), closely tracking archived CI-NEB peaks (53/120).

% =============================================================================
\section*{Unseen-alloy catalyst screening and multistep reaction networks}
% =============================================================================

\begin{figure}[tbp]
  \centering
  \includegraphics[width=\linewidth, height=0.69\textheight, keepaspectratio]{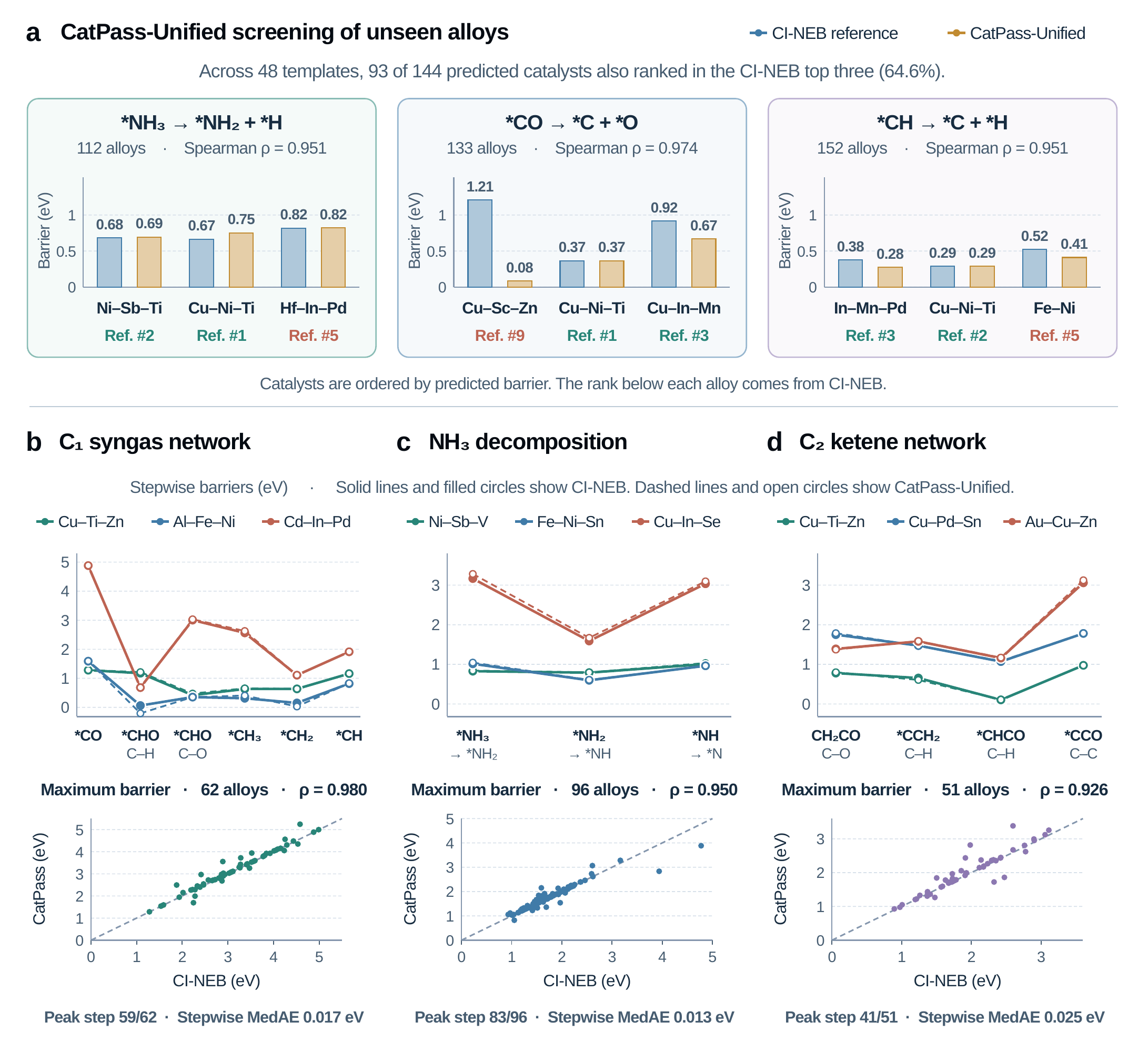}
  \caption{\textbf{Top-3 unseen-alloy prioritization and multistep reaction-network ranking with CatPass-Unified.}
  \textbf{a}, Top three predicted unseen-alloy catalysts versus CI-NEB barriers across ammonia activation (\ce{NH3^* -> NH2^* + H^*}, 112 alloys, $\rho = 0.951$), CO dissociation (\ce{CO^* -> C^* + O^*}, 133 alloys, $\rho = 0.974$), and methylidyne dehydrogenation (\ce{CH^* -> C^* + H^*}, 152 alloys, $\rho = 0.951$). Across all 48 eligible templates, 93 of 144 top-3 predictions (64.6\%) match the CI-NEB top three.
  \textbf{b}--\textbf{d}, Stepwise site-minimized barrier profiles for three representative alloys (top; solid lines, CI-NEB; dashed lines, CatPass-Unified) and all-alloy maximum-barrier parity plots (bottom) across three complete multistep networks: 6-step \ce{C1} syngas (62 alloys, $\rho = 0.980$, peak step 59/62, MedAE 0.017~eV; \textbf{b}), 3-step \ce{NH3} decomposition (96 alloys, $\rho = 0.950$, peak step 83/96, MedAE 0.013~eV; \textbf{c}), and 4-step \ce{C2} ketene (51 alloys, $\rho = 0.926$, peak step 41/51, MedAE 0.025~eV; \textbf{d}).}
  \label{fig:networks}
\end{figure}

\begin{figure}[tbp]
  \centering
  \includegraphics[width=\linewidth, height=0.69\textheight, keepaspectratio]{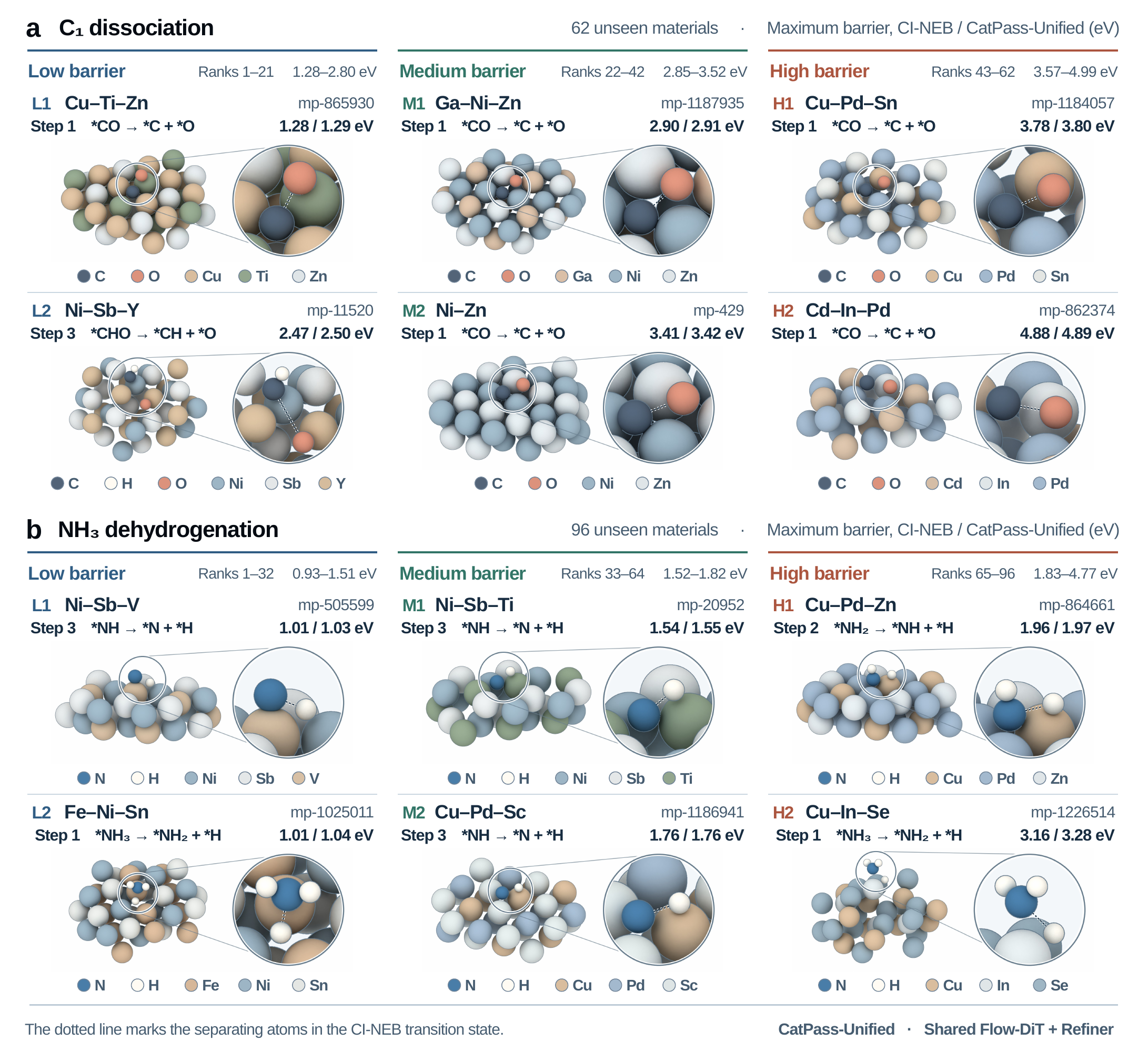}
  \caption{\textbf{Atomic-scale transition-state structures across low-, medium-, and high-barrier unseen multimetallic catalysts.}
  \textbf{a}, Six representative unseen alloys spanning low (ranks 1--21, 1.28--2.80~eV), medium (ranks 22--42, 2.85--3.52~eV), and high (ranks 43--62, 3.57--4.99~eV) maximum-barrier tiers in the 62-alloy \ce{C1} dissociation cohort, showing CI-NEB reference transition states with magnified active-site insets (dotted lines mark separating atoms) and CI-NEB / CatPass-Unified maximum barriers: \ce{Cu-Ti-Zn} (L1, 1.28 / 1.29~eV), \ce{Ni-Sb-Y} (L2, bottleneck shifted to \ce{CHO^* -> CH^* + O^*}, 2.47 / 2.50~eV), \ce{Ga-Ni-Zn} (M1, 2.90 / 2.91~eV), \ce{Ni-Zn} (M2, 3.41 / 3.42~eV), \ce{Cu-Pd-Sn} (H1, 3.78 / 3.80~eV), and \ce{Cd-In-Pd} (H2, 4.88 / 4.89~eV).
  \textbf{b}, Six representative unseen alloys spanning low (ranks 1--32, 0.93--1.51~eV), medium (ranks 33--64, 1.52--1.82~eV), and high (ranks 65--96, 1.83--4.77~eV) maximum-barrier tiers in the 96-alloy \ce{NH3} dehydrogenation cohort: \ce{Ni-Sb-V} (L1, Step~3, 1.01 / 1.03~eV), \ce{Fe-Ni-Sn} (L2, Step~1, 1.01 / 1.04~eV), \ce{Ni-Sb-Ti} (M1, Step~3, 1.54 / 1.55~eV), \ce{Cu-Pd-Sc} (M2, Step~3, 1.76 / 1.76~eV), \ce{Cu-Pd-Zn} (H1, Step~2, 1.96 / 1.97~eV), and \ce{Cu-In-Se} (H2, Step~1, 3.16 / 3.28~eV).}
  \label{fig:structures}
\end{figure}

Deploying CatPass-Unified across the Alloy-pair OOD split delivers top-catalyst recovery, complete multistep network ordering, and atomic-scale structural fidelity without running CI-NEB (Figs.~\ref{fig:networks} and~\ref{fig:structures}). Across all 48 reaction templates containing at least 50 unseen alloys, CatPass-Unified places 93 of 144 predicted top-3 catalysts (64.6\%) inside the true CI-NEB top three (vs.\ 58.3\% for CatPass-Cascade), including exact $[1,2,3]$ ordered recovery on five templates. Three industrially central bond-cleavage panels highlight this precision (Fig.~\ref{fig:networks}a): on \ce{NH3^* -> NH2^* + H^*} (112 unseen alloys, $\rho = 0.951$), CatPass-Unified recovers true \#1 \ce{Cu-Ni-Ti} and \#2 \ce{Ni-Sb-Ti}; on \ce{CO^* -> C^* + O^*} (133 alloys, $\rho = 0.974$), it selects true \#1 \ce{Cu-Ni-Ti} (0.37 vs.\ 0.37~eV) and \#3 \ce{Cu-In-Mn}; and on \ce{CH^* -> C^* + H^*} (152 alloys, $\rho = 0.951$), it identifies true \#2 \ce{Cu-Ni-Ti} (0.29 vs.\ 0.29~eV) and \#3 \ce{In-Mn-Pd}.

Because catalytic turnover depends on balancing barriers across full pathways, we evaluated site-minimized maximum barriers $B_m = \max_k[\min_s E_a(m,k,s)]$ across three multistep networks on unseen alloys (Fig.~\ref{fig:networks}b--d). On the 6-step \ce{C1} syngas network (62 alloys; Fig.~\ref{fig:networks}b), CatPass-Unified orders $B_m$ at $\rho = 0.980$, identifies the highest-barrier step on 59/62 alloys, and achieves 0.017~eV stepwise MedAE across \ce{Cu-Ti-Zn} (1.28 vs.\ 1.29~eV) to \ce{Cd-In-Pd} (4.88 vs.\ 4.89~eV). On 3-step \ce{NH3} decomposition (96 alloys; Fig.~\ref{fig:networks}c), where the bottleneck shifts frequently across compositions, it achieves $\rho = 0.950$, 83/96 peak-step accuracy, and 0.013~eV MedAE, cleanly separating low-barrier \ce{Ni-Sb-V} and \ce{Fe-Ni-Sn} from high-barrier \ce{Cu-In-Se}. On the 4-step \ce{C2} ketene network (51 alloys; Fig.~\ref{fig:networks}d), it attains $\rho = 0.926$, 41/51 peak-step accuracy, and 0.025~eV MedAE.

Atomic-scale saddle structures across low-, medium-, and high-barrier tiers link these rankings directly to active-site chemistry (Fig.~\ref{fig:structures}). Across six \ce{C1} exemplars spanning 1.28 to 4.89~eV (Fig.~\ref{fig:structures}a), CatPass-Unified matches maximum barriers within 0.01--0.03~eV, capturing oxophilic stabilization of C--O scission on \ce{Cu-Ti-Zn} and the bottleneck shift to \ce{CHO^* -> CH^* + O^*} on \ce{Ni-Sb-Y}. Across \ce{NH3} dehydrogenation (Fig.~\ref{fig:structures}b), it resolves all three bottleneck regimes: Step~3 (\ce{NH^* -> N^* + H^*}) on \ce{Ni-Sb-V}, \ce{Ni-Sb-Ti}, and \ce{Cu-Pd-Sc}; Step~2 (\ce{NH2^* -> NH^* + H^*}) on \ce{Cu-Pd-Zn}; and Step~1 (\ce{NH3^* -> NH2^* + H^*}) on \ce{Fe-Ni-Sn} and \ce{Cu-In-Se}.

% =============================================================================
\section*{From elementary-step validation to large-scale experimental catalyst screening}
% =============================================================================

\begin{figure}[tbp]
  \centering
  \includegraphics[width=\linewidth, height=0.64\textheight, keepaspectratio]{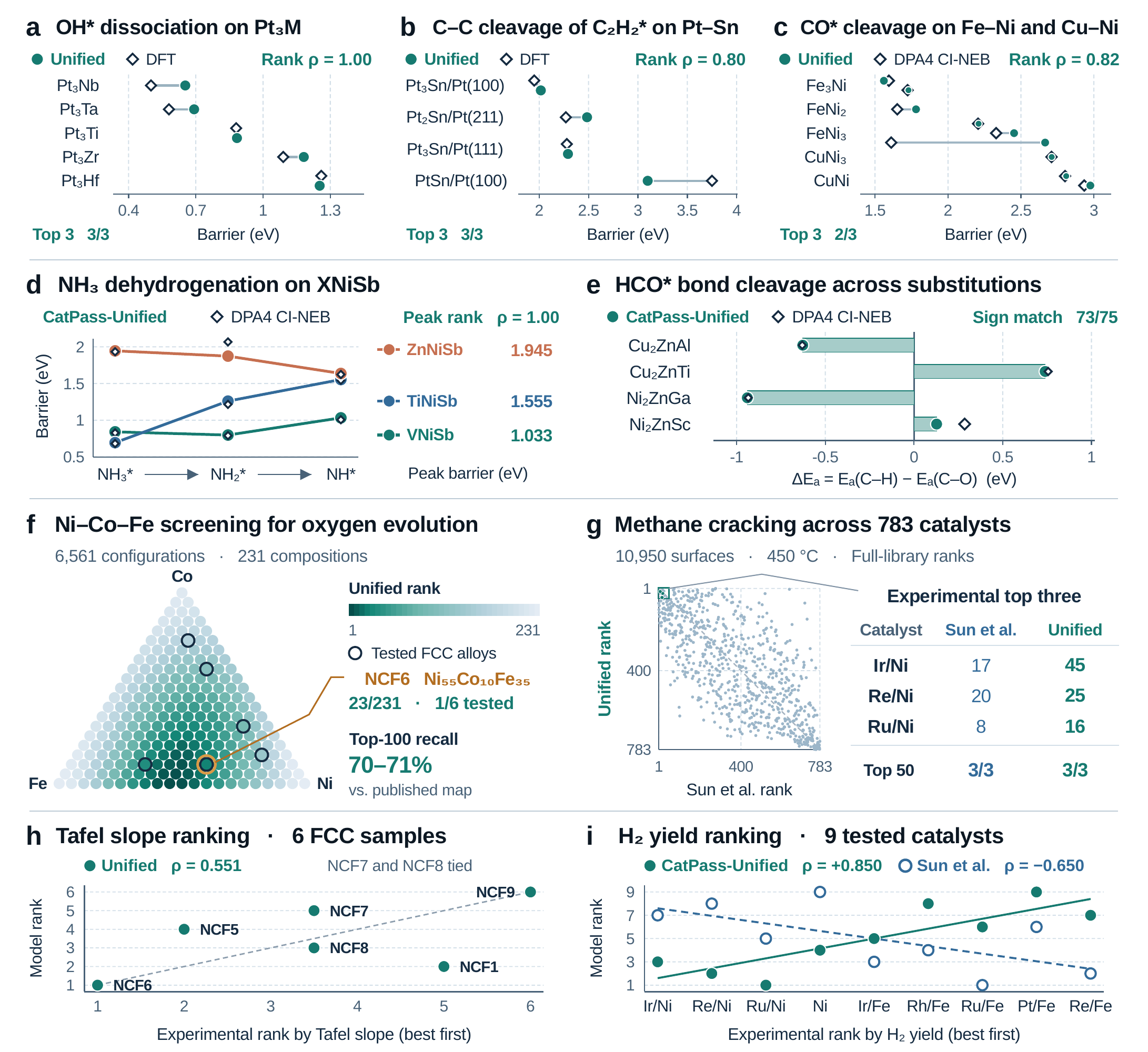}
  \caption{\textbf{CatPass-Unified rankings from elementary steps to large-scale experimental catalyst libraries.}
  \textbf{a},\,\textbf{b}, Zero-shot CatPass-Unified barriers (built-in Refiner, no Sella) versus literature DFT for \ce{OH^*} dissociation on \ce{Pt3M}(111) (Akpe et~al.\cite{akpe2025pt3m}; \textbf{a}) and \ce{C2H2^*} C--C cleavage on four \ce{Pt-Sn} surface-alloy models (Fricke et~al.\cite{fricke2023ptsn}; \textbf{b}), representing two examples from 14 evaluated literature reaction steps (complete 14-step census in Supplementary Table~\ref{tab:s11}).
  \textbf{c}, Site-minimized \ce{CO^*} cleavage across nine unseen \ce{Fe-Ni} and \ce{Cu-Ni} polymorphs versus DPA4-Beta CI-NEB (including the retained \ce{FeNi3} outlier).
  \textbf{d}, Successive N--H barriers across \ce{XNiSb} ($F\bar{4}3m$) phases (peak rank $\rho = 1.00$; excluding \ce{N2} recombination and desorption).
  \textbf{e}, Formyl selectivity shift $\Delta E_a = E_a(\text{C--H}) - E_a(\text{C--O})$ across \ce{Al -> Ti} and \ce{Ga -> Sc} substitutions (preferred-channel sign matches CI-NEB on 73/75 alloys within 10~meV initial-energy mismatch).
  \textbf{f},\,\textbf{h}, Ternary \ce{Ni-Co-Fe} oxygen-evolution screen aggregating 6,561 FCC(111) \ce{OH^*} barriers across 231 compositions at 300~K (\textbf{f}, vs.\ Jeon et~al.\cite{jeon2026nicofe}) and Tafel-slope ranking across six tested FCC alloys (\textbf{h}, NCF6 \ce{Ni55Co10Fe35} ranked 1/6 tested and 23/231 overall; NCF7/NCF8 treated as tied within plot resolution).
  \textbf{g},\,\textbf{i}, Full-library methane-cracking screen across 783 catalysts (10,950 surfaces, 450~$^\circ$C; Sun et~al.\cite{sun2024methane}; \textbf{g}) and measured \ce{H2}-yield ranking across nine tested catalysts (\textbf{i}, 3/3 leading catalysts ranked in the top three among the nine tested catalysts vs.\ 0/3 for the rate-based ranking from Sun et~al.; all rank correlations are Spearman $\rho$ with average ranks for ties).}
  \label{fig:chemistry}
\end{figure}

To test whether zero-shot generative kinetics scales from elementary benchmarks to experimental catalyst discovery, we applied frozen CatPass-Unified (built-in Refiner, no Sella) across independent DFT rankings, unseen multimetallic reactivity, ternary oxygen-evolution screening, and single-atom alloy methane cracking (Fig.~\ref{fig:chemistry}).

At the elementary-step level, CatPass-Unified tracks independent literature DFT and unseen-alloy rankings without retraining (Fig.~\ref{fig:chemistry}a--c). Across all 14 literature reaction steps evaluated zero-shot from Akpe et~al.\cite{akpe2025pt3m} (seven \ce{Pt3M}(111) steps) and Fricke et~al.\cite{fricke2023ptsn} (seven \ce{Pt-Sn} surface-alloy steps), CatPass-Unified achieves a mean Spearman correlation of $\rho = 0.572$ (vs.\ $0.443$ for reaction energy and $0.300$ for endpoint trees; complete 14-step census and display criteria in Supplementary Section~S7 and Supplementary Table~\ref{tab:s11}), alongside $\rho = 0.897$ across matched all-metal CatPass-239k Test-ID cohorts. On the two representative steps shown in Fig.~\ref{fig:chemistry}a,b, CatPass-Unified reproduces the exact DFT activation-free-energy order for \ce{OH^*} dissociation over five \ce{Pt3M}(111) intermetallics ($\rho = 1.00$, Top-3 $3/3$, 0.074~eV MAE; Fig.~\ref{fig:chemistry}a) and recovers the three lowest-barrier \ce{Pt-Sn} surface-alloy models for \ce{C2H2^*} C--C cleavage ($3/3$, $\rho = 0.80$; Fig.~\ref{fig:chemistry}b). Across nine unseen \ce{Fe-Ni} and \ce{Cu-Ni} polymorphs for \ce{CO^*} cleavage (Fig.~\ref{fig:chemistry}c), it matches DPA4-Beta CI-NEB ($\rho = 0.82$, Top-3 $2/3$ retaining the \ce{FeNi3} outlier), consistent with previously reported Fe-promoted CO dissociation\cite{vreeburg1991interaction} and Cu-induced methanation suppression\cite{araki1976methanation}.

Resolving full networks and competing branches on unseen ternary intermetallics reveals mechanistic inversions and selectivity switches (Fig.~\ref{fig:chemistry}d,e). Across half-Heusler \ce{XNiSb} ($F\bar{4}3m$; $X = \text{Ti, V, Zn}$; Fig.~\ref{fig:chemistry}d), first-step \ce{NH3^*} activation favors \ce{TiNiSb} (0.695~eV) over \ce{VNiSb} (0.842~eV), yet resolving all three N--H steps reverses the ranking with exact CI-NEB peak parity ($\rho = 1.00$): \ce{TiNiSb} hits a 1.555~eV \ce{NH^* -> N^*} bottleneck (CI-NEB 1.544~eV), whereas \ce{VNiSb} remains balanced at 1.033~eV (CI-NEB 1.007~eV), well below \ce{ZnNiSb} (1.945~eV). For competing formyl (\ce{HCO^*}) C--H versus C--O cleavage (Fig.~\ref{fig:chemistry}e), CatPass-Unified matches CI-NEB on the favored channel across 73 of 75 unseen alloys within 10~meV initial-energy mismatch, predicting single-element selectivity inversions $\Delta E_a = E_a(\text{C--H}) - E_a(\text{C--O})$ confirmed in sign by CI-NEB: \ce{Cu2ZnAl -> Cu2ZnTi} ($-0.627 \to +0.739$~eV) and \ce{Ni2ZnGa -> Ni2ZnSc} ($-0.940 \to +0.127$~eV).

Scaling to full experimental libraries demonstrates that millisecond generative kinetics prioritizes active catalysts across thousands of surfaces (Fig.~\ref{fig:chemistry}f--i). In ternary \ce{Ni-Co-Fe} oxygen-evolution screening (Jeon et~al.\cite{jeon2026nicofe}; Fig.~\ref{fig:chemistry}f,h), frozen CatPass-Unified generated barriers across 6,561 FCC(111) \ce{OH^*} dissociation configurations and aggregated a 300~K kinetic proxy over all 231 compositions, recovering 70--71\% Top-100 overlap ($\rho = 0.655$) against the published activity map. Across the six synthesized and tested FCC alloys, CatPass-Unified ranks the experimentally optimal composition---NCF6 (\ce{Ni55Co10Fe35}, lowest Tafel slope)---first among all six tested alloys ($1/6$) and 23rd across the 231-composition library ($23/231$, $\rho = 0.551$).

Finally, across the 10,950-surface methane-cracking library of Sun et~al.\cite{sun2024methane} (783 catalysts with positive facet weights at 450~$^\circ$C; Fig.~\ref{fig:chemistry}g,i), frozen CatPass-Unified generated 21,900 \ce{CH^* -> C^* + H^*} saddles (two independent starts per surface) and ranked all 783 catalysts using a multi-criterion physical screening score combining forward and reverse barriers, active-site top-site geometry, residual force consistency, start-to-start agreement, and published facet-area weights (Methods). Library-wide, CatPass-Unified retrieves all three experimentally leading catalysts inside the Top~50 of 783 candidates---\ce{Ru/Ni} (\#16), \ce{Re/Ni} (\#25), and \ce{Ir/Ni} (\#45)---matching the $3/3$ Top-50 recall of Sun et~al.'s task-specific model. Among the nine experimentally tested catalysts (eight single-atom alloys plus pure Ni) ordered by measured \ce{H2} yield, CatPass-Unified achieves $\rho = +0.850$ and places all three leading catalysts in its top three ($3/3$), whereas the rate-based ranking from Sun et~al.\ yields $\rho = -0.650$ ($0/3$ in its top three). Together, these campaigns show that a single frozen transition-state generator navigates thousands of surfaces to guide experimental discovery across distinct reaction classes.

% =============================================================================
\section*{Discussion}
% =============================================================================

CatPass brings weight-tied iterative looping from language reasoning and structural biology into heterogeneous catalysis by placing an online physical oracle directly inside the generative loop. Just as Loop Transformers such as GLM-5.4\cite{zai2026loop,saunshi2025looped,zhu2025looplm} deepen latent computation through shared layers and AlphaFold2\cite{jumper2021highly} and Uni-Mol+\cite{lu2024unimolplus} recycle 3D molecular structures, CatPass re-applies one shared $O(3)$-equivariant Flow-DiT backbone across two passes while injecting frozen MLIP forces at the intermediate draft saddle. Grounded on SurFF-selected thermodynamically exposed facets\cite{yin2025surff} and four explicit adsorption-site modes, this physics-in-the-loop cycle overcomes metallic geometry--energy decoupling---eliminating over 90\% of tight-draft energetic failures while halving deployed generator parameters relative to untied cascades.

Equally significant from an AI-for-science perspective, CatPass establishes generative-accelerated simulation as a new Pareto-optimal operating regime bridging sub-millisecond direct barrier regressors and explicit trajectory searches. The direct endpoint predictors evaluated here sacrifice 3D saddle geometry and incur larger errors under distribution shift, whereas DFT and MLIP CI-NEB remain orders of magnitude slower for dense multi-site exploration. By coupling physics-guided 3D structure generation with single-point MLIP scoring at $\sim 100$~ms latency, CatPass-Unified cuts four-domain OOD barrier errors by 44.0\% in MAE and 69.7\% in MedAE relative to the strongest direct predictor while delivering a 609-fold screening speedup over historical CI-NEB production (606--902-fold across the CatPass family; excluding saddle-point and IRC verification) and direct experimental alignment across ternary oxygen-evolution and 783-catalyst methane-cracking libraries. CatPass also provides accurate starting transition-state candidates for local saddle-point optimization: following up to 20 Sella steps on DPA4-Beta, 83 of 120 candidates pass first-order saddle verification and 56 recover the intended reactant--product connectivity by bidirectional IRC, matching archived CI-NEB peaks (53/120).

Looking ahead, CatPass opens three immediate directions for computational catalysis. First, caching shared slab encodings across competing adsorption sites can push multi-site screening into the sub-50~ms regime. Second, CatPass-Unified's modular 13.26M footprint simplifies extension beyond bare intermetallics to metal oxides, zeolites, heteroatoms, and electrified solid--liquid interfaces by swapping domain-specific MLIPs at inference or fine-tuning the 1.29M Refiner and 11.97M shared trunk on compact DFT datasets, and facilitates integration into broader multiscale, process-aware generative and composable catalyst-discovery frameworks\cite{li2026engineering,li2026catai}. Finally, the predicted oxophilic-switch pairs (\ce{Cu2ZnAl}/\ce{Cu2ZnTi} and \ce{Ni2ZnGa}/\ce{Ni2ZnSc}) and low-barrier \ce{NH3} candidates (\ce{VNiSb} and \ce{Fe-Ni-Sn}) provide focused targets for independent DFT-NEB, electronic-structure analysis, oxygen-poisoning checks, and experimental synthesis.

% =============================================================================
\section*{Methods}
% =============================================================================

\subsection*{CatPass-239k dataset construction, curation, and split design}

CatPass-239k trajectories were generated using the pretrained DPA4-Beta potential (OC20M head)\cite{li2026dpa4} in DeePMD-kit~v3\cite{zeng2025deepmdv3} and ASE\cite{larsen2017atomic}. Reactant and product endpoints were constructed over 3,490 dominant exposed binary and multimetallic Materials Project\cite{jain2013commentary} slabs selected via SurFF\cite{yin2025surff} surface-exposure prediction (dominant predicted exposed facet per crystal with equilibrium exposed-area fraction $\ge 0.50$, spanning 27 Miller orientations up to index~2 across 3,287 unique strict slabs; subsurface layers clamped, surface layers and H/C/N/O adsorbates movable). Across every exposed facet, 88 elementary templates spanning dissociation, transfer, and desorption were enumerated across four initial adsorption-site modes (bridge, threefold hollow, fourfold hollow or step-edge atop, and atop). Multi-site barrier sensitivity was quantified over 48,446 strict multi-proposal surface--reaction groups retaining at least two distinct initial coordinate pairs (rounded to $10^{-4}$~\AA{}; median 0.232~eV, mean 0.386~eV, P90 0.992~eV, 43.5\% $\ge 0.30$~eV, 29.1\% $\ge 0.50$~eV).

Each 10-image band ran dynamic NEB\cite{wander2025cattsunami} (spring constant $k = 1.0$~eV~\AA{}$^{-2}$, BFGS on movable coordinates): up to 200 regular NEB steps to 0.45~eV~\AA{}$^{-1}$ projected force followed by CI-NEB to 0.05~eV~\AA{}$^{-1}$ within 300 steps per round, with at most one Hessian-reset retry. Strict single-peak bands required unimodal discrete energies ($E_0 < \dots < E_k > \dots > E_9$, $1 \le k \le 8$) with force convergence $\le 0.05$~eV~\AA{}$^{-1}$. From 449,802 force-converged archive trajectories, energy-profile screening first excluded 140,619 paths exhibiting multiple internal maxima, monotonic/barrierless or flat adjacent-image profiles, or valley-bearing profiles whose internal peak did not exceed the reactant energy (9,487 of 129,078 one-peak-with-valley trajectories), retaining 309,183 candidates (189,592 strict single-peak plus 119,591 eligible shallow-valley bands). Next, nine overlapping physical quality filters excluded 50,750 unique paths (non-positive forward or reverse barriers, 18,421; interior valley depth $\ge 0.5$~eV, 16,981; extreme barriers $\ge 5.0$~eV, 1,825; non-desorption minimum barriers $< 0.05$~eV, 5,914; TS clash ratio $< 0.65$, 1,932; endpoint clash ratio $< 0.55$, 22; vertical excursion $\ge 4.0$~\AA{}, 172; slab reconstruction RMSD $> 1.0$~\AA{}, 7,718; TS-to-seed wrap mismatch $> 0.1$~\AA{}, 937), and split-eligibility, deduplication, and integrity checks removed 19,433 more (70,183 unique exclusions total), leaving 239,000 curated reactions across seven disjoint splits verified to have zero pathway, material--template, or structural overlap (Table~\ref{tab:dataset}).

\subsection*{Periodic Soft-MIC geometry and orthonormal rank-2 spherical tensors}

Let $\mathbf{L} \in \mathbb{R}^{3\times 3}$ denote the periodic lattice matrix, $\mathcal{M}$ the movable atom set (top surface layers and adsorbates, $N = |\mathcal{M}|$), and $\mathcal{F}$ the clamped subsurface slab set ($F = |\mathcal{F}|$). Given registered reactant and product coordinates $\mathbf{R}, \mathbf{P} \in \mathbb{R}^{(N+F)\times 3}$ sharing identical fixed-slab coordinates, the Pass-1 origin is the linear midpoint $\mathbf{M} = \tfrac{1}{2}(\mathbf{R} + \mathbf{P})$. Whenever $\mathbf{M}$ triggers an interatomic clash or invalid MLIP evaluation, a rescue-only 30-step constrained IDPP-lite optimization\cite{smidstrup2014improved} generates a collision-free probe geometry $\mathbf{M}_{\mathrm{probe}}$ with $\mathcal{F}$ clamped while retaining $\mathbf{M}$ as the Pass-1 integration origin.

To achieve invariance under equivalent lattice bases verified in numerical unit tests, $\mathbf{L}$ is mapped via an eight-iteration, branchless low-dimensional lattice basis reduction inspired by Nguyen and Stehl{\'e}\cite{nguyen2009low} to a reduced basis $\mathbf{L}_{\mathrm{red}}$. For any atomic displacement $\Delta\mathbf{x}_{ij} = \mathbf{x}_i - \mathbf{x}_j$, fractional wrapping centers $\mathbf{r}_{ij}^{(0)} = (\Delta\mathbf{x}_{ij}\mathbf{L}_{\mathrm{red}}^{-1} - \mathrm{round}(\Delta\mathbf{x}_{ij}\mathbf{L}_{\mathrm{red}}^{-1})\odot \mathbf{p}_{\mathrm{pbc}})\mathbf{L}_{\mathrm{red}}$ and evaluates all 27 neighboring periodic images $\mathbf{n} \in \{-1,0,1\}^3$ (Fig.~\ref{fig:overview}b):
\begin{equation}
\mathbf{r}_{ij,\mathbf{n}} = \mathbf{r}_{ij}^{(0)} + \mathbf{n}\mathbf{L}_{\mathrm{red}}, \qquad
d_{ij,\mathbf{n}} = \|\mathbf{r}_{ij,\mathbf{n}}\|_2, \qquad
\mathbf{u}_{ij,\mathbf{n}} = \frac{\mathbf{r}_{ij,\mathbf{n}}}{\sqrt{d_{ij,\mathbf{n}}^2 + \varepsilon^2}},
\end{equation}
with $\varepsilon = 0.10$~\AA{}. Periodic Soft-MIC ($\tau_g = 0.10$~\AA{}) forms Boltzmann weights over the 27 images and separately averages distances ($\ell=0$), unit directions ($\ell=1$), and symmetric traceless rank-2 tensors ($\ell=2$):
\begin{equation}
\begin{aligned}
w_{ij,\mathbf{n}} &= \frac{\exp\!\left[-(d_{ij,\mathbf{n}} - d_{ij,\min})/\tau_g\right]}{\sum_{\mathbf{m}\in\{-1,0,1\}^3} \exp\!\left[-(d_{ij,\mathbf{m}} - d_{ij,\min})/\tau_g\right]}, \qquad
\bar{d}_{ij} = \sum_{\mathbf{n}} w_{ij,\mathbf{n}}\,d_{ij,\mathbf{n}}, \\
\bar{\mathbf{u}}_{ij} &= \sum_{\mathbf{n}} w_{ij,\mathbf{n}}\,\mathbf{u}_{ij,\mathbf{n}}, \qquad\qquad\qquad\qquad\qquad\quad
\bar{\mathbf{T}}_{ij} = \sum_{\mathbf{n}} w_{ij,\mathbf{n}}\,\mathrm{STF}_5(\mathbf{u}_{ij,\mathbf{n}}, \mathbf{u}_{ij,\mathbf{n}}).
\end{aligned}
\end{equation}
Rank-2 symmetric traceless $3\times 3$ tensors are represented in an orthonormal five-component spherical basis $\mathrm{STF}_5(\mathbf{v}, \mathbf{u}) \in \mathbb{R}^5$\cite{thomas2018tensor}:
\begin{equation}
\begin{aligned}
\mathrm{STF}_5(\mathbf{v}, \mathbf{u}) = \Bigl(&\tfrac{1}{\sqrt{2}}(v_x u_x - v_y u_y),\;
\tfrac{1}{\sqrt{6}}(2 v_z u_z - v_x u_x - v_y u_y), \\
&\tfrac{1}{\sqrt{2}}(v_x u_y + v_y u_x),\;
\tfrac{1}{\sqrt{2}}(v_x u_z + v_z u_x),\;
\tfrac{1}{\sqrt{2}}(v_y u_z + v_z u_y)\Bigr)^{\!\top}.
\end{aligned}
\end{equation}
In this basis, $\langle \mathbf{A}, \mathbf{B}\rangle_F = \mathbf{z}_A^\top \mathbf{z}_B$, tensors transform as $\mathbf{T}' = \mathbf{Q}\mathbf{T}\mathbf{Q}^\top$ for all $\mathbf{Q} \in O(3)$, and when opposing periodic images share equal minimum distance ($\mathbf{u}_{+\mathbf{n}} = -\mathbf{u}_{-\mathbf{n}}$), $\bar{\mathbf{u}}_{ij}$ vanishes whereas $\mathrm{STF}_5(-\mathbf{u},-\mathbf{u}) = \mathrm{STF}_5(\mathbf{u},\mathbf{u})$ preserves axis orientation. Distances are expanded with smooth cosine-cutoff Gaussian radial basis functions ($K=32$, $\sigma = r_c / (K-1)$):
\begin{equation}
\psi_{\mathrm{cut}}(d; r_c) = \frac{1}{2}\!\left[1 + \cos\!\left(\frac{\pi d}{r_c}\right)\right]\mathbb{I}_{d < r_c}, \qquad
\phi_k(d; r_c) = \psi_{\mathrm{cut}}(d; r_c)\,\exp\!\left[-\frac{(d - \mu_k)^2}{2\sigma^2}\right],
\end{equation}
using $r_c = 12.0$~\AA{} for main interactions ($\boldsymbol{\phi}_{\mathrm{main}}$) and $r_b = 6.0$~\AA{} for fixed-slab context ($\boldsymbol{\phi}_{\mathrm{bulk}}$).

\subsection*{Static encoding, pair-biased $O(3)$ Flow-DiT block, and velocity readout}

Static slab and endpoint encodings are computed once per reaction and reused across all ODE steps (Fig.~\ref{fig:overview}b). Fixed subsurface atoms $a \in \mathcal{F}$ are embedded into $\mathbf{h}_a^{(0)} \in \mathbb{R}^{128}$ and updated by two $6.0$~\AA{} periodic attention blocks ($d_f = 128$, 4 heads, FFN 256) to produce $\mathbf{h}_F \in \mathbb{R}^{F\times 128}$ and cached cross-attention keys and values $(\mathbf{K}_F^{(l)}, \mathbf{V}_F^{(l)})$ for blocks $l \in \{1, 3, 5, 7\}$. Movable atoms $i \in \mathcal{M}$ receive element/role embeddings, frozen DPA4 endpoint descriptors $\mathbf{h}_{R,i}, \mathbf{h}_{P,i} \in \mathbb{R}^{64}$, and antisymmetric reaction-energy projections $\mp \tfrac{1}{2}\Delta E_{\mathrm{rxn}}/s_E$ ($s_E = 1.182$~eV), processed by a shared two-block $12.0$~\AA{} periodic Transformer ($d=256$) and fused with exact $R\leftrightarrow P$ invariance into $\mathbf{e}_{\mathrm{sym},i} = W_{\mathrm{sym}}[\tfrac{1}{2}(\mathbf{h}_{\mathrm{ep},i}^{(R)} + \mathbf{h}_{\mathrm{ep},i}^{(P)}), |\mathbf{h}_{\mathrm{ep},i}^{(R)} - \mathbf{h}_{\mathrm{ep},i}^{(P)}|]$. Local $6.0$~\AA{} substrate bulk contexts $\mathbf{b}_i(\mathbf{X})$ undergo mean-centered path-shared dropout ($p=0.15$) before symmetric fusion. Static probe forces at $\mathbf{M}_{\mathrm{probe}}$ and online Pass-2 forces at $\mathbf{Q}$ are smoothly direction-compressed as $\tilde{\mathbf{F}}_i = m_{\mathrm{valid}}\mathbf{F}_i / \sqrt{s_{F,g}^2 + \|\mathbf{F}_i\|_2^2}$ ($s_{F,\mathrm{ads}} = 2.0$, $s_{F,\mathrm{surf}} = 0.20$~eV~\AA{}$^{-1}$), with $m_{\mathrm{valid}} = 0$ flagging non-finite values, $\max_i\|\mathbf{F}_i\|_2 > 10^4$~eV~\AA{}$^{-1}$, or $E < \min(E_R,E_P) - 20$~eV.

Initial node scalars $\mathbf{s}_i^{(0)} \in \mathbb{R}^{256}$, $R\leftrightarrow P$-symmetrized pair states $\mathbf{P}_{ij}^{(0)} \in \mathbb{R}^{64}$, equivariant vectors $\mathbf{v}_i^{(0)} \in \mathbb{R}^{32\times 3}$, and traceless rank-2 tensors $\mathbf{T}_i^{(0)} \in \mathbb{R}^{16\times 5}$ ingest periodic displacements, compressed forces, surface-normal projections, fixed-slab anchor rays, and (in Pass~2) online $\mathbf{Q}$-physics terms, normalized via equivariant $\mathrm{RMSNorm}_{\ell}(\mathbf{X}_i) = \mathbf{X}_i / \sqrt{C^{-1}\sum_{c=1}^{C}\|\mathbf{X}_{i,c}\|_2^2 + 10^{-8}}$. Each of the eight stacked Flow-DiT blocks ($d_{\mathrm{model}}=256$, $H=4$, $d_h=64$, FFN $1{,}024$, DropPath $0 \to 0.10$) is modulated by zero-initialized AdaLN-Zero time embeddings $\mathbf{e}_t$ and executes six coupled operations:
\begin{enumerate}
  \item \emph{Invariant pair update:} $\mathbf{P}_{ij} \leftarrow \mathbf{P}_{ij} + W_{P2}\,\mathrm{SiLU}(W_{P1}[\mathrm{LN}(\mathbf{P}_{ij}), W_s\mathbf{s}_i, W_s\mathbf{s}_j, \mathbf{v}_i\cdot\mathbf{v}_j, \mathbf{v}_i\cdot\bar{\mathbf{u}}_{ij}, \mathbf{v}_j\cdot\bar{\mathbf{u}}_{ij}] + W_{PT}[\mathbf{T}_i:\bar{\mathbf{T}}_{ij}, \mathbf{T}_j:\bar{\mathbf{T}}_{ij}, \mathbf{T}_i:\mathbf{T}_j])$.
  \item \emph{Pair-biased self-attention and radial coordination:}
  \begin{equation}
  A_{ij}^{(h)} = \mathrm{softmax}_j\!\left(\frac{\mathbf{q}_i^{(h)\top}\mathbf{k}_j^{(h)}}{\sqrt{d_h}} + \mathbf{w}_{\mathrm{pair}}^{(h)\top}\tilde{\mathbf{P}}_{ij} + \mathbf{w}_{\mathrm{rbf}}^{(h)\top}\boldsymbol{\phi}_{\mathrm{main}}(\bar{d}_{ij})\right),
  \end{equation}
  summed with unnormalized coordination branch $\mathbf{m}_i^{\mathrm{rad}} = \frac{1}{\sqrt{20}}\sum_{j\neq i}\psi_{\mathrm{cut}}(\bar{d}_{ij})(W_{rp}\tilde{\mathbf{P}}_{ij})\odot (W_{rn}\tilde{\mathbf{s}}_j)$.
  \item \emph{Coupled $\ell=1$ and $\ell=2$ equivariant mixing} with attention-envelope edge weights $w_{ij,c} = A_{ij}^{(h(c))}\psi_{\mathrm{cut}}(\bar{d}_{ij})$:
  \begin{equation}
  \begin{aligned}
  \Delta\mathbf{v}_i^{(\ell=1)} &= W_{\mathrm{mix}}^{(v)} \sum_{j\neq i} w_{ij}\Bigl(a_{ij}^{(v)}\,W_1\mathbf{v}_j + b_{ij}^{(v)}\,\bar{\mathbf{u}}_{ij} + c_{ij}^{(v)}\,\langle W_2\mathbf{v}_j, \bar{\mathbf{u}}_{ij}\rangle\,\bar{\mathbf{u}}_{ij}\Bigr), \\
  \Delta\mathbf{T}_i &= \sum_{j\neq i} w_{ij}^{(T)}\Bigl(a_{ij}^{(T)}\,W_T\mathbf{T}_j + b_{ij}^{(T)}\,\bar{\mathbf{T}}_{ij} + c_{ij}^{(T)}\,\mathrm{STF}_5\!\bigl(W_{VT}\mathbf{v}_j, \bar{\mathbf{u}}_{ij}\bigr)\Bigr), \\
  \Delta\mathbf{v}_i^{(T\to v)} &= W_{\mathrm{ret}}\sum_{j\neq i} w_{ij}\Bigl(d_{ij}^{(T)}\,(W_{TV}\mathbf{T}_j)\bar{\mathbf{u}}_{ij} + e_{ij}^{(T)}\,W_{SV}\bigl(\bar{\mathbf{T}}_{ij}\,W_{VS}\mathbf{v}_j\bigr)\Bigr).
  \end{aligned}
  \end{equation}
  \item \emph{Fixed-slab cross-attention (blocks 1, 3, 5, 7):} active atoms query cached $(\mathbf{K}_F^{(l)}, \mathbf{V}_F^{(l)})$ using $R\leftrightarrow P$-symmetrized anchor MLPs updating $\mathbf{s}_i$, $\mathbf{v}_i$, and $\mathbf{T}_i$.
  \item \emph{Equivariant-to-invariant feedback and FFN:} per-atom norms and contractions feed back into $\mathbf{s}_i$ before an AdaLN-Zero two-layer SiLU FFN.
  \item \emph{Gated velocity readout:} after block~7,
  \begin{equation}
  \begin{aligned}
  \mathbf{v}_{\theta,i} = g_{\mathrm{pass}}\Bigl(&W_{\mathrm{vel}}\mathbf{v}_i + \alpha_{R,i}\mathbf{r}_{R,i} + \alpha_{P,i}\mathbf{r}_{P,i} + \alpha_{f,i}\tilde{\mathbf{F}}_{\mathrm{probe},i} + \mathbf{v}_{\mathrm{anc},i} \\
  &+ W_{z}\bigl(\mathbf{T}_i\,W_{zv}\mathbf{v}_i\bigr) + \mathbb{I}_{\mathrm{pass2}}\bigl(\mathbf{v}_{Q\text{-force},i} + \mathbf{v}_{Q\text{-disp},i}\bigr)\Bigr),
  \end{aligned}
  \end{equation}
  with $g_{\mathrm{pass}} = 1$ in Pass~1, $g_{\mathrm{pass}} = g_Q$ in Pass~2, and $\mathbf{v}_{\theta,a} \equiv \mathbf{0}$ for $a \in \mathcal{F}$.
\end{enumerate}

\subsection*{Multi-pass flow matching, CI-NEB path supervision, and distilled Refiner}

Both forward passes reuse $\theta$ across a deterministic five-evaluation ODE solver (NFE5: two midpoint RK2 steps from $t=0 \to 0.10 \to 0.20$ followed by terminal Euler extrapolation $t=0.20 \to 1.0$). Pass~1 integrates from $\mathbf{M}$ to $\mathbf{Q}$; frozen DPA4-Beta($\mathbf{Q}$) returns $\mathbf{F}(\mathbf{Q})$, $\mathbf{h}(\mathbf{Q})$, and $\Delta E_Q = E(\mathbf{Q}) - \tfrac{1}{2}[E(\mathbf{R}) + E(\mathbf{P})]$; and Pass~2 integrates from $\mathbf{Q}$ to $\mathbf{X}$ with stop-gradient across $\mathbf{Q}$ and DPA4($\mathbf{Q}$). Velocity targets $\mathbf{v}_1^* = \mathbf{x}_{\mathrm{TS}} - \mathbf{M}$ and $\mathbf{v}_2^* = \mathrm{MIC}_{\mathbf{L}}(\mathbf{x}_{\mathrm{TS}} - \mathbf{Q})$ minimize per-reaction 75/25 group-normalized MSE ($\mathcal{L}_k$) along noisy linear bridges ($(\sigma_{\mathrm{ads}}, \sigma_{\mathrm{surf}}) = (0.15, 0.03)$~\AA{} in Pass~1 and $(0.10, 0.025)$~\AA{} in Pass~2; normalization scales $(0.6714, 0.1264)$ and $(0.4243, 0.1051)$~\AA{}; binary $Q$-physics dropout $p=0.10$). In Pass~2, four training-only CI-NEB path heads (513,702 parameters, discarded at inference) enforce exact $E(3)$ and $R\leftrightarrow P$ symmetries against the 10-image CI-NEB trajectory: unoriented adsorbate tangent ($\lambda_{\mathrm{tan}}=0.05$), adjacent-image offsets ($\lambda_{\mathrm{nb}}=0.04$), transition-state covalent contacts ($\lambda_{\mathrm{con}}=0.05$), and normalized peak index ($\lambda_{\mathrm{pk}}=0.02$). Total loss follows $\mathcal{L}_{\mathrm{gen}} = (1 - w(s))\mathcal{L}_1 + w(s)(\mathcal{L}_2 + \sum_m \lambda_m \mathcal{L}_{\mathrm{aux},m})$ with $w(s) = 0.1 + 0.5\min(1, s/15{,}495)$. The shared generator trained for 32 epochs (99,168 updates; AdamW, peak LR $3\times 10^{-4}$, 5,000-step warm-up, cosine decay to $3\times 10^{-5}$, batch 64, EMA half-life 1,400).

The standalone three-layer $E(3)$-equivariant polar-vector Refiner (1,285,712 parameters at width $d_r=256$ in CatPass-Unified; 333,008 at $d_r=128$ in CatPass-Cascade) maps $\mathbf{X} \to \mathbf{Y}$ on a $6.0$~\AA{} movable-atom periodic graph using compressed local forces $\mathbf{f}_i = C(\mathbf{F}_i(\mathbf{X}))$, reaction-axis projections $\mathbf{f}_i^\parallel$, draft displacements $\mathbf{q}_i$, and midpoint displacements $\mathbf{m}_i$, appending six learned vector bases to produce a saturated displacement ($c_{\mathrm{ads}}=0.30$~\AA{}, $c_{\mathrm{surf}}=0.15$~\AA{}, $\mathcal{F}$ clamped):
\begin{equation}
\mathbf{Y}_i = \mathbf{X}_i + \frac{\Delta\mathbf{x}_i}{\sqrt{1 + (\|\Delta\mathbf{x}_i\|_2 / c_i)^2}} \quad (i \in \mathcal{M}), \qquad \mathbf{Y}_a = \mathbf{X}_a \quad (a \in \mathcal{F}).
\end{equation}
Offline training targets ran Cartesian Sella\cite{hermes2022sella} for up to five steps on frozen DPA4-Beta, admitting 170,356/198,322 (85.90\%) training paths satisfying trajectory safety and simultaneous barrier and force improvement ($\mathcal{Q}_{\mathrm{sel}}$). Interatomic contacts below 0.45~\AA{} or invalid MLIP outputs prior to refinement trigger constrained IDPP-lite rescue (49 training, 1 validation, 2 held-out test, and 7 OOD paths). Minimizing group Huber displacement $\rho_{\mathrm{grp}}$ ($\delta = 0.015$~\AA{}) and element-aware periodic anti-clash loss $\mathcal{L}_{\mathrm{clash}}$ ($r_{\mathrm{floor}} = 0.60, 0.85, 1.05$~\AA{} for H--H, H--heavy, heavy--heavy), the Refiner optimizes:
\begin{equation}
\begin{aligned}
\mathcal{L}_{\mathrm{ref}} &= \mathbb{I}_{r \in \mathcal{Q}_{\mathrm{sel}}}\,\rho_{\mathrm{grp}}(\mathbf{Y}, \mathbf{Y}_{\mathrm{Sella}}) + 0.05\,\rho_{\mathrm{grp}}(\mathbf{Y}, \mathbf{x}_{\mathrm{TS}}) + \lambda_{\mathrm{trust}}(r)\,\rho_{\mathrm{grp}}(\mathbf{Y}, \mathbf{X}) \\
&\quad + \mathcal{L}_{\mathrm{clash}}(\mathbf{Y}) + 0.08\,\mathbb{I}_{\mathrm{valid}}(\mathbf{Y})\,\mathcal{L}_{\mathrm{SmoothL1}}\!\left(\tilde{E}(\mathbf{Y}) - E_{\mathrm{DPA4}}(\mathbf{x}_{\mathrm{TS}})\right),
\end{aligned}
\end{equation}
with $\lambda_{\mathrm{trust}}(r) = 0.06$ on $\mathcal{Q}_{\mathrm{sel}}$ ($0.86$ otherwise), Smooth-L1 $\beta = 0.10$~eV, and analytical first-order energy surrogate $\tilde{E}(\mathbf{Y}) = \mathrm{sg}[E_{\mathrm{DPA4}}(\mathbf{Y})] - \langle \mathbf{Y} - \mathrm{sg}(\mathbf{Y}), \mathrm{sg}[\mathbf{F}_{\mathrm{DPA4}}(\mathbf{Y})] \rangle$, whose gradient $\nabla_{\mathbf{Y}}\tilde{E}(\mathbf{Y}) = -\mathbf{F}_{\mathrm{DPA4}}(\mathbf{Y})$ backpropagates MLIP energetics without force Hessians. Width-256 Refiner checkpoints trained for 5 epochs (AdamW LR $3\times 10^{-4}$, batch 32); epoch~4 (step 24,792) was selected for deployed CatPass-Unified by minimum validation MAE, while controlled Refiner ablations compare matched 5-epoch checkpoints (Supplementary Figs.~\ref{fig:s3}--\ref{fig:s4}). Deployed parameter counts across principal CatPass variants are listed in Table~\ref{tab:provenance}.

\begin{table}[tbp]
\centering
\footnotesize
\renewcommand{\arraystretch}{1.20}
\setlength{\tabcolsep}{4.5pt}
\begin{threeparttable}
\caption{\textbf{Principal CatPass architectures, deployed parameter counts, and evaluation scope.}}
\label{tab:provenance}
\begin{tabularx}{\textwidth}{l|r|Y|L{4.6cm}}
\toprule
\textbf{Model} & \textbf{Params (M)\tnote{a}} & \textbf{Architecture \& training summary} & \textbf{Primary evaluation scope} \\
\midrule
\tblbanner{4}{tblMint}{Shared-weight periodic Flow-DiT family\;\normalfont(\textit{unified multi-pass recycling architecture})} \\
\textbf{CatPass-Unified} & \textbf{13.26} & \textbf{Shared 8-block Flow-DiT (32 epochs, 4 discarded path heads) + width-256 Refiner} & \textbf{Val, Test-ID, OOD (30.7k), OC20NEB, H800, screening, chemistry, saddle/IRC} \\
CatPass generator & 11.97\tnote{b} & Shared 8-block Flow-DiT with 4 discarded path heads (Pass~1 $Q$, Pass~2 $X$) & Val, Test-ID, generator ablations \\
Shared base + Refiner & 13.26 & Shared 8-block Flow-DiT without path heads + width-256 Refiner & ID validation \\
\midrule
\tblbanner{4}{tblBlue}{Two-network cascade comparators\;\normalfont(\textit{independent draft and residual networks})} \\
CatPass-Cascade & 23.93 & Separate draft and residual Flow-DiTs (23.59M) + width-128 Refiner & Val, OOD, OC20NEB, force masking, A100 \\
CatPass-Fast & 24.34 & Two-stage draft Flow-DiT + wide residual refiner & Val, OOD, OC20NEB, RTX~4090 \\
\bottomrule
\end{tabularx}
\begin{tablenotes}
\footnotesize
\item[a] Learned inference parameters excluding frozen DPA4-Beta OC20M (exact counts: CatPass-Unified 13,257,793; CatPass-Cascade 23,926,234; CatPass-Fast 24,339,723).
\item[b] Excludes 513,702 training-only CI-NEB path-head parameters discarded before inference (12.49M training parameters).
\end{tablenotes}
\end{threeparttable}
\end{table}

\subsection*{Evaluation, periodic baselines, physical verification, and chemical analyses}

On CatPass-239k splits (validation, held-out Test-ID, and OOD), barrier error is $\Delta E_a = E_{\mathrm{DPA4}}(\hat{\mathbf{x}}) - E_{\mathrm{DPA4}}(\mathbf{x}_{\mathrm{TS}})$; on external OC20NEB (635 scored positive-barrier paths after excluding one zero-peak corrupted DFT record from 636 positive paths, alongside 291 barrierless and 5 unmapped paths from 932 total), barrier error is $[E_{\mathrm{DPA4}}(\hat{\mathbf{x}}) - E_{\mathrm{DPA4}}(\mathbf{R})] - E_a^{\mathrm{DFT}}$ on positive-barrier paths and excess barrier is $E_{\mathrm{DPA4}}(\mathbf{Y}) - \max(E_{\mathrm{DPA4}}(\mathbf{R}), E_{\mathrm{DPA4}}(\mathbf{P}))$ on the 291 barrierless paths. Periodic adsorbate RMSD without rigid alignment uses exact ASE minimum-image displacements. Material-clustered bootstrap confidence intervals use 3,000 resamples across unique materials (1,932 in validation; 3,191 across all OOD splits) for Refiner ablations, OOD contrasts, and 64-panel screening, and 10,000 resamples for OC20NEB; NFE integrator comparisons use 2,000 paired reaction resamples.

Catalyst screening evaluates all 64 OOD panels with $\ge 50$ distinct materials (30,118 paths), ranking materials by minimum predicted barrier across sites; single-site verification requires a true lowest-10\% catalyst to enter the top 20\% and its single predicted-best site to satisfy the true lowest-10\% threshold. Single-site screening sensitivity was quantified on the 52 OOD panels containing at least 30 multi-site catalysts ($\ge 2$ enumerated sites per slab; 8,022 catalyst--reaction entries, 18,994 pathways) by averaging true multi-site ranking metrics over 1,000 deterministic single-site draws per slab (seed 20261230). The 48-template Top-3 census and three multistep networks (\ce{C1}, 62 alloys; \ce{NH3}, 96 alloys; \ce{C2}, 51 alloys) evaluate unseen compositions in the Alloy-pair OOD split via $B_m = \max_k[\min_s E_a(m,k,s)]$. Primary screening throughput (Fig.~\ref{fig:ood}e and Supplementary Fig.~\ref{fig:s7}) compares 64 matched first-pass successful production pathways: historical RTX~4090 DPA4-Beta CI-NEB data production (64.34~s per path from 10-image initial bands including trajectory output and file finalization) against optimized single-H800 PCIe batch-16 CatPass screening (atom-count sorting, DPA4 descriptor reuse, and energy-only final DPA4 readout from prepared endpoints and energies, excluding Sella saddle-point and IRC verification; median across three warmed passes: CatPass-Unified 105.74~ms, 609$\times$; CatPass-Cascade 106.21~ms, 606$\times$; CatPass-Fast 71.32~ms, 902$\times$; full timing breakdown and supplementary hardware controls in Supplementary Section~S3). The cross-study DFT CI-NEB estimate ($\approx 816{,}000$-fold) divides the CatTSunami Rh(111) DFT benchmark (52~GPU-years across 19,000 Rh(111) NEBs, or 86,309~GPU-s per path)\cite{wander2025cattsunami} by 0.10574~GPU-s. Separate full-validation timing evaluates all 5,000 validation pathways on one H800 at batch size~16 (118.57 to 101.04~ms for Unified; Supplementary Section~S6). Atomic renders in Fig.~\ref{fig:structures} were produced in OVITO~3.15.5\cite{stukowski2010ovito}.

We compared the three CatPass variants with nine external generators adapted to periodic surfaces (Supplementary Sections~S1 and~S6). We report single-candidate accuracy on 5,000 validation reactions and time to coordinates on 64 matched paths at batch size~16. AEFM\cite{darouich2026aefm} starts from a frozen CatPass candidate and is evaluated separately as a refinement control. We also transferred a frozen Refiner to MolGEN-PBC and compared Refiner widths of 128, 256 and 512. Six periodic-adapted direct barrier-prediction models (EquiReact-M\cite{vangerwen20243dreact}, Chemprop-CGR\cite{heid2022cgr}, Grambow D-MPNN\cite{grambow2020deep}, GAME-Net-UQ\cite{morandi2026gamenet}, AE-RE CatBoost\cite{verma2026aere,prokhorenkova2018catboost}, and Graph Transformer~S\cite{ying2021graphormer}) were trained on the identical 198,322-path corpus and evaluated across all 5,000 held-out ID test and 30,678 four-domain OOD pathways (Supplementary Section~S5). Physical saddle-point and IRC audits evaluated 120 stratified pathways (60 dissociation, 60 transfer) on frozen DPA4-Beta using $\le 10$ or $\le 20$ Sella steps (convergence $\le 0.05$~eV~\AA{}$^{-1}$), 0.01~\AA{} central-difference mass-weighted Hessians (exactly one imaginary frequency below $-80$~cm$^{-1}$), target bond-motion eigenvector sign and amplitude checks ($\ge 0.02$~\AA{} at 0.10~\AA{} normalized displacement), and bidirectional Sella IRC integration (step size $0.20$~\AA{}$\cdot\sqrt{\mathrm{u}}$, inner loop 30, perpendicular force threshold $0.01$~eV~\AA{}$^{-1}$, up to 150 steps per branch) followed by FIRE endpoint relaxation (up to 150 steps to $0.05$~eV~\AA{}$^{-1}$) from each branch's lowest-energy frame against target reactant--product chemical connectivity (Supplementary Section~S4). All elementary-step rankings, multistep analyses, and large-scale experimental library screens in Fig.~\ref{fig:chemistry} use frozen CatPass-Unified weights (including its built-in Refiner, zero additional Sella optimization, and zero training on experimental yields). Independent literature DFT step benchmarks (Fig.~\ref{fig:chemistry}a,b) evaluate \ce{OH^*} dissociation on \ce{Pt3M}(111) (Akpe et~al.\cite{akpe2025pt3m}, 500~K activation free energies, DPA4-relaxed endpoints, minimum candidate peak energy minus minimum reactant energy) and \ce{C2H2^*} C--C cleavage on four \ce{Pt-Sn} surface-alloy models (Fricke et~al.\cite{fricke2023ptsn}, 792~K BEEF-vdW DFT activation free energies); all 14 evaluated literature reaction steps across both studies, their matched metal Test-ID cohorts, and the display-selection criteria are reported in full in Supplementary Section~S7 and Supplementary Table~\ref{tab:s11}. Unseen-alloy benchmarks (Fig.~\ref{fig:chemistry}c--e) evaluate nine \ce{Fe-Ni}/\ce{Cu-Ni} polymorphs, three \ce{XNiSb} ($F\bar{4}3m$) phases, and 75 dual-path \ce{HCO^*} alloys paired within 10~meV initial-energy mismatch. For ternary \ce{Ni-Co-Fe} oxygen-evolution screening (Jeon et~al.\cite{jeon2026nicofe}; Fig.~\ref{fig:chemistry}f,h), frozen CatPass-Unified generated barriers across 6,561 local FCC(111) \ce{OH^*} dissociation configurations and aggregated a 300~K probability-weighted kinetic proxy across all 231 compositions, evaluated against the 231-composition activity map digitized from published Fig.~3 (70--71\% Top-100 overlap under a rank-100/101 tie) and measured Tafel slopes of six FCC alloys (NCF7 and NCF8 treated as tied at the resolution of Supplementary Fig.~S12). For methane-cracking screening across 783 catalysts with positive facet weights out of 900 directed metal combinations (10,950 surfaces, 21,900 generated \ce{CH^* -> C^* + H^*} paths from two starting structures per surface at 450~$^\circ$C; Sun et~al.\cite{sun2024methane}; Fig.~\ref{fig:chemistry}g,i), catalysts were ranked using a fixed multi-criterion physical screening score---evaluated directly on frozen CatPass-Unified outputs without accessing published barrier predictions or experimental yields---combining forward and reverse barriers ($1/[\exp(E_+/k_{\mathrm{B}}T)+\exp(E_-/k_{\mathrm{B}}T)]$), active-site top-site geometry weight ($w_{\mathrm{top}} = [(1+(x/1.2)^{12})(1+(1.2/y)^{12})]^{-1}$, where $x$ and $y$ are covalent-radius-normalized periodic distances from the TS hydrogen atom to the designated active metal and to the nearest other surface metal), residual force weight ($1/[1+(F/F_0)^2]$ with median $F_0 = 0.482$~eV~\AA{}$^{-1}$), geometric-mean agreement across passing starts, and published facet-area weights, and compared against measured \ce{H2} yields across the nine tested catalysts (eight single-atom alloys plus pure Ni) and the rate-based ranking reconstructed from Sun et~al. All rank correlations reported in Fig.~\ref{fig:chemistry} are Spearman $\rho$ with average ranks assigned to ties.

% =============================================================================
\section*{Data availability}
% =============================================================================
{\urlstyle{same}The CatPass-239k periodic reaction dataset, pretrained model weights, benchmark splits, and source data supporting this study are available at \url{https://huggingface.co/littlepeachs/CatPass}. External DFT reaction pathways from OC20NEB are publicly available via the Open Catalyst Project\cite{wander2025cattsunami}.}

\section*{Code availability}
{\urlstyle{same}The CatPass model architecture, training and refinement workflows, inference pipeline, and evaluation scripts are available at \url{https://github.com/littlepeachs/CatPass}.}

\section*{Acknowledgements}
We thank colleagues in computational catalysis and atomistic machine learning at Tsinghua University for constructive discussions and high-performance computing support enabling the CI-NEB data campaign and model training.

\section*{Author contributions}
X.W.\ conceived and supervised the project. W.L.\ led dataset curation, model architecture design, selective distillation experiments, statistical analysis, and manuscript preparation. H.C., J.Q., Z.W., Y.L., and L.Z.\ contributed to exposed-surface and adsorption-site dataset construction, benchmarking analyses, and manuscript revision. All authors discussed the results and approved the final manuscript.

\section*{Competing interests}
The authors declare no competing interests.

{\small\clearpage
\bibliography{references}}

% =============================================================================
% SUPPLEMENTARY INFORMATION (Immediately following Main References)
% =============================================================================
\clearpage
\setcounter{section}{0}
\setcounter{figure}{0}
\setcounter{table}{0}
\setcounter{equation}{0}
\renewcommand{\thefigure}{S\arabic{figure}}
\renewcommand{\thetable}{S\arabic{table}}
\renewcommand{\theequation}{S\arabic{equation}}
\renewcommand{\theHfigure}{S\arabic{figure}}
\renewcommand{\theHtable}{S\arabic{table}}
\renewcommand{\theHequation}{S\arabic{equation}}
\captionsetup[figure]{name=Supplementary Fig., labelfont={bf,sf}, font={small,sf}, labelsep=period}
\captionsetup[table]{name=Supplementary Table, labelfont={bf,sf}, font={small,sf}, labelsep=period}

\begin{center}
{\sffamily\bfseries\fontsize{16}{20}\selectfont Supplementary Information}\\[6pt]
{\sffamily\bfseries\normalsize Force-guided flow matching unlocks transition-state kinetics for heterogeneous catalyst discovery}\\[4pt]
{\sffamily\small Wentao Li, Honghao Chen, Jiangjie Qiu, Zemeng Wang, Yijun Li, Leyi Zhao, and Xiaonan Wang*}\\[2pt]
{\sffamily\footnotesize Department of Chemical Engineering, Tsinghua University, Beijing 100084, P.~R.~China \;|\; *Correspondence: wangxiaonan@tsinghua.edu.cn}
\end{center}
\vspace{4pt}

% Structured Contents Directory (modeled on CatAI-SI)
{\footnotesize
\renewcommand{\arraystretch}{1.16}
\setlength{\tabcolsep}{4.5pt}
\noindent\begin{tabularx}{\textwidth}{l|Y|l}
\toprule
\textbf{Section} & \textbf{Contents and numbered subsections} & \textbf{Display items} \\
\midrule
\tblbanner{3}{tblBlue}{Structured Contents Directory\;\normalfont(\textit{Supplementary Notes S1--S7; Supplementary Figs.~S1--S18; Tables~S1--S11})} \\
\textbf{S1} & \textbf{Periodic-Surface Generative Benchmarks \& Baseline Descriptions}: 1.1 Adaptation \& timing protocol; 1.2 Nine generators and one refinement control; 1.3 12-model Pareto benchmark overview & Fig.~\ref{fig:s1}; Table~\ref{tab:s1} \\
\textbf{S2} & \textbf{Physics-in-the-Loop Recycling \& Architecture Ablations}: 2.1 Weight-tied looping \& generator ablations; 2.2 Factorial Refiner supervision \& four-domain OOD transfer & Figs.~\ref{fig:s2}--\ref{fig:s4}; Tables~\ref{tab:s2}--\ref{tab:s4} \\
\textbf{S3} & \textbf{Depth--Data Scaling, Held-Out Test, \& Screening Throughput}: 3.1 32-epoch \& fixed-update scaling grid; 3.2 Held-out ID test \& NFE sweep; 3.3 Historical production \& supplementary H800 throughput & Figs.~\ref{fig:s5}--\ref{fig:s7}; Tables~\ref{tab:s5}--\ref{tab:s7} \\
\textbf{S4} & \textbf{First-Order Saddle-Point Hessian \& Bidirectional IRC Verification}: 4.1 Cumulative saddle \& bond-motion eigenvector audit; 4.2 Bidirectional Sella IRC connectivity & Figs.~\ref{fig:s8}--\ref{fig:s9}; Table~\ref{tab:s8} \\
\textbf{S5} & \textbf{Direct Barrier Prediction vs.\ Generative-Accelerated Simulation}: 5.1 Shared periodic endpoint-graph protocol; 5.2 Descriptions of 6 direct barrier predictors; 5.3 ID, OOD, \& multi-regime Pareto frontier & Figs.~\ref{fig:s10}--\ref{fig:s12}; Table~\ref{tab:s9} \\
\textbf{S6} & \textbf{Pareto Frontiers, Optimization, Refiner Transfer, \& Width Scaling}: 6.1--6.2 H800 batch-16 Pareto frontiers; 6.3 Full-validation timing; 6.4 Frozen Refiner transfer; 6.5 Refiner width ablation & Figs.~\ref{fig:s13}--\ref{fig:s18}; Tables~\ref{tab:s1}, \ref{tab:s10} \\
\textbf{S7} & \textbf{Complete 14-Step Literature DFT Benchmark Census}: 7.1 Exhaustive protocol \& display-selection criteria; 7.2 Full 14-step rankings vs.\ reaction energy, endpoint trees, and matched Test-ID cohorts & Table~\ref{tab:s11} \\
\bottomrule
\end{tabularx}
}
\clearpage\suppressfloats[t]

% =============================================================================
\section*{S1. Periodic-Surface Generative Transition-State Benchmarks and Baseline Descriptions}
% =============================================================================

\subsection*{1.1 Periodic-surface adaptation protocol, evaluation rules, and Pareto accounting}

To position the CatPass generative family (CatPass-Unified, CatPass-Cascade, and CatPass-Fast) against contemporary transition-state generation paradigms under a common periodic-surface protocol, we implemented periodic-boundary adaptations of nine external generative architectures---MolGEN-PBC\cite{tuo2026flow}, SaddleFlow\cite{baghishov2026materialssaddles}, CompactReactOT\cite{duan2025optimal}, OA-ReactDiff\cite{duan2023accurate}, TransTS\cite{zeng2026transts}, TS-DFM\cite{luo2026tsdfm}, ReCurveflow\cite{baek2026recurveflow}, UniTS-Gen-EGNN-PBC\cite{xu2026units}, and TSDiff\cite{kim2024diffusion}---together with the equilibrium-flow refinement baseline AEFM\cite{darouich2026aefm} initialized from frozen CatPass Pass-2 output $X$. All adapted models were trained on the identical 198,322-pathway CatPass-239k training set and evaluated single-candidate without oracle candidate selection or post-hoc outlier trimming across all 5,000 validation reactions. Every adaptation preserves exact three-dimensional periodic unit cells, atom-to-atom endpoint mapping, periodic minimum-image wrapping across cell boundaries, and strictly clamped subsurface slab coordinates ($\mathbf{v}_{\mathrm{fixed}} = \mathbf{0}$), without global center-of-mass subtraction or rigid alignment that would erase surface adsorption-site registry.

Accuracy metrics in Supplementary Fig.~\ref{fig:s1} and Supplementary Table~\ref{tab:s1} use all 5,000 validation reactions evaluated against the DPA4-Beta CI-NEB reference, retaining all finite extreme energies. Coordinate-generation latency in the 12-model Pareto benchmark (Supplementary Table~\ref{tab:s1} and Supplementary Figs.~\ref{fig:s13}--\ref{fig:s15}) was measured on a single dedicated NVIDIA H800 PCIe GPU at batch size~16 across the identical 64 matched validation pathways sorted by atom count (median across three warmed runs), starting from pre-relaxed endpoint geometries and energies and measuring amortized wall-clock time-to-coordinates---including online feature construction, coordinate reconstruction, and CatPass Refiner execution, while excluding final DPA4-Beta barrier scoring and Sella (Supplementary Fig.~\ref{fig:s7} includes final energy scoring on the same 64 pathways). External models use 20 network evaluations at archived best weights for timing and their latest available full 5,000-reaction validation checkpoints for accuracy (CompactReactOT epoch~80, OA-ReactDiff epoch~50, TS-DFM epoch~45, TransTS epoch~75, ReCurveflow epoch~85, SaddleFlow epoch~90, and completed epoch~100 for MolGEN-PBC, UniTS-Gen-EGNN-PBC, and TSDiff; ongoing external runs represent interim checkpoints). Unique deployed parameter counts include the Refiner and internal pretrained backbone weights (such as UMA-S-1.2 in SaddleFlow), count shared weights once, and exclude external frozen DPA4-Beta calculators and training-only auxiliary heads.

\subsection*{1.2 Descriptions of periodic-surface generative baseline models}

\paragraph{MolGEN-PBC\cite{tuo2026flow}.}
MolGEN formulates reaction-pathway and transition-state generation as conditional flow matching from a Gaussian prior directly to atomic coordinates conditioned on endpoint structures. Its equivariant coordinate-flow architecture learns continuous velocity fields that transport random prior samples into chemically plausible saddle geometries in a small number of deterministic integration steps without requiring sequential Markov-chain denoising. In our periodic-surface adaptation (11.63M parameters), we restrict the task to known reactant--product transition-state prediction, apply periodic minimum-image neighbor construction with clamped subsurface slab atoms, and evaluate single-candidate deterministic integration (no ground-truth candidate selection) from a fixed validation seed.

\paragraph{SaddleFlow\cite{baghishov2026materialssaddles}.}
SaddleFlow (introduced alongside the MaterialsSaddles corpus) is a native periodic flow-matching predictor designed specifically for saddle-point geometries in crystalline solids and surface reactions. Built atop a pretrained universal materials interatomic-potential backbone (UMA-S-1.2\cite{wood2025uma}), it conditions velocity prediction on periodic lattice structure and continuous flow time via FiLM modulation and an equivariant velocity head. In our adaptation (291.62M unique parameters including the UMA-S-1.2 backbone), we adopt the two-endpoint conditional recipe under the OC20 surface task, fine-tuning four backbone blocks alongside the time-conditioning layers and three-layer velocity head while clamping fixed subsurface atoms and omitting test-time dimer searches.

\paragraph{CompactReactOT\cite{duan2025optimal}.}
React-OT frames transition-state generation as deterministic optimal-transport flow matching that maps linear reactant--product interpolations directly to transition-state geometries via a multi-object SE(3)-equivariant LEFTNet backbone with cross-object message passing between reactant, transition-state, and product frames. Because explicit all-atom three-frame cross-edges scale quadratically on 80--106-atom catalytic slabs, our periodic-surface adaptation (CompactReactOT, 10.75M parameters) places movable surface and adsorbate atoms inside the three-object periodic LEFTNet with multi-image minimum-image edges while supplying the clamped subsurface slab through a dedicated fixed-slab bulk context encoder.

\paragraph{OA-ReactDiff\cite{duan2023accurate}.}
OA-ReactDiff is an object-aware $SE(3)$-equivariant diffusion model originally introduced for elementary molecular reactions, representing reactant, transition-state, and product geometries as coupled geometric objects that exchange scalar context while preserving separate rotational symmetries within a unified coordinate frame. For periodic heterogeneous catalysis (10.75M parameters), we apply conditional inpainting with reactant, product, and subsurface slab coordinates clamped in the shared periodic unit cell, restricting stochastic reverse diffusion strictly to movable surface and adsorbate atoms under single-candidate sampling without external confidence ranking.

\paragraph{TransTS\cite{zeng2026transts}.}
TransTS is a reaction-transformation-aware flow-matching model that explicitly encodes structural and bonding changes between reactant and product endpoints to guide transition-state coordinate transport. By highlighting atoms and interatomic pairs whose coordination environments change most strongly across the reaction, the architecture concentrates capacity on the active reaction core. In our periodic-surface adaptation (10.80M parameters), metal--adsorbate and intra-adsorbate contact changes are inferred automatically from periodic reactant and product geometries using distance criteria without manual bond orders or ground-truth transition-state alignments, achieving the fastest per-reaction generation latency in the 12-model benchmark (16.24~ms).

\paragraph{TS-DFM\cite{luo2026tsdfm}.}
TS-DFM performs generative flow matching directly in internal interatomic distance geometry rather than Cartesian coordinates, transporting the mean reactant--product pairwise distance matrix toward the transition-state distance matrix before reconstructing three-dimensional atomic coordinates via numerical optimization. Because pairwise distances are inherently $E(3)$-invariant, the network operates cleanly on scalar edge representations. In our periodic adaptation (5.17M parameters), we retain the distance-flow architecture with periodic neighbor images and fixed subsurface anchor distances, followed by batched periodic L-BFGS coordinate recovery (60 iterations initialized from the periodic midpoint $M$, with reconstruction latency included in the reported 232.90~ms generation time).

\paragraph{ReCurveflow\cite{baek2026recurveflow}.}
ReCurveflow extends flow matching beyond linear midpoint interpolation by training a neural velocity field along curved spline trajectories fitted to full reaction paths, augmented with off-manifold correction terms that pull perturbed intermediates back onto the reaction curve. In our periodic adaptation (11.62M parameters), full 10-image training CI-NEB bands are unpacked in time and fitted with peak-aligned periodic splines strictly inside the training split (zero validation band access), and inference integrates deterministically to the prescribed peak time to emit a single transition-state geometry per reaction (33.67~ms).

\paragraph{UniTS-Gen-EGNN-PBC\cite{xu2026units}.}
The published UniTS-Gen framework uses a higher-degree $SE(3)$-equivariant denoising network (HiEGNN) conditioned on two-dimensional reactant graphs and reactive-site indices for automated mechanistic exploration in organic synthesis. In our lightweight periodic-surface adaptation (UniTS-Gen-EGNN-PBC, 0.69M parameters), we replace HiEGNN with a compact $E(n)$-equivariant graph neural network (EGNN) over periodic endpoint contact graphs and infer reactive centers automatically from reactant--product bond and surface-contact changes without manual labels (retaining an explicit unknown-center class whenever topological changes are subtle), diffusing only movable coordinates relative to the clamped slab.

\paragraph{TSDiff\cite{kim2024diffusion}.}
TSDiff is an early denoising diffusion probabilistic model that generates three-dimensional transition-state conformations from two-dimensional condensed reaction graphs via equivariant message passing over bond-change features. In our periodic-surface adaptation (2.75M parameters), reactant and product surface contact graphs and clamped subsurface coordinates serve as conditioning inputs while reverse coordinate diffusion updates movable surface and adsorbate atoms across 20 evaluation steps; without explicit steric or force feedback, stochastic coordinate noise frequently induces severe metal--adsorbate overlaps on dense metallic slabs.

\paragraph{AEFM\cite{darouich2026aefm}.}
AEFM (Adaptive Equilibrium Flow Matching) learns an equilibrium-refinement flow that maps approximate initial transition-state guesses toward converged saddle structures using prior noise scales calibrated to the empirical error distribution of the initial predictor. Rather than generating from scratch, AEFM serves as a direct learned-refinement comparator to our single-step polar-vector Refiner: we freeze the identical epoch-32 CatPass Pass-2 generator outputs $X$ (after collision rescue), calibrate the adaptive prior on training-set residuals, and train AEFM for 5 epochs on the identical CatPass-239k training corpus.

\subsection*{1.3 Benchmark summary across 12 generative models and classical references}

\begin{figure}[tbp]
  \centering
  \includegraphics[width=0.96\linewidth, keepaspectratio]{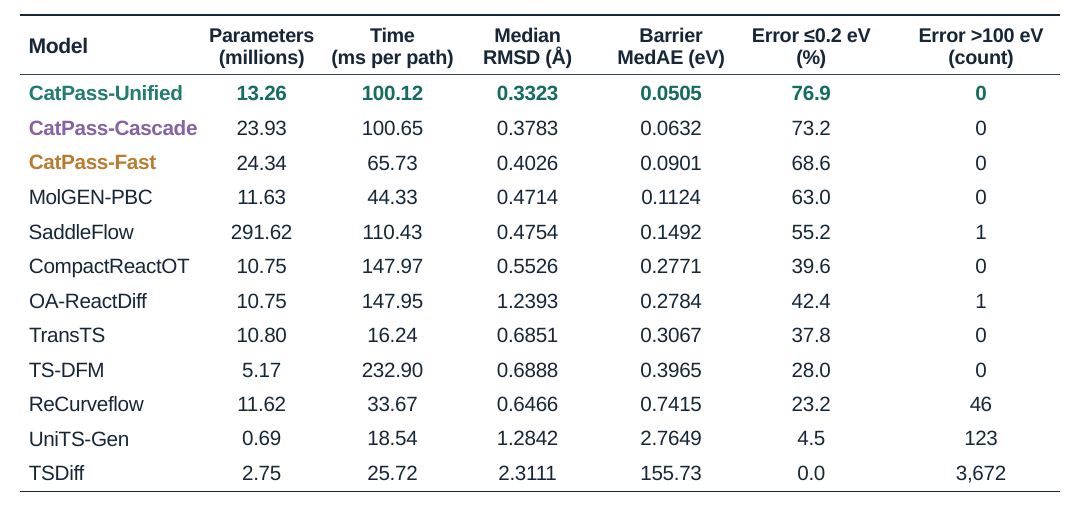}
  \caption{\textbf{Periodic-surface transition-state generation benchmark across 12 models on 5,000 validation reactions.}
  Barrier median absolute error (MedAE), median periodic adsorbate RMSD, $\le 0.2$~eV hit rate, and count of errors $>100$~eV across all 5,000 validation reactions relative to DPA4-Beta CI-NEB (one candidate per path, all errors retained; latest available validation per model including ongoing external runs). Coordinate-generation time reports amortized milliseconds per path on one NVIDIA H800 PCIe GPU at batch size~16 across 64 matched paths sorted by atom count (median of three warmed runs), including online features and CatPass refinement while excluding final energy scoring (Supplementary Fig.~\ref{fig:s7} includes final energy scoring); parameter counts include internal pretrained weights (UMA-S-1.2 in SaddleFlow) and exclude external frozen DPA4-Beta calculators and training-only heads.}
  \label{fig:s1}
\end{figure}

Supplementary Fig.~\ref{fig:s1} and Supplementary Table~\ref{tab:s1} summarize all 12 generative transition-state models alongside zero-shot Refiner transfer, unrefined generator output, classical interpolation, local Sella optimization, and equilibrium-flow references on the 5,000-reaction validation set (six external generators are reported at interim checkpoints spanning 45--90 epochs, and the comparison is scoped to the evaluated checkpoints). Across all 12 evaluated checkpoints, CatPass-Unified achieves the lowest median adsorbate RMSD (0.3323~\AA{}), lowest median barrier error (0.0505~eV), and highest $\le 0.20$~eV hit rate (76.9\%) with zero $>100$~eV steric failures, using 13.26M deployed parameters at 100.12~ms per structure (batch~16). CatPass-Cascade (23.93M, 100.65~ms, 0.0632~eV MedAE, 0.3783~\AA{}) and CatPass-Fast (24.34M, 65.73~ms, 0.0901~eV MedAE, 0.4026~\AA{}) occupy the next two ranks, also with zero catastrophic energy failures. Among external periodic adaptations, completed MolGEN-PBC (11.63M, 44.33~ms) achieves the lowest barrier MedAE (0.1124~eV, 0.4714~\AA{} median RMSD, 63.0\% $\le 0.20$~eV), followed by interim checkpoints of UMA-backed SaddleFlow (291.62M, epoch~90: 0.1492~eV MedAE, 0.4754~\AA{} median / 0.629~\AA{} mean RMSD, 110.43~ms), CompactReactOT (epoch~80: 0.2771~eV), OA-ReactDiff (epoch~50: 0.2784~eV), TransTS (epoch~75: 0.3067~eV in 16.24~ms), and TS-DFM (epoch~45: 0.3965~eV). Applying our frozen Unified Refiner zero-shot to MolGEN-PBC candidates lowers validation MedAE from 0.1124 to 0.0845~eV (68.1\% $\le 0.20$~eV; Supplementary Section~6.4). By contrast, some external generators produced large barrier errors (46 failures $>100$~eV for ReCurveflow, 123 for UniTS-Gen-EGNN-PBC, and 3,672 for TSDiff), while AEFM refinement of the identical frozen Pass-2 generator $X$ yields 0.3934~eV MedAE compared with 0.0505~eV for our energy-supervised Refiner. Detailed two-dimensional Pareto frontier analyses across generation latency, structural error, barrier error, and parameter count follow in Supplementary Section~S6 (Supplementary Figs.~\ref{fig:s13}--\ref{fig:s15}).

\begin{table}[tbp]
\centering
\scriptsize
\renewcommand{\arraystretch}{1.16}
\setlength{\tabcolsep}{3.6pt}
\begin{threeparttable}
\caption{\textbf{Twelve-model generative Pareto-frontier benchmark and classical references on 5,000 CatPass-239k validation reactions.}}
\label{tab:s1}
\begin{tabularx}{\textwidth}{Y|rr|rr|rr|c}
\toprule
\multirow{2}{*}{\textbf{Model (periodic surface adaptation)}} & \multicolumn{2}{c|}{\textbf{Scale \& latency\tnote{a}}} & \multicolumn{2}{c|}{\textbf{Median error}} & \multicolumn{2}{c|}{\textbf{Reliability}} & \multirow{2}{*}{\textbf{Pareto\tnote{b}}} \\
 & Params (M) & Time (ms) & RMSD (\AA{}) & MedAE (eV) & $\le 0.2$\,\% & $>100$\,eV & \\
\midrule
\tblbanner{8}{tblMint}{CatPass force-guided generative models\;\normalfont(\textit{H800 batch~16, 64 paths; times include Refiner, exclude final scoring})} \\
\textbf{CatPass-Unified} & \textbf{13.26} & 100.12 & \textbf{0.3323} & \textbf{0.0505} & \textbf{76.9} & \textbf{0} & \textbf{T--R, T--E, R--E} \\
CatPass-Cascade & 23.93 & 100.65 & 0.3783 & 0.0632 & 73.2 & 0 & -- \\
CatPass-Fast & 24.34 & 65.73 & 0.4026 & 0.0901 & 68.6 & 0 & \textbf{T--R, T--E} \\
\midrule
\tblbanner{8}{tblBlue}{External periodic-surface generative adaptations\;\normalfont(\textit{9 models in Pareto comparison; single candidate; latest validation})} \\
MolGEN-PBC\cite{tuo2026flow} (E100) & 11.63 & 44.33 & 0.4714 & 0.1124 & 63.0 & 0 & \textbf{T--R, T--E} \\
SaddleFlow\cite{baghishov2026materialssaddles} (E90)\tnote{c} & 291.62 & 110.43 & 0.4754 & 0.1492 & 55.2 & 1 & -- \\
CompactReactOT\cite{duan2025optimal} (E80) & 10.75 & 147.97 & 0.5526 & 0.2771 & 39.6 & 0 & -- \\
OA-ReactDiff\cite{duan2023accurate} (E50) & 10.75 & 147.95 & 1.2393 & 0.2784 & 42.4 & 1 & -- \\
TransTS\cite{zeng2026transts} (E75) & 10.80 & \textbf{16.24} & 0.6851 & 0.3067 & 37.8 & 0 & \textbf{T--R, T--E} \\
TS-DFM\cite{luo2026tsdfm} (E45) & 5.17 & 232.90 & 0.6888 & 0.3965 & 28.0 & 0 & -- \\
ReCurveflow\cite{baek2026recurveflow} (E85) & 11.62 & 33.67 & 0.6466 & 0.7415 & 23.2 & 46 & \textbf{T--R} \\
UniTS-Gen-EGNN-PBC\cite{xu2026units} (E100)\tnote{e} & \textbf{0.69} & 18.54 & 1.2842 & 2.7649 & 4.5 & 123 & -- \\
TSDiff\cite{kim2024diffusion} (E100) & 2.75 & 25.72 & 2.3111 & 155.73 & 0.0 & 3,672 & -- \\
\midrule
\tblbanner{8}{tblCream}{Refiner transfer, unrefined generator, and classical references\;\normalfont(\textit{excluded from 12-model Pareto frontier set})} \\
MolGEN + Unified Refiner\tnote{d} & 12.92 & -- & 0.4568 & 0.0845 & 68.1 & 0 & -- \\
CatPass generator ($X$, unrefined) & 11.97 & -- & 0.3448 & 0.1057 & 64.9 & 0 & -- \\
AEFM on $X$\cite{darouich2026aefm} (5 ep) & -- & -- & 0.4611 & 0.3934 & 26.5 & 0 & -- \\
Cascade + Sella (1 step) & 23.59 & -- & 0.3720 & 0.0532 & 72.5 & 0 & -- \\
Linear $M$ + Sella (10 steps) & -- & -- & -- & 0.5522 & 29.3 & 315 & -- \\
IDPP midpoint (3-image) & -- & -- & -- & 1.7589 & 4.7 & 0 & -- \\
Linear midpoint $M$ & -- & -- & 0.9520 & 4.4607 & 5.4 & 390 & -- \\
\bottomrule
\end{tabularx}
\begin{tablenotes}
\scriptsize
\item[a] Amortized H800 PCIe batch-16 coordinate-generation time over 64 matched validation paths sorted by atom count (median of three warmed runs), including online features, coordinate reconstruction, and CatPass refinement while excluding final DPA4-Beta barrier scoring. External generators use 20 evaluations at archived best checkpoints for timing and latest full 5,000-path validation epochs (parentheses) for accuracy. Unique parameter counts exclude frozen DPA4-Beta calculators and training-only auxiliary heads.
\item[b] Non-dominated membership across the three two-dimensional Pareto projections in Supplementary Figs.~\ref{fig:s13}--\ref{fig:s15}: T--R (time vs.\ median RMSD), T--E (time vs.\ barrier MedAE), and R--E (median RMSD vs.\ barrier MedAE).
\item[c] Includes internal pretrained UMA-S-1.2 backbone weights (291.62M unique parameters total).
\item[d] Zero-shot application of the frozen width-256 CatPass-Unified Refiner (1.29M) to MolGEN-PBC E100 candidates without retraining (see Supplementary Fig.~\ref{fig:s17} and Supplementary Table~\ref{tab:s10}).
\item[e] Lightweight periodic EGNN adaptation (0.69M parameters) replacing the higher-degree HiEGNN denoising backbone of the published UniTS-Gen framework (Supplementary Section~1.2).
\end{tablenotes}
\end{threeparttable}
\end{table}

\clearpage\suppressfloats[t]
% =============================================================================
\section*{S2. Physics-in-the-Loop Recycling and Controlled Architecture Ablations}
% =============================================================================

To isolate how weight-tied multi-pass looping, online interatomic force feedback, and energy-supervised refinement each contribute to kinetic fidelity without confounding generator and refiner budgets, we ran two matched ablation suites on CatPass-239k (Supplementary Figs.~\ref{fig:s2}--\ref{fig:s4} and Supplementary Tables~\ref{tab:s2}--\ref{tab:s4}).

\subsection*{2.1 Weight-tied physics-in-the-loop recycling and matched 26-epoch generator ablations}

Weight-tied iterative computation has emerged across distinct branches of artificial intelligence as an efficient route to expand effective reasoning depth without multiplying parameters. In language modeling, studies of looped latent reasoning\cite{saunshi2025looped,zhu2025looplm} and Loop Transformers such as GLM-5.4\cite{zai2026loop} (which applies gated progressive residual updates across looped layers) iteratively reapply a shared block of transformer layers to hidden representations. In structural biology and quantum chemistry, AlphaFold2\cite{jumper2021highly} recycles structure-derived representations and pair features back into the same Evoformer trunk, while Uni-Mol+\cite{lu2024unimolplus} repeatedly refines three-dimensional molecular conformations through weight-shared coordinate updates. CatPass adapts this loop architecture to periodic surface transition states while adding a decisive physical distinction: between Pass~1 and Pass~2 of the shared Flow-DiT backbone, the intermediate three-dimensional draft $Q$ is evaluated directly on a frozen machine-learning interatomic potential (DPA4-Beta). Rather than relying solely on latent self-refinement or coordinate residuals, the second pass receives explicit atomic forces $\mathbf{F}(Q)$, local environment descriptors $\mathbf{h}(Q)$, and relative energy $\Delta E_Q$ through a gated residual readout ($g_Q$), exposing sub-angstrom metal--adsorbate clashes that are invisible in coordinate space alone.

\begin{figure}[tbp]
  \centering
  \includegraphics[width=0.96\linewidth, keepaspectratio]{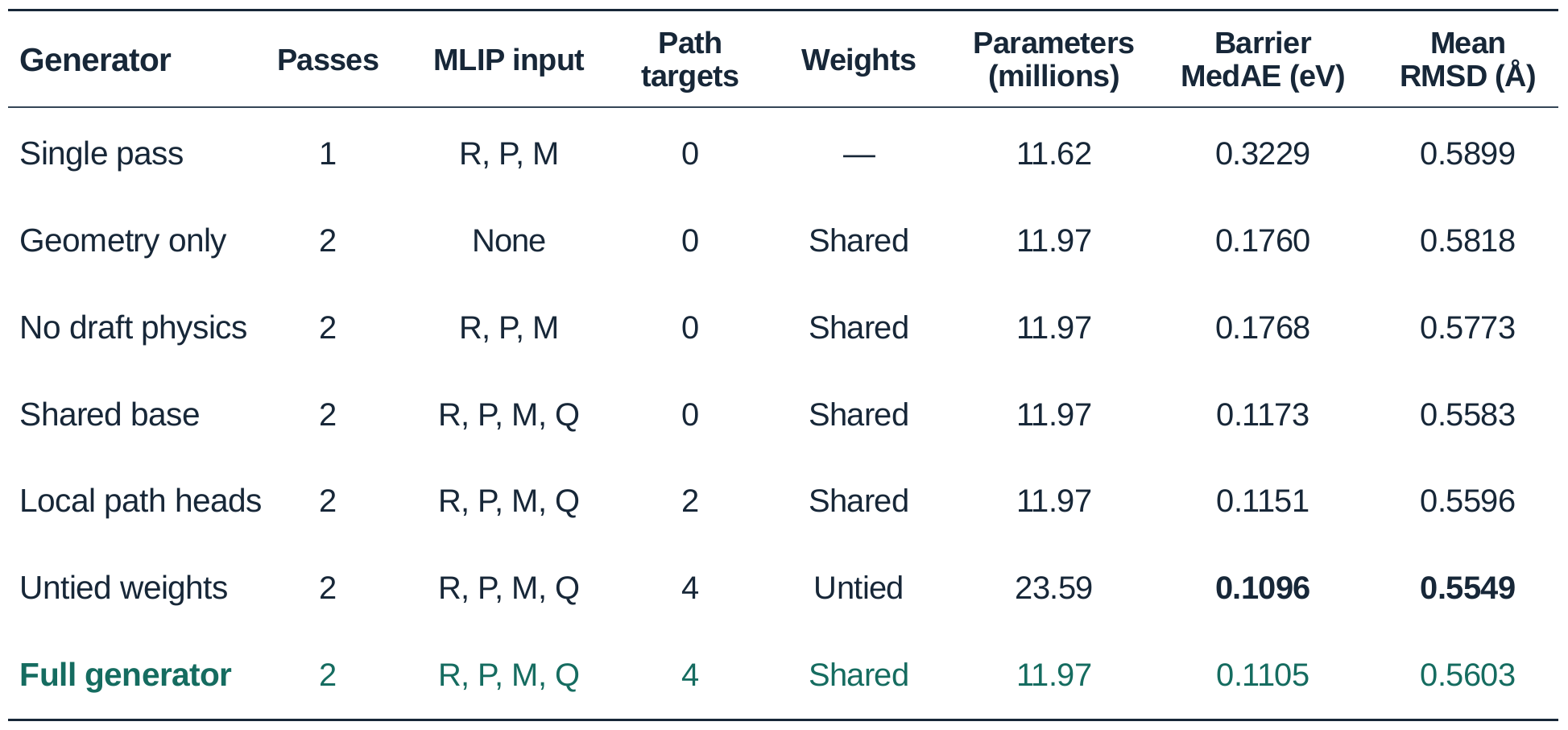}
  \caption{\textbf{Controlled generator component ablations at a common 26-epoch checkpoint.}
  Unrefined generator validation MedAE and mean adsorbate RMSD across 5,000 validation reactions at epoch~26 (80,574 updates), comparing pass count, MLIP input structures ($R$, reactant; $P$, product; $M$, midpoint; $Q$, Pass-1 draft), training-only CI-NEB path targets (0, 2 local [tangent and adjacent offsets], or all 4), and shared versus untied backbone weights. Inference parameter counts exclude training-only heads; the single-pass, untied-weight, and local-head runs had 4, 1, and 1 errors $>100$~eV, respectively (all paths retained).}
  \label{fig:s2}
\end{figure}

Seven periodic Flow-DiT generator variants compared at a common 26-epoch checkpoint (80,574 updates; unrefined outputs only, $5$ evaluations for single-pass and $5+5$ for two-pass; Supplementary Fig.~\ref{fig:s2} and Supplementary Table~\ref{tab:s2}) dissect this progression quantitatively. Introducing weight-tied two-pass geometry-only recycling cuts validation MedAE from 0.3229~eV (single pass with endpoint/midpoint MLIP features; 0.5899~\AA{} mean RMSD, 4 failures $>100$~eV) to 0.1760~eV (zero failures $>100$~eV), mirroring coordinate-only iterative refinement. Supplying static endpoint and midpoint MLIP features without draft feedback leaves MedAE unchanged at 0.1768~eV, confirming that static physics outside the loop cannot diagnose clashes created during generation. By contrast, placing online DPA4-Beta feedback at the draft saddle $Q$ inside the loop drives validation MedAE down by a further 33.7\% to 0.1173~eV without auxiliary path heads, improving to 0.1151~eV with two local heads and 0.1105~eV with all four CI-NEB path heads (zero $>100$~eV failures). Comparing the full weight-tied generator (11.97M deployed parameters, 0.1105~eV MedAE) against untied two-pass weights (23.59M parameters, 0.1096~eV MedAE, 1 failure $>100$~eV) shows that parameter sharing cuts deployed generator size by 49.3\% with only a 0.0010~eV MedAE gap at epoch~26. At epoch~27 (both runs zero $>100$~eV failures), untied versus shared weights achieve MedAE 0.1091 vs.\ 0.1122~eV and MAE 0.3929 vs.\ 0.4285~eV, with paired 3,000-resample material-cluster bootstrap intervals across 1,932 validation materials giving $\Delta\mathrm{MAE} = -0.0356$~$[-0.0848, +0.0111]$~eV and $\Delta\mathrm{RMSD} = -0.0068$~$[-0.0150, +0.0011]$~\AA{}, both spanning zero.

\begin{table}[tbp]
\centering
\scriptsize
\renewcommand{\arraystretch}{1.18}
\setlength{\tabcolsep}{4pt}
\begin{threeparttable}
\caption{\textbf{Generator component ablation metrics on 5,000 validation reactions at epoch~26 (80,574 updates, unrefined output).}}
\label{tab:s2}
\begin{tabularx}{\textwidth}{Y|clccr|rrcc}
\toprule
\multirow{2}{*}{\textbf{Generator variant}} & \multicolumn{5}{c|}{\textbf{Architecture configuration}} & \multicolumn{4}{c}{\textbf{Validation accuracy (eV, \AA{})}} \\
 & Passes & MLIP input & Heads & Weights & Params & MedAE & $\le 0.2$\,\% & RMSD mean / med. & $>100$\,eV \\
\midrule
\tblbanner{10}{tblCream}{Pass count and MLIP physics-feedback progression\;\normalfont(\textit{no auxiliary CI-NEB path heads})} \\
Single pass & 1 & $R, P, M$ & 0 & -- & 11.62M & 0.3229 & 37.20 & 0.5899 / 0.4213 & 4 \\
Geometry only & 2 & None & 0 & Shared & 11.97M & 0.1760 & 53.50 & 0.5818 / 0.3894 & 0 \\
No draft physics & 2 & $R, P, M$ & 0 & Shared & 11.97M & 0.1768 & 54.12 & 0.5773 / 0.3815 & 0 \\
Shared base & 2 & $R, P, M, Q$ & 0 & Shared & 11.97M & 0.1173 & 62.92 & 0.5583 / 0.3573 & 0 \\
\midrule
\tblbanner{10}{tblMint}{CI-NEB path supervision and weight sharing\;\normalfont(\textit{two-pass with online draft feedback at $Q$})} \\
Local path heads & 2 & $R, P, M, Q$ & 2\tnote{a} & Shared & 11.97M & 0.1151 & 62.44 & 0.5596 / 0.3548 & 1 \\
Untied weights\tnote{b} & 2 & $R, P, M, Q$ & 4 & Untied & 23.59M & \textbf{0.1096} & \textbf{64.40} & \textbf{0.5549 / 0.3523} & 1 \\
\rowcolor{tblRowHi}
\textbf{Full generator\tnote{b}} & \textbf{2} & \textbf{$R, P, M, Q$} & \textbf{4} & \textbf{Shared} & \textbf{11.97M} & 0.1105 & 63.02 & 0.5603 / 0.3538 & \textbf{0} \\
\bottomrule
\end{tabularx}
\begin{tablenotes}
\scriptsize
\item[a] Retains adsorbate tangent and adjacent-image offsets while omitting transition-state contacts and peak index.
\item[b] Deployed parameters exclude training-only path heads. At epoch~27 (both zero $>100$~eV failures), untied vs.\ shared finite MAEs are 0.3929 vs.\ 0.4285~eV (MedAE 0.1091 vs.\ 0.1122~eV); 3,000-resample material-cluster 95\% CIs on $\Delta\mathrm{MAE}$ ($[-0.0848, +0.0111]$~eV) and $\Delta\mathrm{RMSD}$ ($[-0.0150, +0.0011]$~\AA{}) both span zero.
\end{tablenotes}
\end{threeparttable}
\end{table}

\subsection*{2.2 Refiner supervision ablations and four-domain OOD transfer}

\begin{figure}[tbp]
  \centering
  \includegraphics[width=0.94\linewidth, keepaspectratio]{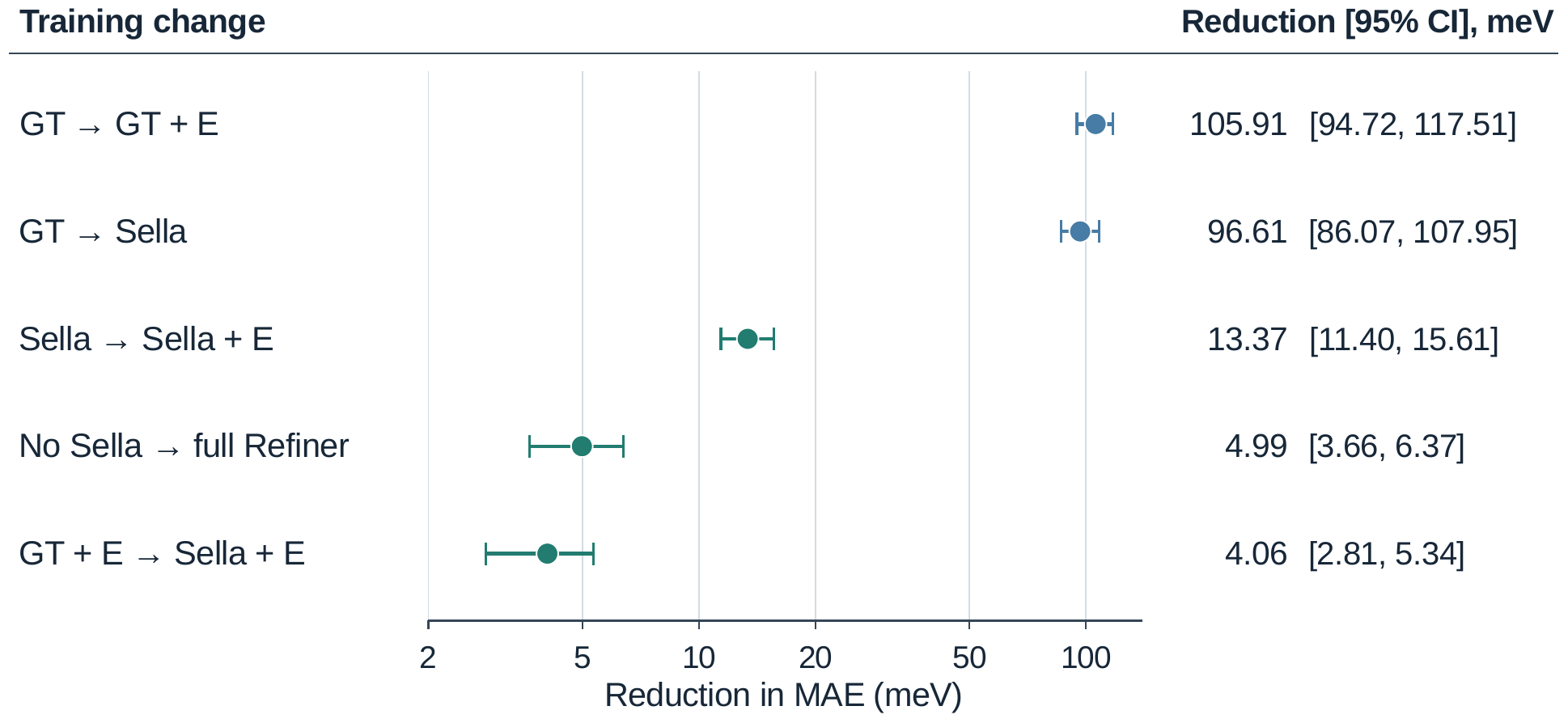}
  \caption{\textbf{Paired validation MAE reductions across controlled Refiner supervision signals.}
  Arrows denote changes from control to tested supervision condition: reference geometry (GT), five-step Sella coordinates (Sella), explicit analytical energy loss (E), and Sella-free training removing both Sella targets and the Sella eligibility mask/trust weights (No Sella). Points show paired MAE reductions (meV, logarithmic axis) across 5,000 validation reactions with 95\% confidence intervals from 3,000 bootstrap resamples of 1,932 material clusters (all runs share the frozen epoch-32 generator, width-256 Refiner, and five-epoch budget).}
  \label{fig:s3}
\end{figure}

\begin{figure}[tbp]
  \centering
  \includegraphics[width=0.94\linewidth, keepaspectratio]{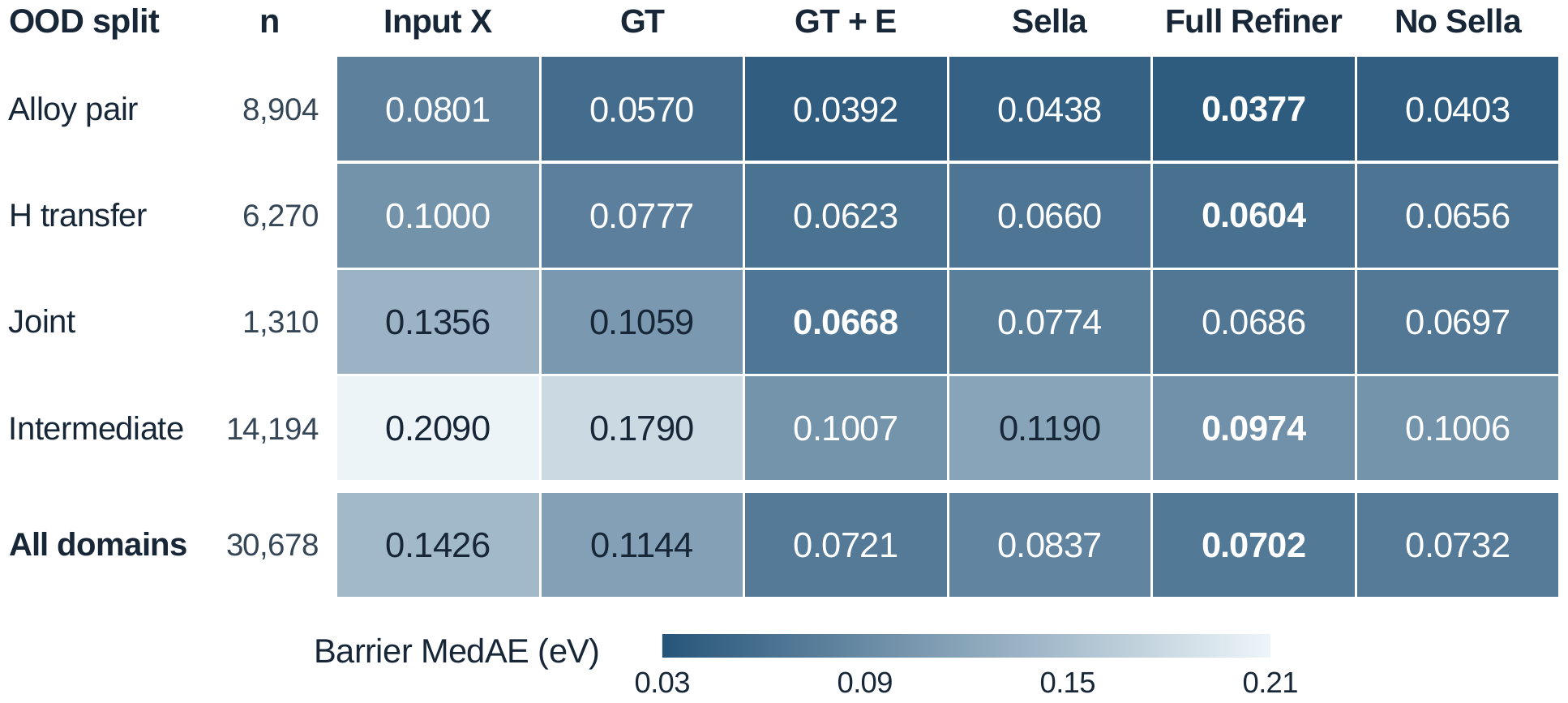}
  \caption{\textbf{Refiner supervision transfer across all four CatPass-239k OOD domains ($n=30{,}678$).}
  Median barrier error (eV) for unrefined generator input $X$, the four matched factorial Refiner arms (GT, GT + E, Sella, Full Refiner), and the Sella-free control (No Sella, also removing the Sella mask) across Alloy pair ($n=8{,}904$), H~transfer ($n=6{,}270$), Joint ($n=1{,}310$), Intermediate ($n=14{,}194$), and their union ($n=30{,}678$). Darker shading indicates lower error on a shared color scale; bold entries mark the row minimum.}
  \label{fig:s4}
\end{figure}

Five matched width-256 Refiner runs were trained for 5 epochs from the identical frozen epoch-32 shared generator outputs (after rescue) and evaluated with paired 3,000-resample material-cluster bootstrap intervals (1,932 unique validation materials; 3,191 unique OOD materials; Supplementary Figs.~\ref{fig:s3}--\ref{fig:s4} and Supplementary Tables~\ref{tab:s3}--\ref{tab:s4}). Four arms form a 2$\times$2 factorial design sharing the exact Sella eligibility mask and trust weights: reference geometry without energy loss (GT), reference geometry with explicit 0.08-weighted analytical energy loss (GT + E), Sella geometry without energy loss (Sella), and the full Sella-plus-energy protocol (Full Refiner). A fifth arm (No Sella) removes both Sella coordinates and the Sella eligibility mask altogether, training purely on reference geometry and analytical energy loss.

On validation (Supplementary Fig.~\ref{fig:s3} and Supplementary Table~\ref{tab:s3}), adding energy supervision to reference geometry delivers the single largest MAE reduction ($105.91$~meV, CI $[94.72, 117.51]$~meV; win rate 69.7\%), closely followed by replacing reference coordinates with Sella targets without energy loss ($96.61$~meV, CI $[86.07, 107.95]$~meV; win rate 64.1\%). Adding energy supervision on top of Sella targets removes a further $13.37$~meV ($[11.40, 15.61]$~meV), while switching from reference to Sella targets once energy loss is present adds $4.06$~meV ($[2.81, 5.34]$~meV), and the full Sella protocol improves over completely removing Sella by $4.99$~meV ($[3.66, 6.37]$~meV). Crucially, every supervision gain transfers cleanly across all 30,678 four-domain OOD pathways (Supplementary Fig.~\ref{fig:s4} and Supplementary Table~\ref{tab:s4}): Full Refiner lowers pooled OOD MedAE from 0.1426~eV (unrefined $X$) to 0.0702~eV (0.1781~eV MAE), beating GT+E by 2.63~meV ($[2.07, 3.16]$~meV) and completely Sella-free training by 3.45~meV ($[2.91, 4.03]$~meV; 0.0732~eV MedAE), with only a $+0.0028$~\AA{} trade-off in mean adsorbate RMSD. On the smaller Joint OOD split ($n=1{,}310$), GT+E edges Full Refiner in median error (0.0668 vs.\ 0.0686~eV), whereas Full Refiner leads in MAE across all four domains.

\begin{table}[tbp]
\centering
\scriptsize
\renewcommand{\arraystretch}{1.18}
\setlength{\tabcolsep}{4pt}
\begin{threeparttable}
\caption{\textbf{Refiner supervision ablations (epoch~5, width~256) and paired material-cluster bootstrap contrasts on 5,000 validation paths.}}
\label{tab:s3}
\begin{tabularx}{\textwidth}{l|rrrr|c|Y}
\toprule
\multirow{2}{*}{\textbf{Refiner arm}} & \multicolumn{4}{c|}{\textbf{Barrier error (eV)}} & \textbf{Geometry (\AA{})} & \multirow{2}{*}{\textbf{Supervision components}} \\
 & MAE & MedAE & P90 & $\le 0.2$\,\% & RMSD mean / med. & \\
\midrule
\tblbanner{7}{tblMint}{a.\ Individual 5-epoch Refiner checkpoints from frozen epoch-32 generator $X$\;\normalfont(\textit{zero $>100$~eV failures})} \\
Unrefined input $X$ & 0.3847 & 0.1058 & 0.7660 & 64.94 & 0.5594 / 0.3448 & Frozen Pass-2 generator (after rescue) \\
GT (no energy) & 0.2740 & 0.0784 & 0.7504 & 67.80 & 0.5502 / 0.3344 & Reference target + Sella mask/trust \\
GT + E & 0.1681 & 0.0521 & 0.4676 & 75.92 & 0.5514 / 0.3351 & Reference target + energy loss + mask \\
Sella (no energy) & 0.1774 & 0.0589 & 0.4831 & 74.60 & 0.5518 / 0.3313 & 5-step Sella target + mask/trust \\
No Sella & 0.1690 & 0.0539 & 0.4662 & 75.98 & \textbf{0.5499} / \textbf{0.3311} & Reference target + energy loss (no mask) \\
\rowcolor{tblRowHi}
\textbf{Full Refiner} & \textbf{0.1640} & \textbf{0.0498} & \textbf{0.4582} & \textbf{76.84} & 0.5523 / 0.3327 & \textbf{Sella target + energy loss + mask} \\
\bottomrule
\end{tabularx}
\vspace{4pt}
\begin{tabularx}{\textwidth}{l|rrrr|c|Y}
\toprule
\multirow{2}{*}{\textbf{Paired contrast}} & \multicolumn{4}{c|}{\textbf{Barrier MAE reduction (meV)}} & \textbf{Geometry (m\AA{})} & \multirow{2}{*}{\textbf{Effect isolated}} \\
 & $\Delta$MAE & 95\% CI & Rel.\ gain & Win\,\% & $\Delta$RMSD [95\% CI] & \\
\midrule
\tblbanner{7}{tblBlue}{b.\ Paired validation MAE reductions\;\normalfont(\textit{$\Delta\mathrm{MAE} = \mathrm{MAE}_{\mathrm{old}} - \mathrm{MAE}_{\mathrm{new}}$; 3,000 material-cluster resamples})} \\
GT $\to$ GT + E & \textbf{+105.91} & $[94.72, 117.51]$ & 38.7\% & 69.66 & $+1.21\,[0.99, 1.43]$ & Add energy loss to reference targets \\
GT $\to$ Sella & \textbf{+96.61} & $[86.07, 107.95]$ & 35.3\% & 64.06 & $+1.56\,[1.13, 2.00]$ & Use Sella targets without energy loss \\
Sella $\to$ Full Refiner & \textbf{+13.37} & $[11.40, 15.61]$ & 7.5\% & 64.06 & $+0.50\,[0.34, 0.66]$ & Add energy loss to Sella targets \\
No Sella $\to$ Full Refiner & \textbf{+4.99} & $[3.66, 6.37]$ & 3.0\% & 58.34 & $+2.31\,[1.91, 2.72]$ & Full Sella protocol vs.\ no Sella \\
GT + E $\to$ Full Refiner & \textbf{+4.06} & $[2.81, 5.34]$ & 2.4\% & 55.80 & $+0.85\,[0.49, 1.21]$ & Switch to Sella with energy loss \\
\bottomrule
\end{tabularx}
\begin{tablenotes}
\scriptsize
\item Note: The deployed CatPass-Unified Refiner reported in the Main Text (0.1639~eV MAE, 0.0505~eV MedAE) was selected at epoch~4 by minimum validation MAE; Supplementary Tables~\ref{tab:s3} and~\ref{tab:s10}c report matched epoch-5 checkpoints (0.1640~eV MAE, 0.0498~eV MedAE for Full Refiner) to equalize the five-epoch training budget across all Refiner ablations.
\end{tablenotes}
\end{threeparttable}
\end{table}

\begin{table}[tbp]
\centering
\scriptsize
\renewcommand{\arraystretch}{1.18}
\setlength{\tabcolsep}{3.5pt}
\begin{threeparttable}
\caption{\textbf{Four-domain OOD Refiner transfer metrics (MAE / MedAE in eV) and paired 3,000-resample OOD MAE contrasts ($n=30{,}678$).}}
\label{tab:s4}
\begin{tabularx}{\textwidth}{Yr|c|cccc|c}
\toprule
\multirow{2}{*}{\textbf{OOD domain}} & \multirow{2}{*}{\textbf{$n$}} & \textbf{Unrefined} & \multicolumn{4}{c|}{\textbf{Matched 2$\times$2 factorial Refiner arms (eV)}} & \textbf{Sella-free} \\
 & & Input $X$ & GT & GT + E & Sella & \textbf{Full Refiner} & No Sella \\
\midrule
\tblbanner{8}{tblMint}{a.\ Domain-level OOD transfer\;\normalfont(\textit{MAE / MedAE in eV across all 30,678 OOD paths})} \\
Alloy pair & 8,904 & 0.3557 / 0.0801 & 0.2358 / 0.0570 & 0.1455 / 0.0392 & 0.1537 / 0.0438 & \textbf{0.1427 / 0.0377} & 0.1462 / 0.0403 \\
H transfer & 6,270 & 0.2454 / 0.1000 & 0.2180 / 0.0777 & 0.1764 / 0.0623 & 0.1836 / 0.0660 & \textbf{0.1751 / 0.0604} & 0.1780 / 0.0656 \\
Joint & 1,310 & 0.4025 / 0.1356 & 0.2775 / 0.1059 & 0.1644 / \textbf{0.0668} & 0.1749 / 0.0774 & \textbf{0.1639} / 0.0686 & 0.1658 / 0.0697 \\
Intermediate & 14,194 & 0.5638 / 0.2090 & 0.3737 / 0.1790 & 0.2062 / 0.1007 & 0.2249 / 0.1190 & \textbf{0.2029 / 0.0974} & 0.2067 / 0.1006 \\
\rowcolor{tblRowHi}
\textbf{All OOD (pooled)} & \textbf{30,678} & 0.4314 / 0.1426 & 0.2977 / 0.1144 & 0.1807 / 0.0721 & 0.1937 / 0.0837 & \textbf{0.1781 / 0.0702} & 0.1815 / 0.0732 \\
\bottomrule
\end{tabularx}
\vspace{4pt}
\begin{tabularx}{\textwidth}{l|rr|Y}
\toprule
\textbf{Paired OOD contrast} & \textbf{$\Delta$MAE [95\% CI] (meV)} & \textbf{Win\,\%} & \textbf{Domain consistency (95\% CI excludes 0)} \\
\midrule
\tblbanner{4}{tblBlue}{b.\ Paired pooled OOD MAE reductions\;\normalfont(\textit{3,191 unique materials; positive = improvement of second model})} \\
GT $\to$ GT + E & \textbf{+117.03}\,$[112.54, 121.89]$ & 72.68 & 4/4 domains (41.6--167.5~meV) \\
Sella $\to$ Full Refiner & \textbf{+15.60}\,$[14.77, 16.48]$ & 64.79 & 4/4 domains (8.5--22.0~meV) \\
No Sella $\to$ Full Refiner & \textbf{+3.45}\,$[2.91, 4.03]$ & 56.00 & 3/4 domains (Joint CI $[-0.78, +4.52]$~meV) \\
GT + E $\to$ Full Refiner & \textbf{+2.63}\,$[2.07, 3.16]$ & 54.12 & 3/4 domains (Joint CI $[-2.59, +3.29]$~meV) \\
\bottomrule
\end{tabularx}
\end{threeparttable}
\end{table}

\clearpage\suppressfloats[t]
% =============================================================================
\section*{S3. Depth--Data Scaling, Held-Out Testing, and Screening Throughput}
% =============================================================================

\subsection*{3.1 32-epoch scaling grid and fixed parameter-update budget control}

\begin{figure}[tbp]
  \centering
  \includegraphics[width=0.56\linewidth, keepaspectratio]{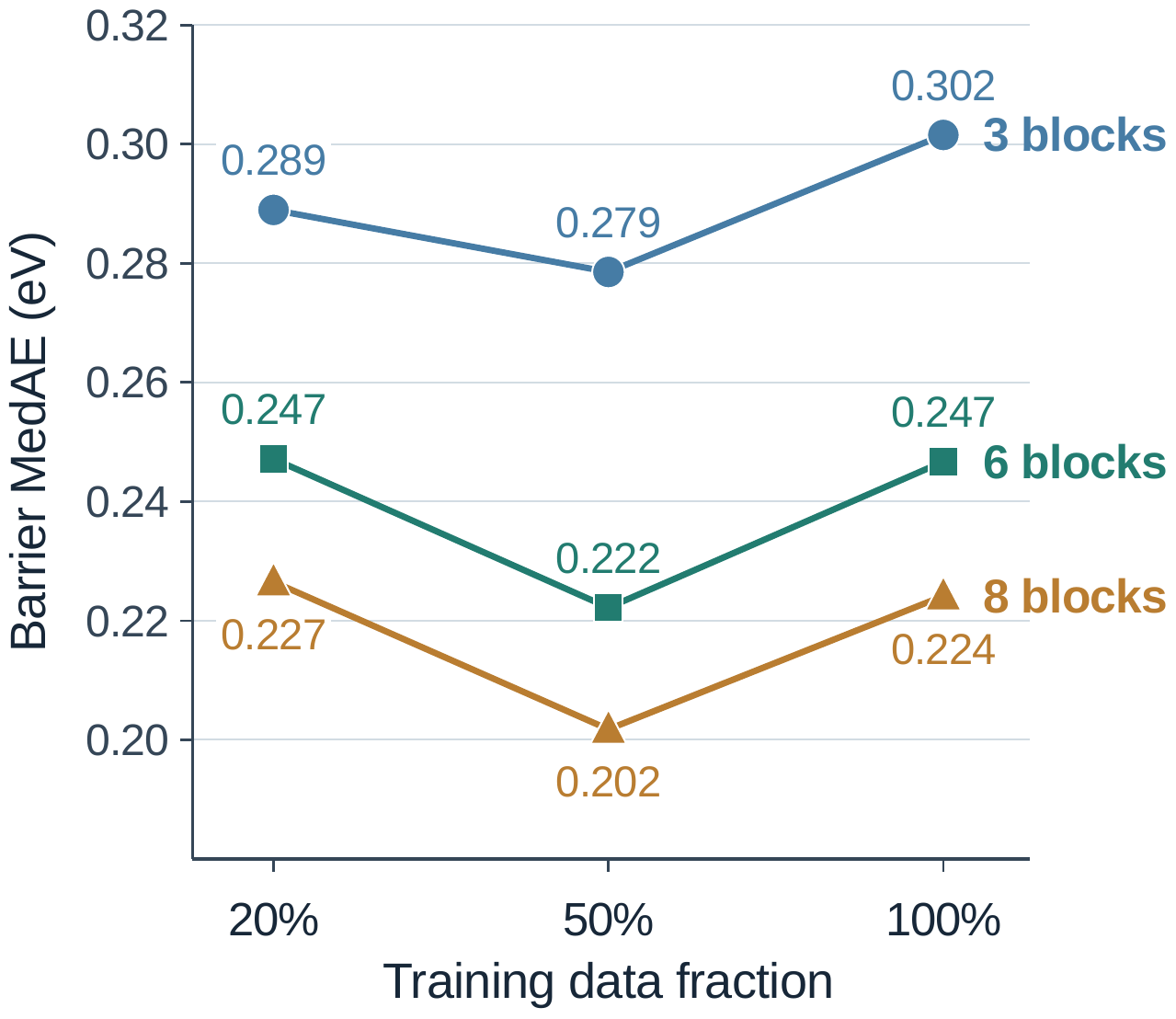}
  \caption{\textbf{Generator depth and data scaling aligned at a fixed parameter-update budget (18,594--18,600 updates).}
  Unrefined Pass-2 validation MedAE across 3-, 6-, and 8-block shared Flow-DiT generators trained on 20\% (39,664 paths, 30 epochs), 50\% (99,161 paths, 12 epochs), and 100\% (198,322 paths, 6 epochs) of CatPass-239k training pathways. Depth improves accuracy monotonically at all three data fractions, while cosine learning-rate schedules differ across data fractions at step~18,600.}
  \label{fig:s5}
\end{figure}

In Fig.~\ref{fig:scaling}d, evaluating 3-, 6-, and 8-block shared generators across nested 20\% (39,664 paths), 50\% (99,161 paths), and 100\% (198,322 paths) training fractions at 32 epochs compounds dataset size with total gradient updates (19,840, 49,600, and 99,168 updates, respectively). Across the completed 32-epoch grid (Supplementary Table~\ref{tab:s5}), deeper models consistently reduce unrefined Pass-2 MedAE at every data fraction, reaching 0.2181, 0.1455, and 0.1057~eV for the 8-block backbone at 20\%, 50\%, and 100\% data. To separate sample count from update count, Supplementary Fig.~\ref{fig:s5} and Supplementary Table~\ref{tab:s5} align all nine runs at a fixed budget of 18,594--18,600 parameter updates (30 epochs at 20\%, 12 epochs at 50\%, and 6 epochs at 100\%). Deeper models remain monotonically stronger at every data fraction, whereas at this fixed update budget all three depths show their lowest MedAE at 50\% data (e.g., 8-block: 0.227, 0.202, and 0.224~eV). Because each 32-epoch cosine learning-rate schedule sits at a distinct decay fraction at step~18,600 (93.8\% completion at 20\%, 37.5\% at 50\%, and 18.8\% at 100\%), the fixed-update dip reflects schedule progress rather than a universal optimum at 50\% data; continuing to 32 epochs on 100\% data drives the 8-block generator down to 0.1057~eV MedAE.

\begin{table}[tbp]
\centering
\scriptsize
\renewcommand{\arraystretch}{1.18}
\setlength{\tabcolsep}{4.2pt}
\begin{threeparttable}
\caption{\textbf{Generator depth $\times$ data-scale grid (unrefined Pass-2 output $X$, $n=5{,}000$ validation reactions).}}
\label{tab:s5}
\begin{tabularx}{\textwidth}{Y|rrr|rrr}
\toprule
\multirow{2}{*}{\textbf{Flow-DiT depth}} & \multicolumn{3}{c|}{\textbf{32-epoch scaling (Fig.~\ref{fig:scaling}d)\tnote{a}}} & \multicolumn{3}{c}{\textbf{Fixed 18.6k updates (Fig.~\ref{fig:s5})}} \\
 & MedAE (eV) & $\le 0.2$\,\% & RMSD (\AA{}) & Epoch (steps) & MedAE (eV) & RMSD (\AA{}) \\
\midrule
\tblbanner{7}{tblCream}{20\% training set fraction\;\normalfont(\textit{39,664 nested pathways; 19,840 updates at 32 epochs})} \\
3 blocks & 0.2878 & 39.82 & 0.6859 & 30 (18,600) & 0.2890 & 0.6850 \\
6 blocks\tnote{b} & 0.2419 & 45.22 & 0.6723 & 30 (18,600) & 0.2472 & 0.6708 \\
8 blocks & \textbf{0.2181} & \textbf{48.00} & \textbf{0.6649} & 30 (18,600) & \textbf{0.2265} & \textbf{0.6636} \\
\midrule
\tblbanner{7}{tblBlue}{50\% training set fraction\;\normalfont(\textit{99,161 nested pathways; 49,600 updates at 32 epochs})} \\
3 blocks\tnote{b} & 0.2077 & 48.96 & 0.6272 & 12 (18,600) & 0.2785 & 0.6434 \\
6 blocks & 0.1605 & 55.42 & 0.6117 & 12 (18,600) & 0.2222 & 0.6283 \\
8 blocks & \textbf{0.1455} & \textbf{57.56} & \textbf{0.6008} & 12 (18,600) & \textbf{0.2018} & \textbf{0.6246} \\
\midrule
\tblbanner{7}{tblMint}{100\% full training set\;\normalfont(\textit{198,322 pathways; 99,168 updates at 32 epochs})} \\
3 blocks & 0.1688 & 53.96 & 0.5885 & 6 (18,594) & 0.3015 & 0.6462 \\
6 blocks\tnote{b} & 0.1254 & 61.24 & 0.5659 & 6 (18,594) & 0.2467 & 0.6322 \\
\rowcolor{tblRowHi}
\textbf{8 blocks (mainline)} & \textbf{0.1057} & \textbf{64.94} & \textbf{0.5594} & \textbf{6 (18,594)} & \textbf{0.2241} & \textbf{0.6277} \\
\bottomrule
\end{tabularx}
\begin{tablenotes}
\scriptsize
\item[a] Completed 32-epoch validation metrics across all nine depth--data cells; RMSD denotes mean periodic adsorbate RMSD.
\item[b] Includes 3 errors $>100$~eV for 6 blocks at 20\%, 1 error $>100$~eV for 3 blocks at 50\%, and 1 error $>100$~eV for 6 blocks at 100\%; all other 32-epoch cells have zero $>100$~eV failures.
\end{tablenotes}
\end{threeparttable}
\end{table}

\subsection*{3.2 Held-out in-domain test set and ODE sampling-budget sweep}

\begin{figure}[tbp]
  \centering
  \includegraphics[width=0.56\linewidth, keepaspectratio]{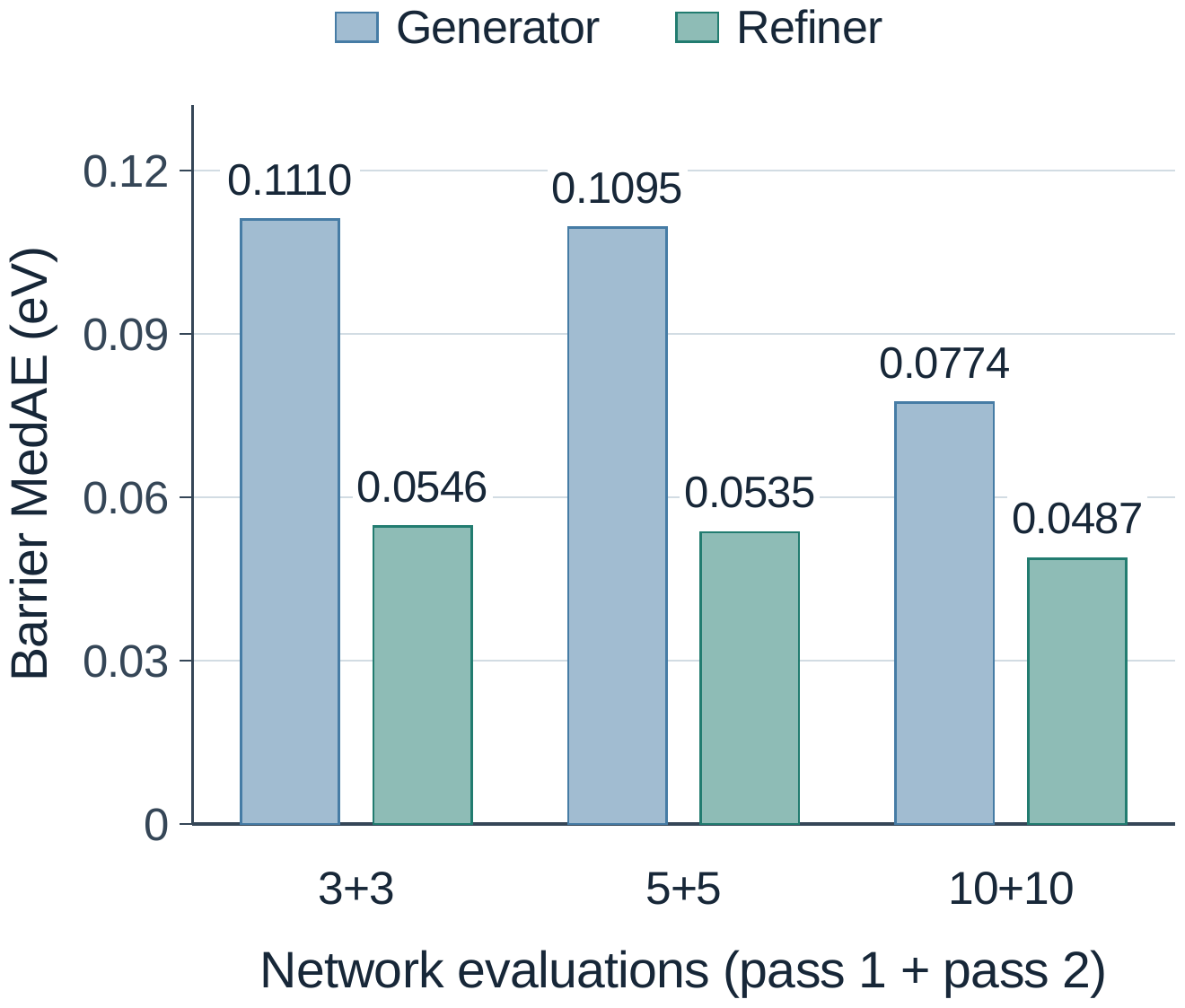}
  \caption{\textbf{Held-out in-domain test performance across ODE sampling budgets ($n=5{,}000$).}
  Barrier MedAE on the independent 5,000-reaction CatPass-239k in-domain test split before (Generator output $X$) and after (Refiner output $Y$) single-step refinement at $3+3$, $5+5$, and $10+10$ network evaluations across the two passes.}
  \label{fig:s6}
\end{figure}

Using the frozen deployed CatPass-Unified weights selected strictly on validation, we evaluated the independent 5,000-reaction CatPass-239k in-domain test set (zero UID overlap with training, validation, or OOD splits; maximum endpoint re-scoring discrepancy $5.0\times 10^{-5}$~eV) across three sampling budgets ($3+3$, $5+5$, and $10+10$ network evaluations per pass; Supplementary Fig.~\ref{fig:s6} and Supplementary Table~\ref{tab:s6}). At the deployed $5+5$ setting, refinement cuts held-out test MedAE by 51.1\% from 0.1095 to 0.0535~eV (MAE $0.3755 \to 0.1748$~eV, $\le 0.20$~eV hit rate $63.9\% \to 74.9\%$). Increasing the ODE solver to $10+10$ uniform midpoint RK2 evaluations further lowers held-out test MedAE by 4.8~meV to 0.0487~eV (0.1677~eV MAE, 75.8\% $\le 0.20$~eV) with zero rescue triggers. A broader validation sweep from $1+1$ to $20+20$ confirms smooth convergence that saturates at $10+10$ ($0.0421$~eV validation MedAE vs.\ $0.0420$ at $15+15$ and $0.0421$ at $20+20$; paired $15+15$ vs.\ $10+10$ MAE difference $+0.09$~meV, 95\% CI $[-0.91, +1.09]$~meV; Supplementary Table~\ref{tab:s6}).

\begin{table}[tbp]
\centering
\scriptsize
\renewcommand{\arraystretch}{1.18}
\setlength{\tabcolsep}{4.5pt}
\begin{threeparttable}
\caption{\textbf{Held-out in-domain test ($n=5{,}000$) and validation ($n=5{,}000$) sampling-budget sweep for frozen CatPass-Unified.}}
\label{tab:s6}
\begin{tabularx}{\textwidth}{Yl|rrrr|cr}
\toprule
\multirow{2}{*}{\textbf{Sampling budget (NFE)}} & \multirow{2}{*}{\textbf{Output}} & \multicolumn{4}{c|}{\textbf{Barrier error (eV)}} & \multicolumn{2}{c}{\textbf{Geometry (\AA{}) \& safety}} \\
 & & MAE & MedAE & P90 & $\le 0.2$\,\% & RMSD mean / med. & Rescues \\
\midrule
\tblbanner{8}{tblMint}{Held-out in-domain test set\;\normalfont(\textit{n = 5,000 independent reactions; frozen deployed weights})} \\
$3+3$ & Generator $X$ & 0.3813 & 0.1110 & -- & 63.46 & 0.5644 / -- & 3 \\
$3+3$ & Refined $Y$ & 0.1760 & 0.0546 & -- & 75.04 & 0.5565 / -- & 3 \\
$5+5$ (deployed) & Generator $X$ & 0.3755 & 0.1095 & 0.7908 & 63.90 & 0.5645 / 0.3629 & 2 \\
\rowcolor{tblRowHi}
\textbf{$5+5$ (deployed)} & \textbf{Refined $Y$} & \textbf{0.1748} & \textbf{0.0535} & \textbf{0.4901} & \textbf{74.88} & \textbf{0.5567 / 0.3500} & \textbf{2} \\
$10+10$ (RK2) & Generator $X$ & 0.2106 & 0.0774 & -- & 71.32 & 0.5636 / -- & 0 \\
\rowcolor{tblRowHi}
\textbf{$10+10$ (RK2)} & \textbf{Refined $Y$} & \textbf{0.1677} & \textbf{0.0487} & -- & \textbf{75.80} & \textbf{0.5554} / -- & \textbf{0} \\
\midrule
\tblbanner{8}{tblBlue}{In-distribution validation NFE and integrator sweep\;\normalfont(\textit{n = 5,000 reactions; Refined output $Y$})} \\
$1+1$ & Refined $Y$ & 0.3843 & 0.1122 & 0.8885 & 61.94 & 0.5782 / 0.4351 & 44 \\
$2+2$ & Refined $Y$ & 0.1699 & 0.0524 & 0.4805 & 75.02 & 0.5518 / 0.3556 & 0 \\
$3+3$ & Refined $Y$ & 0.1643 & 0.0509 & 0.4554 & 76.80 & 0.5517 / 0.3338 & 1 \\
$5+5$ (deployed) & Refined $Y$ & 0.1639 & 0.0505 & 0.4557 & 76.86 & 0.5522 / 0.3323 & 1 \\
$7+7$ (RK2/RK3) & Refined $Y$ & 0.1589 & 0.0433 & 0.4575 & 77.80 & 0.5521 / 0.3279 & 0 \\
\textbf{$10+10$ (RK2)} & \textbf{Refined $Y$} & 0.1577 & 0.0421 & 0.4492 & \textbf{78.14} & 0.5527 / 0.3251 & \textbf{0} \\
$15+15$ (RK2/RK3) & Refined $Y$ & 0.1578 & \textbf{0.0420} & 0.4470 & 78.12 & 0.5523 / \textbf{0.3244} & 0 \\
$20+20$ (RK2) & Refined $Y$ & \textbf{0.1576} & 0.0421 & \textbf{0.4402} & 78.10 & 0.5526 / 0.3248 & 0 \\
\bottomrule
\end{tabularx}
\begin{tablenotes}
\scriptsize
\item Validation paired 2,000-resample bootstrap contrasts vs.\ $5+5$: $3+3$ ($+0.41$ $[-1.04, +1.85]$~meV MAE), $7+7$ ($-4.95$ $[-8.27, -1.71]$~meV), $10+10$ ($-6.18$ $[-9.09, -3.34]$~meV); $20+20$ vs.\ $10+10$ ($-0.15$ $[-1.54, +1.30]$~meV, statistically saturated).
\end{tablenotes}
\end{threeparttable}
\end{table}

\subsection*{3.3 Screening throughput versus historical CI-NEB production and matched H800 CI-NEB}

\begin{figure}[tbp]
  \centering
  \includegraphics[width=0.64\linewidth, keepaspectratio]{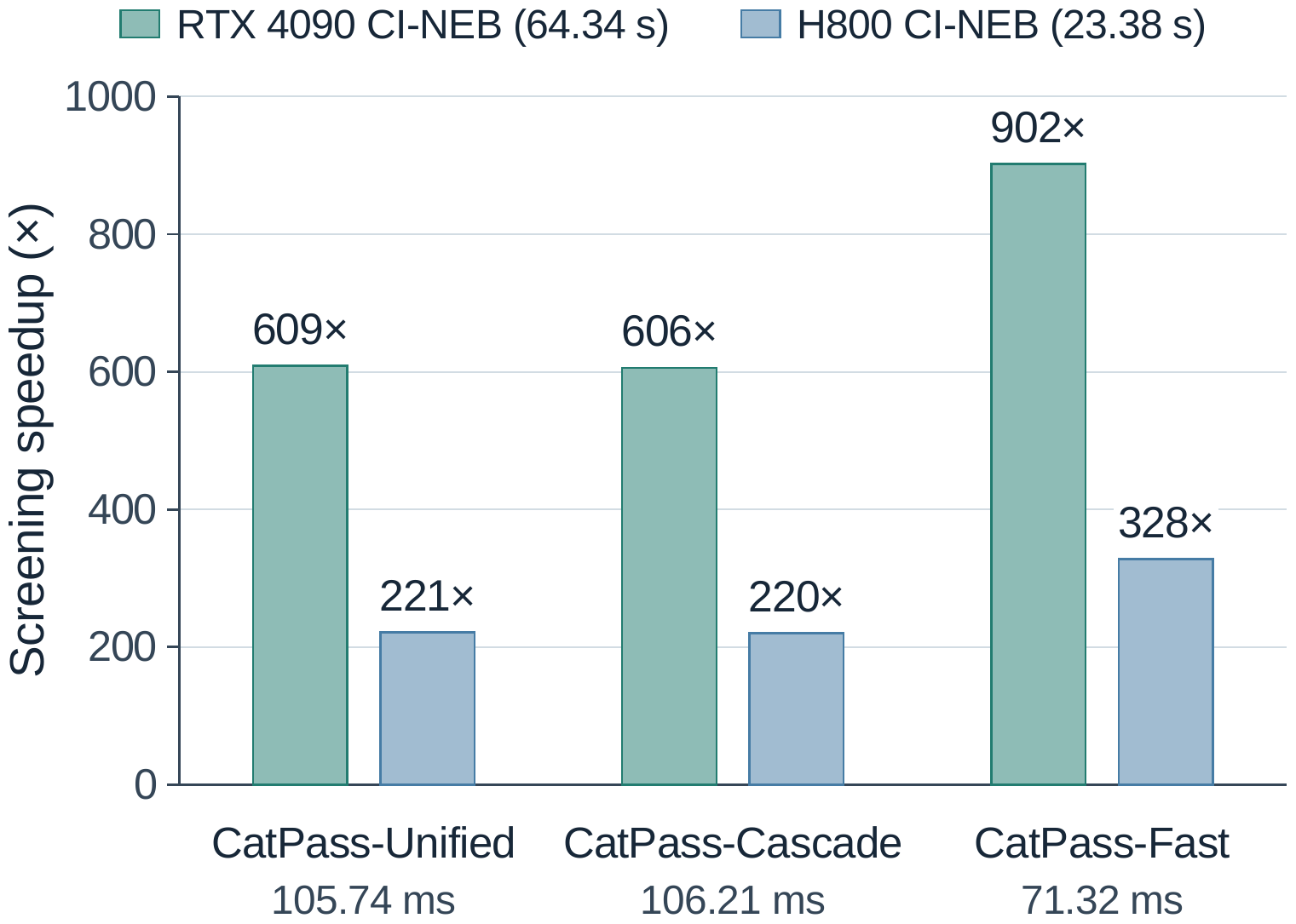}
  \caption{\textbf{Screening throughput of CatPass models versus historical RTX~4090 CI-NEB production and matched single-H800 CI-NEB reruns.}
  Amortized screening speedup across 64 matched first-pass production successes (CatPass on one H800 PCIe GPU at batch size~16, median of three warmed passes including online features, refinement, and final energy-only DPA4-Beta scoring) relative to historical RTX~4090 CI-NEB production (64.34~s per path, including trajectory I/O and file finalization: 609$\times$, 606$\times$, and 902$\times$) and matched single-H800 CI-NEB reruns (23.38~s per path, 61/64 converged: 221$\times$, 220$\times$, and 328$\times$). CatPass predicts a candidate geometry and barrier without verifying saddle convergence.}
  \label{fig:s7}
\end{figure}

To quantify practical screening throughput alongside an explicit same-GPU control, we timed all three CatPass models across the identical 64 matched first-pass successful production pathways on one dedicated NVIDIA H800 PCIe GPU at batch size~16 sorted by atom count (median across three warmed passes, starting from prepared endpoints and energies, including online feature computation, generation, refinement, and final energy-only DPA4-Beta barrier scoring; Supplementary Fig.~\ref{fig:s7} and Supplementary Table~\ref{tab:s7}). Against the historical RTX~4090 CI-NEB data-production workflow on the exact same 64 reactions (starting from 10-image initial bands including trajectory output and file finalization, averaging 64.34~s per reaction), CatPass achieves 609$\times$ for CatPass-Unified (105.74~ms per path), 606$\times$ for CatPass-Cascade (106.21~ms), and 902$\times$ for CatPass-Fast (71.32~ms), spanning 606--902$\times$ across the CatPass family (ratios divide unrounded seconds before integer rounding). Because this primary production ratio reflects both hardware and workflow differences---CatPass emits a candidate structure and barrier without writing full NEB trajectories or enforcing saddle convergence---we also report matched single-H800 DPA4-Beta CI-NEB reruns on the identical 64 pathways (23.38~s per reaction, 61/64 converged), where the same optimized runs maintain 221$\times$ (Unified), 220$\times$ (Cascade), and 328$\times$ (Fast) speedups. Relative to the unoptimized reference implementation on the same 64 reactions, combining atom-count packed batching, DPA4 descriptor reuse, and energy-only final DPA4 readout delivers a 1.74--1.77$\times$ runtime speedup while shifting MAE by $<5\times 10^{-6}$~eV with identical $\le 0.20$~eV hit rates (Supplementary Table~\ref{tab:s7}a). Reference-implementation batch-size (1, 16, 64), NFE ($3+3$, $5+5$, $10+10$), and static endpoint-feature caching sensitivity checks on the same 64 pathways are also summarized in Supplementary Table~\ref{tab:s7}b.

\begin{table}[tbp]
\centering
\scriptsize
\renewcommand{\arraystretch}{1.16}
\setlength{\tabcolsep}{3.8pt}
\begin{threeparttable}
\caption{\textbf{Paired 64-pathway screening throughput versus historical CI-NEB production and matched single-H800 CI-NEB, plus batch/caching sensitivity.}}
\label{tab:s7}
\begin{tabularx}{\textwidth}{Y|rrrr|rr}
\toprule
\multirow{2}{*}{\textbf{CatPass variant (H800, batch 16)}} & \multicolumn{4}{c|}{\textbf{Amortized latency (ms/path) \& optimization}} & \multicolumn{2}{c}{\textbf{Screening speedup\tnote{a}}} \\
 & Ref.\ total & Opt.\ coord. & Opt.\ total & Opt.\ gain & vs.\ 4090 prod. & vs.\ H800 NEB \\
\midrule
\tblbanner{7}{tblMint}{a.\ Primary 64-pathway screening throughput\;\normalfont(\textit{atom-count batching + descriptor reuse + energy-only final DPA4 readout})} \\
\rowcolor{tblRowHi}
\textbf{CatPass-Unified ($5+5$)} & 187.29 & 100.12 & \textbf{105.74} & 1.77$\times$ & \textbf{609$\times$} & \textbf{221$\times$} \\
CatPass-Cascade ($5+5$) & 185.09 & 100.65 & 106.21 & 1.74$\times$ & 606$\times$ & 220$\times$ \\
CatPass-Fast & 124.99 & 65.73 & \textbf{71.32} & 1.75$\times$ & \textbf{902$\times$} & \textbf{328$\times$} \\
CatPass-Unified ($10+10$)\tnote{b} & 204.62 & 122.53 & 136.74 & 1.50$\times$ & -- & 171$\times$ \\
\bottomrule
\end{tabularx}
\vspace{4pt}
\begin{tabularx}{\textwidth}{Y|rrr|rrr}
\toprule
\multirow{2}{*}{\textbf{Reference batch / NFE control}} & \multicolumn{3}{c|}{\textbf{Uncached features (ms/path, $\times$ H800)}} & \multicolumn{3}{c}{\textbf{Cached endpoint features (ms/path, $\times$ H800)}} \\
 & Coord.\ ms & Total ms & vs.\ H800 NEB & Coord.\ ms & Total ms & vs.\ H800 NEB \\
\midrule
\tblbanner{7}{tblBlue}{b.\ Reference-implementation batch-size and endpoint-caching sensitivity\;\normalfont(\textit{CatPass-Unified vs.\ 23.38~s H800 CI-NEB})} \\
$5+5$, Batch 1 & 681.4 & 744.6 & 31.4$\times$ & 591.8 & 655.1 & 35.7$\times$ \\
$5+5$, Batch 16 & 156.3 & 181.9 & 128.5$\times$ & 103.4 & 129.1 & 181.1$\times$ \\
$5+5$, Batch 64 & 150.2 & 174.3 & 134.2$\times$ & 100.5 & 124.5 & 187.8$\times$ \\
$3+3$, Batch 64 & 139.9 & 163.9 & 142.7$\times$ & 90.9 & 115.0 & 203.3$\times$ \\
$10+10$, Batch 64 & 176.5 & 200.5 & 116.6$\times$ & 126.8 & 151.7 & 154.1$\times$ \\
\bottomrule
\end{tabularx}
\begin{tablenotes}
\scriptsize
\item[a] Unrounded historical RTX~4090 CI-NEB production average (64.3419~s/path, 64 matched first-pass successes including trajectory I/O and finalization) and matched H800 CI-NEB rerun average (23.3810~s/path, 61/64 converged) divided by median optimized H800 time over three warmed passes. Maximum single-path barrier drift from optimization is $\le 0.25$~meV across all three variants ($|\Delta\mathrm{MAE}| < 5\times 10^{-6}$~eV, identical $\le 0.20$~eV hit rate).
\item[b] Measured with atom-count packing and descriptor reuse (prior to energy-only final readout).
\end{tablenotes}
\end{threeparttable}
\end{table}

\clearpage\suppressfloats[t]
% =============================================================================
\section*{S4. First-Order Saddle-Point Hessian and Bidirectional IRC Verification}
% =============================================================================

Low barrier error alone does not prove that a generated geometry sits in the basin of a true first-order saddle connecting the intended reactant and product. We therefore audited 120 stratified reactions (60 dissociation, 60 transfer) on the frozen DPA4-Beta potential energy surface, comparing CatPass-Unified candidates refined with at most 10 or 20 Cartesian Sella steps against archived CI-NEB peak images (Supplementary Figs.~\ref{fig:s8}--\ref{fig:s9} and Supplementary Table~\ref{tab:s8}). Every metric keeps the full 120-reaction (or 60-reaction per class) denominator without excluding non-converged entries.

\subsection*{4.1 Cumulative saddle-point and target bond-motion verification}

\begin{figure}[tbp]
  \centering
  \includegraphics[width=0.78\linewidth, keepaspectratio]{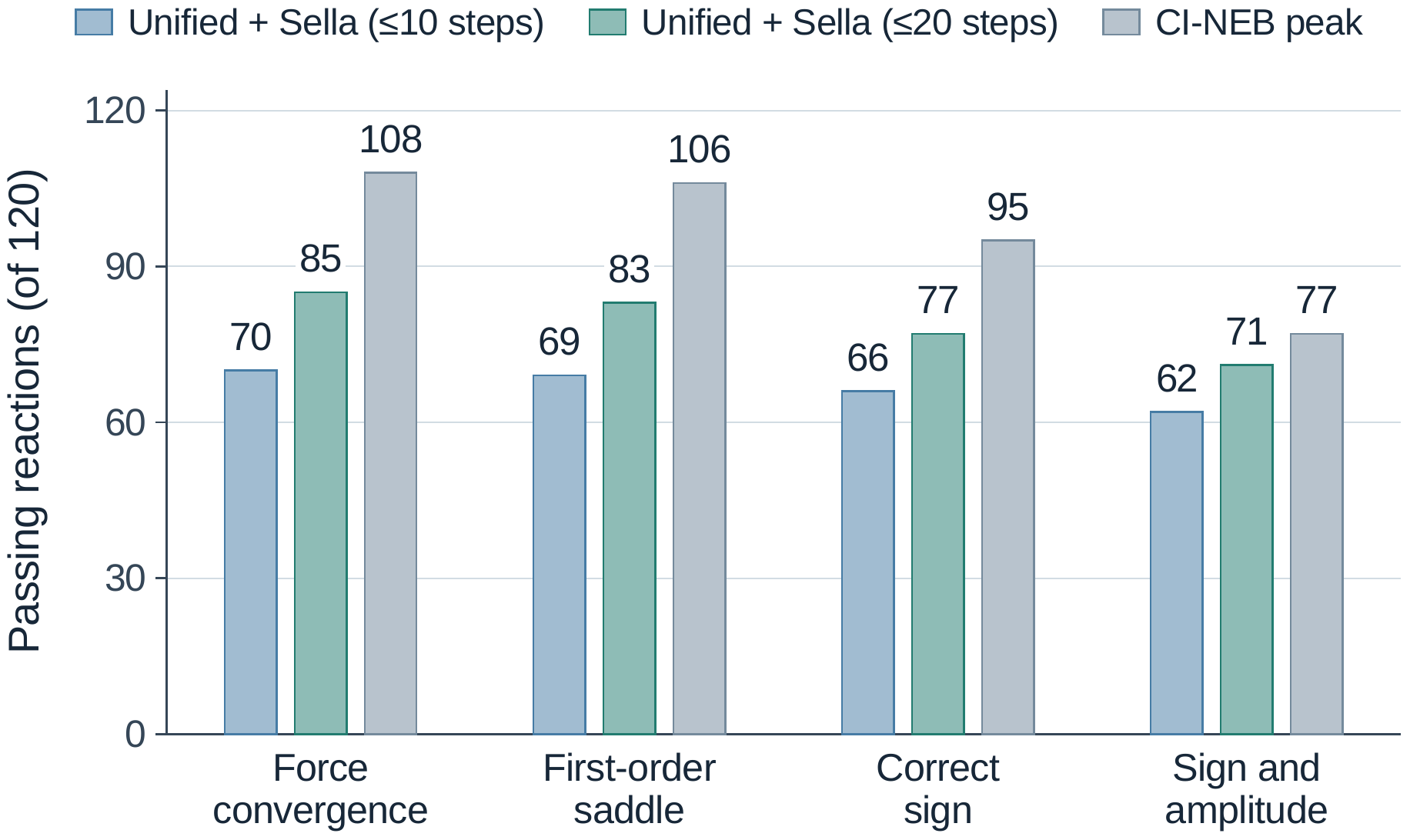}
  \caption{\textbf{Cumulative first-order saddle-point and target bond-motion verification across 120 stratified reactions.}
  Counts passing sequential criteria on the DPA4-Beta potential energy surface (all bars out of $n=120$: 60 dissociation, 60 transfer): force convergence ($\le 0.05$~eV~\AA{}$^{-1}$), single imaginary mode below $-80$~cm$^{-1}$, correct target bond-motion sign, and target bond-motion amplitude $\ge 0.02$~\AA{} at 0.10~\AA{} normalized displacement.}
  \label{fig:s8}
\end{figure}

For cumulative saddle and vibrational verification (Supplementary Fig.~\ref{fig:s8}), each candidate was tested sequentially for (i) movable-atom force convergence ($\le 0.05$~eV~\AA{}$^{-1}$), (ii) first-order saddle character (0.01~\AA{} central-difference mass-weighted Hessian with exactly one imaginary frequency below $-80$~cm$^{-1}$; sensitivity check at $-50$~cm$^{-1}$ shifts counts by $\le 2$ reactions, Supplementary Table~\ref{tab:s8}), (iii) correct relative sign of the target bond-cleavage or bond-formation coordinate along the imaginary eigenvector, and (iv) significant target bond-motion amplitude ($\ge 0.02$~\AA{} after normalizing the maximum atomic displacement of the mode to 0.10~\AA{}). Within 20 Sella steps, 85/120 CatPass-Unified candidates converge, 83/120 (69.2\%) are verified first-order saddles, and 71/120 (59.2\%, or 85.5\% of verified saddles) pass both sign and amplitude criteria---narrowing the gap to archived CI-NEB peaks (106/120 saddles, 77/120 passing sign and amplitude).

\subsection*{4.2 Bidirectional Sella IRC chemical-connectivity audit}

\begin{figure}[tbp]
  \centering
  \includegraphics[width=0.58\linewidth, keepaspectratio]{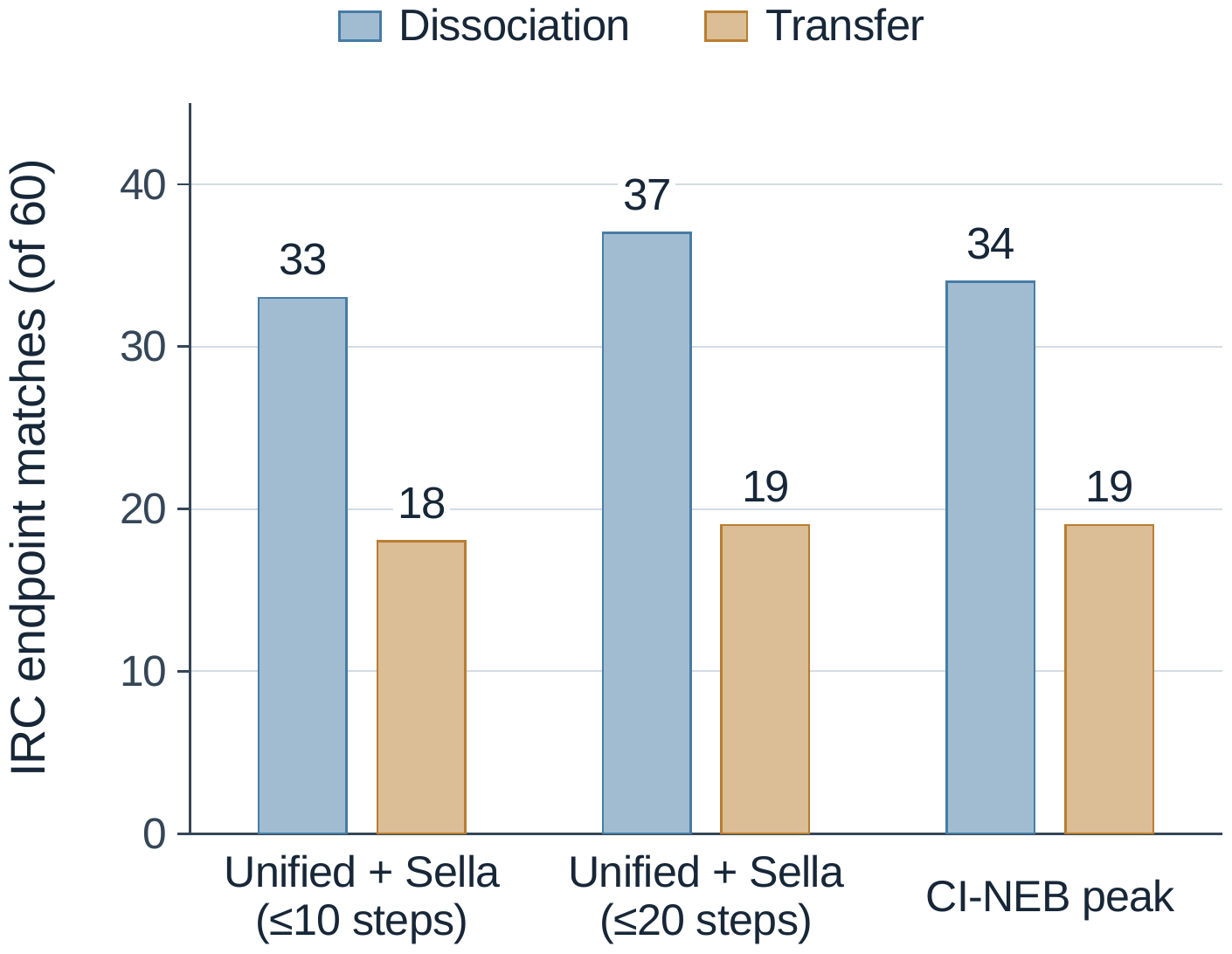}
  \caption{\textbf{Bidirectional IRC endpoint chemical connectivity by reaction class ($n=120$).}
  Endpoint chemical-equivalence matches across 60 dissociation and 60 transfer pathways on DPA4-Beta (scored independently of the vibrational mode amplitude filter), comparing CatPass-Unified with $\le 10$ or $\le 20$ Sella steps against archived CI-NEB peak structures.}
  \label{fig:s9}
\end{figure}

To verify reaction connectivity independently of the vibrational mode filter (Supplementary Fig.~\ref{fig:s9}), every verified first-order saddle was integrated in both directions using Sella IRC (step size $0.20$~\AA{}$\cdot\sqrt{\mathrm{u}}$, inner loop 30, perpendicular force threshold $0.01$~eV~\AA{}$^{-1}$, up to 150 steps per branch), requiring opposite initial mode projections, and each branch's lowest-energy frame was relaxed with FIRE (up to 150 steps to $0.05$~eV~\AA{}$^{-1}$) to evaluate chemical-graph equivalence against the target reactant and product species (allowing site translation on the periodic slab while requiring exact target species, bond cleavage/formation, adsorption state, and consistent mode direction). With up to 20 Sella steps, CatPass-Unified matches both target endpoints in 56/120 reactions---37/60 (61.7\%) dissociations and 19/60 (31.7\%) transfers---closely matching archived CI-NEB peaks (53/120 overall: 34/60 dissociations and 19/60 transfers). Transfer reactions remain more challenging for both CatPass-Unified and CI-NEB peaks under strict bidirectional relaxation because shallow surface diffusion and H-reorientation modes frequently divert steepest-descent paths into neighboring local minima; because this audit evaluates 120 pathways on DPA4-Beta, it establishes potential-surface saddle fidelity without implying superiority over CI-NEB or replacing DFT saddle verification on priority candidates.

\begin{table}[tbp]
\centering
\scriptsize
\renewcommand{\arraystretch}{1.18}
\setlength{\tabcolsep}{4.5pt}
\begin{threeparttable}
\caption{\textbf{First-order saddle, vibrational mode, and bidirectional IRC verification across 120 stratified reactions (DPA4-Beta).}}
\label{tab:s8}
\begin{tabularx}{\textwidth}{Y|rrr|rrr}
\toprule
\multirow{2}{*}{\textbf{Reaction cohort ($n$)}} & \multicolumn{3}{c|}{\textbf{Saddle \& Hessian verification}} & \multicolumn{3}{c}{\textbf{Target mode \& IRC connectivity}} \\
 & Force $\le 0.05$ & 1st-order saddle\tnote{a} & Valid IRC & Mode sign & Sign \& amp. & IRC match (\%) \\
\midrule
\tblbanner{7}{tblCream}{CatPass-Unified + Sella ($\le 10$ steps)\;\normalfont(\textit{DPA4-Beta potential; $-80$~cm$^{-1}$ imaginary-mode cutoff})} \\
All reactions (120) & 70 & 69 (57.5\%) & 68 & 66 & 62 (51.7\%) & 51 (42.5\%) \\
Dissociation (60) & 38 & 37 (61.7\%) & 36 & 36 & 35 (58.3\%) & 33 (55.0\%) \\
Transfer (60) & 32 & 32 (53.3\%) & 32 & 30 & 27 (45.0\%) & 18 (30.0\%) \\
\midrule
\tblbanner{7}{tblMint}{CatPass-Unified + Sella ($\le 20$ steps)\;\normalfont(\textit{DPA4-Beta potential; $-80$~cm$^{-1}$ imaginary-mode cutoff})} \\
\textbf{All reactions (120)} & \textbf{85} & \textbf{83 (69.2\%)} & \textbf{82} & \textbf{77} & \textbf{71 (59.2\%)} & \textbf{56 (46.7\%)} \\
Dissociation (60) & 44 & 42 (70.0\%) & 41 & 41 & 39 (65.0\%) & \textbf{37 (61.7\%)} \\
Transfer (60) & 41 & 41 (68.3\%) & 41 & 36 & 32 (53.3\%) & \textbf{19 (31.7\%)} \\
\midrule
\tblbanner{7}{tblBlue}{Archived CI-NEB peak reference\;\normalfont(\textit{DPA4-Beta potential; no additional Sella steps})} \\
All reactions (120) & 108 & 106 (88.3\%) & 100 & 95 & 77 (64.2\%) & 53 (44.2\%) \\
Dissociation (60) & 54 & 52 (86.7\%) & 48 & 52 & 43 (71.7\%) & 34 (56.7\%) \\
Transfer (60) & 54 & 54 (90.0\%) & 52 & 43 & 34 (56.7\%) & 19 (31.7\%) \\
\bottomrule
\end{tabularx}
\begin{tablenotes}
\scriptsize
\item[a] Sensitivity check with a $-50$~cm$^{-1}$ imaginary-frequency threshold gives identical or near-identical saddle/IRC counts: 69/51 (Unified $\le 10$), 83/56 (Unified $\le 20$; 72 sign-and-amplitude), and 104/52 (CI-NEB peak; 75 sign-and-amplitude). Internal bond-graph match rates before species/adsorption checks are 58/120 (48.3\%) for Unified ($\le 20$) and 55/120 (45.8\%) for CI-NEB peaks.
\end{tablenotes}
\end{threeparttable}
\end{table}

\clearpage\suppressfloats[t]
% =============================================================================
\section*{S5. Direct Barrier Prediction versus Generative-Accelerated Simulation}
% =============================================================================

\subsection*{5.1 Shared periodic endpoint-graph protocol and scope of comparison}

To evaluate whether explicitly generating and scoring three-dimensional transition-state structures yields tangible accuracy advantages over end-to-end scalar barrier regression on periodic catalyst surfaces, we benchmarked CatPass-Unified against six periodic-adapted direct barrier-prediction models spanning equivariant 3D reaction networks, condensed reaction-graph message passing, reaction-difference message passing, surface-catalysis uncertainty-aware graph networks, boosted trees with thermodynamic descriptors, and periodic graph Transformers (Supplementary Figs.~\ref{fig:s10}--\ref{fig:s12} and Supplementary Table~\ref{tab:s9}). All six direct predictors were trained from scratch on the identical 198,322-pathway CatPass-239k training set using a common single random seed (20261229), selected strictly on the 5,000-reaction validation split (minimum EMA validation MAE for the five neural predictors and validation MAE over tree count for AE-RE CatBoost), and evaluated with every pathway equally weighted and zero outlier trimming across the 5,000 held-out ID test reactions and all 30,678 four-domain OOD reactions.

All neural direct predictors operate on a unified 24-node periodic active-site graph per reaction containing every adsorbate atom together with the nearest substrate atoms ranked by minimum periodic distance to either endpoint adsorbate under reduced-cell minimum-image geometry. Five neural baselines (EquiReact-M, Chemprop-CGR, Grambow D-MPNN, GAME-Net-UQ, and Graph Transformer~S) consume strictly endpoint coordinates, atomic elements, surface/adsorbate roles, atom mapping, and unit cells---withholding true transition states, intermediate CI-NEB frames, reaction templates, material identifiers, and reaction energies---and were trained for 40 epochs on a single NVIDIA H800 GPU (batch size~512, AdamW, EMA decay~0.99; Smooth-L1 loss except Gaussian negative log-likelihood for GAME-Net-UQ). AE-RE CatBoost additionally receives the exact DPA4-Beta reaction energy $\Delta E_{\mathrm{rxn}}$ alongside topological and surface-composition descriptors. All models are scored against the identical DPA4-Beta CI-NEB forward barrier reference ($E_{\mathrm{DPA4}}(\mathbf{x}_{\mathrm{TS}}) - E_{\mathrm{DPA4}}(\mathbf{R})$); because CatPass-Unified queries frozen DPA4-Beta both for online physical feedback and for scoring its generated transition-state structure, this comparison benchmarks complete inference paradigms (generative structure-plus-MLIP simulation versus direct scalar regression) rather than isolating purely geometric architectures at identical computational cost.

\subsection*{5.2 Descriptions of direct barrier-prediction baseline models}

\paragraph{EquiReact-M (3DReact)\cite{vangerwen20243dreact}.}
3DReact is a geometric deep-learning framework for predicting chemical reaction barriers directly from three-dimensional reactant and product geometries, with its equivariant atom-mapped variant (EquiReact-M) achieving strong accuracy by combining $E(3)$-equivariant tensor-field convolutions over separate reactant and product graphs with atom-mapped difference aggregation. In our periodic-surface adaptation (84,054 parameters; best validation checkpoint at epoch~40, peak LR $1.5\times 10^{-3}$), we retain the author's official e3nn equivariant convolutional layers (two convolutional layers, 4.5~\AA{} cutoff, 16 scalar and 8 vector channels) while replacing non-periodic radius graphs with reduced-cell periodic neighbor graphs and explicit minimum-image displacement vectors over all 24 active-site atoms.

\paragraph{Chemprop-CGR\cite{heid2022cgr}.}
Chemprop-CGR encodes an elementary chemical reaction as a single Condensed Graph of Reaction (CGR) formed by superposing atom-mapped reactant and product graphs so that bond-breaking and bond-forming edges carry concatenated reactant features and endpoint feature differences before directed message passing (D-MPNN). In our periodic adaptation (116,001 parameters; best checkpoint at epoch~40, peak LR $7\times 10^{-4}$), we build the union of periodic reactant and product contact graphs using element-aware covalent and surface-contact distance criteria (replacing molecular RDKit bond orders with custom atomic-role, coordination, and radial edge descriptors), processed through three steps of width-160 directed message passing and mean pooling.

\paragraph{Grambow D-MPNN\cite{grambow2020deep}.}
Grambow et~al.\ introduced one of the foundational deep-learning architectures for activation-energy prediction, applying a shared directed message-passing encoder separately to the reactant and product graphs, computing atom-wise representation differences between matched atoms, and passing the difference features through a secondary message-passing block prior to barrier readout. Using the identical periodic contact-graph construction as Chemprop-CGR to isolate late feature differencing from early graph superposition, our periodic adaptation (218,241 parameters; best checkpoint at epoch~23, peak LR $7\times 10^{-4}$) executes three shared directed encoding steps per endpoint followed by two difference-encoding steps on the product graph at width~160.

\paragraph{GAME-Net-UQ (barrier-regression adaptation)\cite{morandi2026gamenet}.}
GAME-Net-UQ is an uncertainty-quantified graph neural network developed for heterogeneous catalysis within the CARE framework, combining GraphSAGE, topology-adaptive graph convolutions (TAGConv), and pooling by multihead attention (PMA) with a heteroscedastic mean-and-variance readout trained under Gaussian negative log-likelihood. Whereas the published workflow covers 14 transition metals and predicts separate adsorbate and transition-state energies for bond-breaking steps, our multi-element surface adaptation (260,352 parameters; best checkpoint at epoch~26, peak LR $6\times 10^{-4}$) retains the three-layer SAGE--TAGConv--PMA architecture and Gaussian NLL objective while generalizing node embeddings to all 55 CatPass-239k elements and regressing the forward barrier directly over the union endpoint graph with bond-change markers and directional coordination features so that dissociation, hydrogen transfer, and desorption are uniformly covered.

\paragraph{AE-RE CatBoost\cite{verma2026aere,prokhorenkova2018catboost}.}
The AE-RE framework predicts surface activation energies via gradient-boosted oblivious decision trees (CatBoost) conditioned on thermodynamic reaction energy ($\Delta E_{\mathrm{rxn}}$), Morgan molecular fingerprints, and bond-change descriptors. Following the authors' published CatBoost hyperparameter configuration (900 boosting iterations, tree depth~2, learning rate~0.083, RMSE training objective, best tree count~900 selected by validation MAE on CPU), our multi-element surface adaptation reconstructs explicit-hydrogen single-bond approximations, endpoint Morgan bit vectors, elemental counts, molecular weights, bond-change indicators, and multi-element surface composition and contact descriptors alongside the exact DPA4-Beta reaction energy, retaining all training and test pathways without barrier-range filtering.

\paragraph{Graph Transformer S\cite{ying2021graphormer}.}
Graph Transformer~S is a local periodic graph Transformer inspired by Graphormer's structural attention biases, designed specifically to test whether global all-pairs attention over periodic active-site geometry can narrow the gap to explicit transition-state generation without physical descriptors. Operating on the identical 24-node periodic active-site graph (6 Transformer layers, width~128, 4 attention heads, 1,090,722 parameters; best validation checkpoint at epoch~17, peak LR $6\times 10^{-4}$, Smooth-L1 $\beta=0.06$~eV), it encodes node elements, roles, and endpoint displacement magnitudes while injecting directional reactant/product periodic distances, distance changes, and covalent-radius-normalized distances directly into multihead attention biases, aggregated via adsorbate mean, global mean, and attention pooling. This compact variant was selected over a deeper model by validation MAE (0.2649 vs.\ 0.2743~eV).

\subsection*{5.3 In-distribution, four-domain OOD, and multi-regime Pareto comparison}

\begin{figure}[tbp]
  \centering
  \includegraphics[width=0.64\linewidth, keepaspectratio]{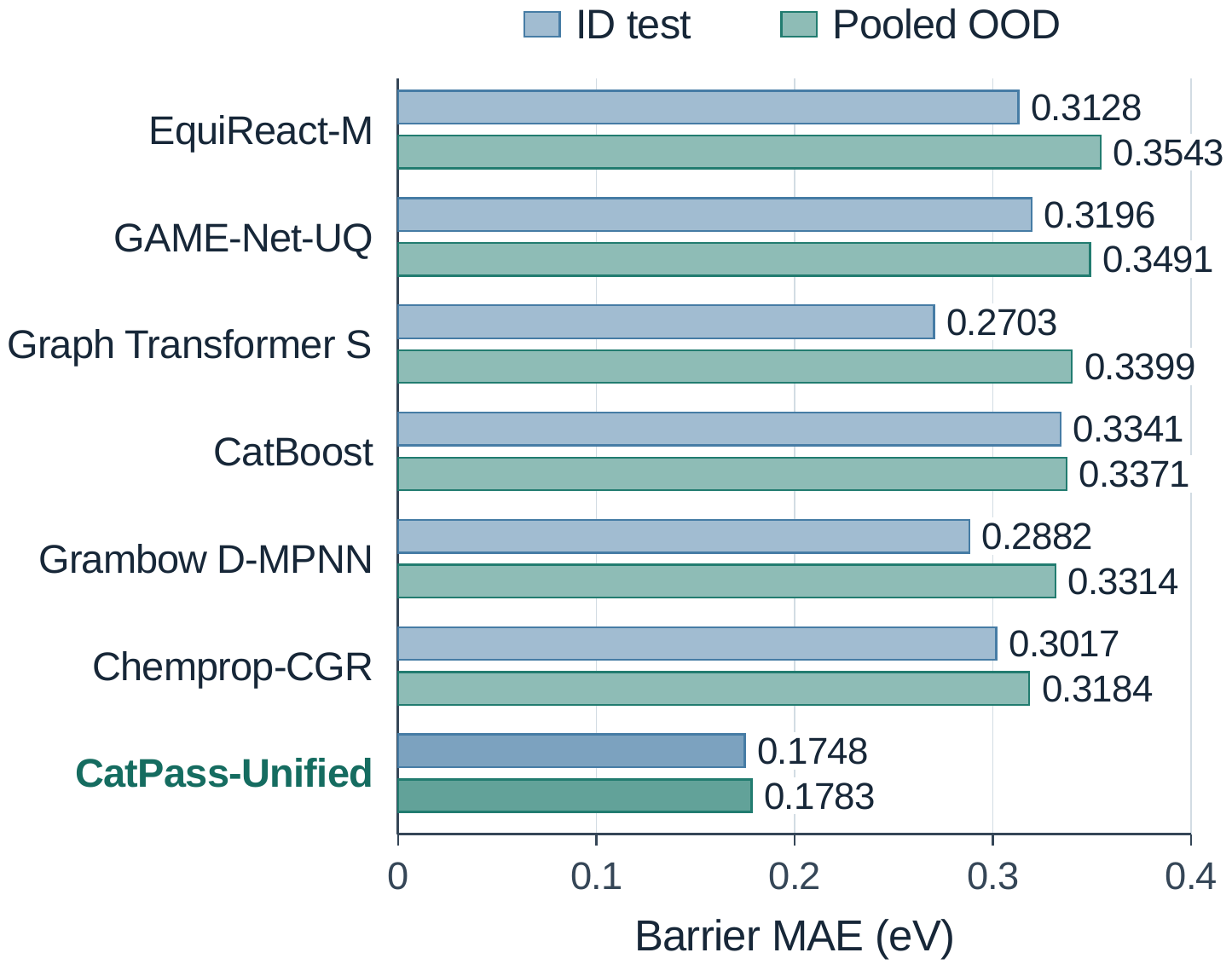}
  \caption{\textbf{Mean absolute barrier error comparing six direct barrier predictors against CatPass-Unified.}
  Evaluation across 5,000 held-out in-domain (ID) test reactions and 30,678 pooled four-domain OOD reactions relative to DPA4-Beta CI-NEB (all errors retained, single training seed). All six baselines use periodic-surface endpoint inputs (GAME-Net-UQ adapted for direct barrier regression; CatBoost additionally uses DPA4-Beta reaction energies; Graph Transformer~S is a local periodic Transformer), whereas CatPass-Unified generates and refines a transition-state structure before DPA4-Beta scoring, lowering MAE by 35.3\% on ID test (vs.\ Graph Transformer~S) and 44.0\% on pooled OOD (vs.\ Chemprop-CGR).}
  \label{fig:s10}
\end{figure}

\begin{figure}[tbp]
  \centering
  \includegraphics[width=0.64\linewidth, keepaspectratio]{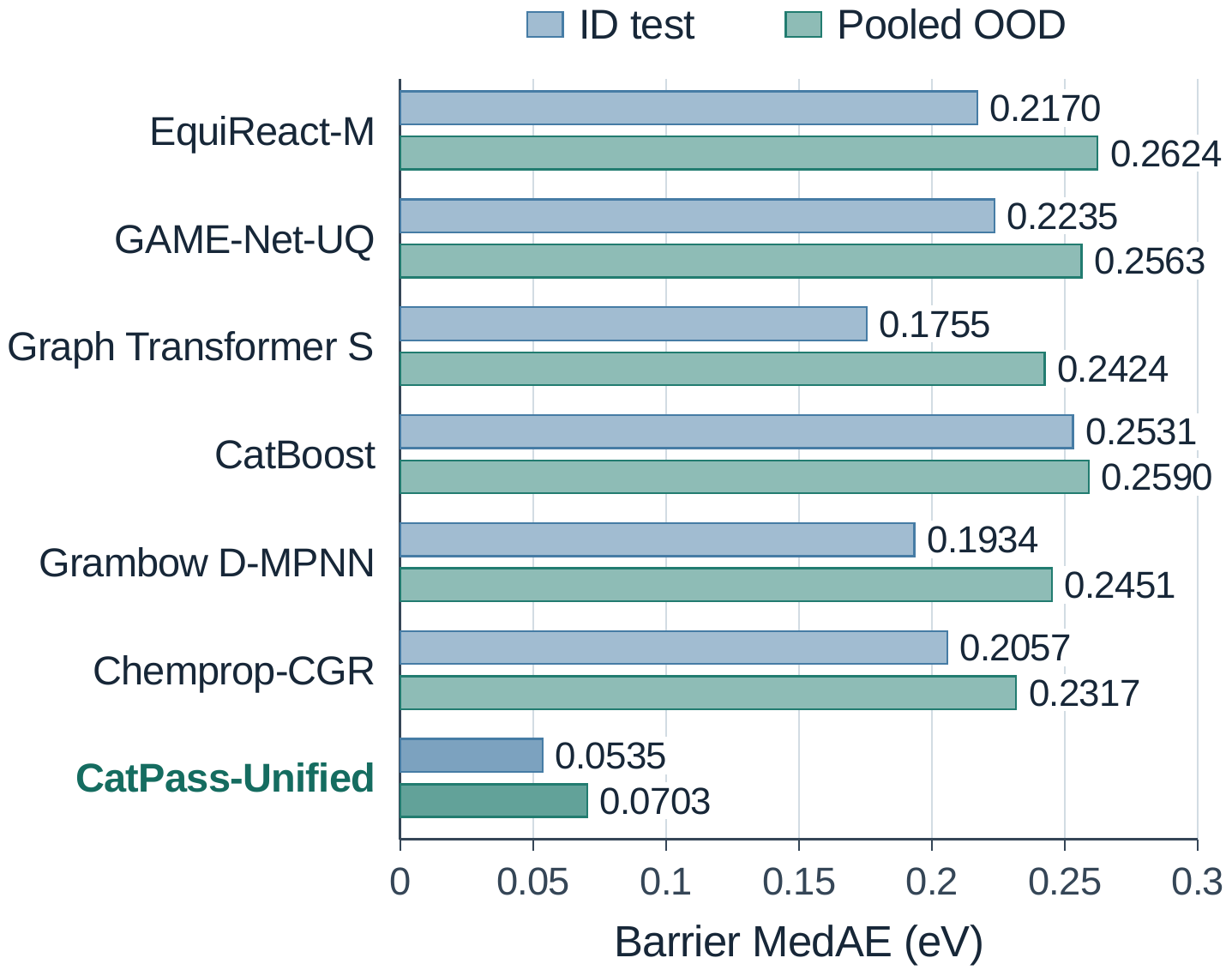}
  \caption{\textbf{Median absolute barrier error comparing six direct barrier predictors against CatPass-Unified.}
  Same model order, periodic adaptations, and test splits as Supplementary Fig.~\ref{fig:s10} (pooled OOD median computed across all 30,678 individual errors). CatPass-Unified reduces median absolute error by 69.5\% on held-out ID test (0.1755 to 0.0535~eV) and by 69.7\% across all 30,678 pooled OOD reactions (0.2317 to 0.0703~eV).}
  \label{fig:s11}
\end{figure}

\begin{figure}[tbp]
  \centering
  \includegraphics[width=0.96\linewidth, keepaspectratio]{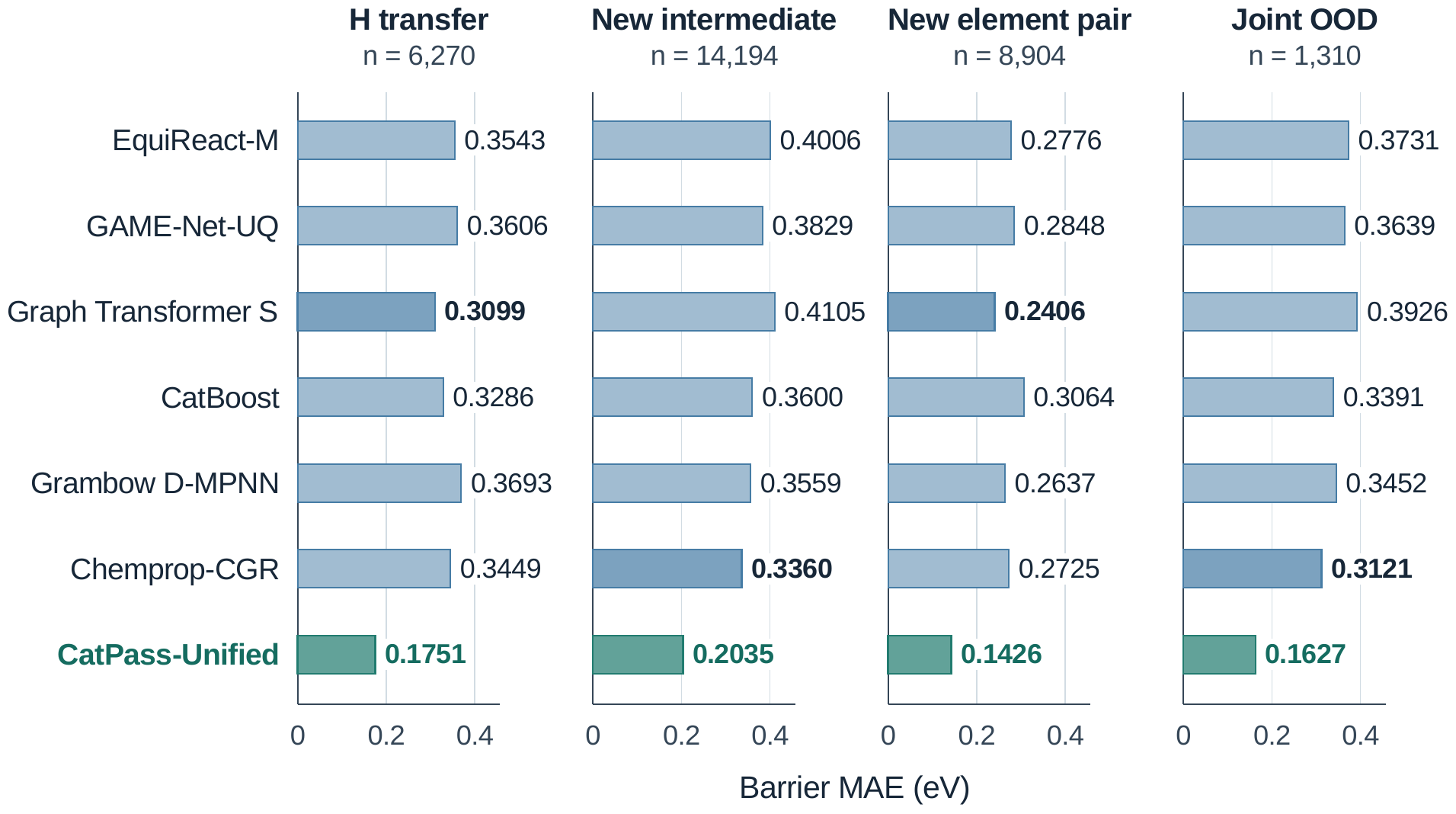}
  \caption{\textbf{Domain-level OOD barrier prediction error across four distribution-shift axes.}
  Mean absolute barrier error (eV) across H~transfer ($n=6{,}270$), New intermediate ($n=14{,}194$), New element pair ($n=8{,}904$), and Joint OOD ($n=1{,}310$). Dark blue bars highlight the best direct predictor per domain (Graph Transformer~S on H~transfer and New element pair; Chemprop-CGR on New intermediate and Joint OOD), and teal bars show CatPass-Unified, which achieves the lowest MAE in every domain (up to 47.9\% reduction on Joint OOD).}
  \label{fig:s12}
\end{figure}

Explicitly generating and refining three-dimensional transition-state coordinates before scoring on the physical potential outperforms every direct barrier predictor across both in-domain and out-of-distribution evaluations (Supplementary Figs.~\ref{fig:s10}--\ref{fig:s12} and Supplementary Table~\ref{tab:s9}). Among the six direct predictors, Graph Transformer~S achieves the lowest in-domain test error (0.2703~eV MAE, 0.1755~eV MedAE, 54.7\% $\le 0.20$~eV), closely followed by Grambow D-MPNN (0.2882~eV MAE, 0.1934~eV MedAE), whereas Chemprop-CGR generalizes best across the pooled 30,678-pathway OOD union (0.3184~eV MAE, 0.2317~eV MedAE, 44.5\% $\le 0.20$~eV), outperforming Grambow D-MPNN by 13.1~meV on OOD MAE (paired 95\% CI $[+10.0, +16.2]$~meV) while trailing it by 13.6~meV on ID MAE ($[-19.3, -8.0]$~meV).

Relative to the strongest direct predictor on each split, CatPass-Unified cuts in-domain test MAE by 35.3\% (0.2703 to 0.1748~eV; paired difference $+0.0955$~eV, 95\% CI $[0.0860, 0.1050]$~eV) and in-domain MedAE by 69.5\% (0.1755 to 0.0535~eV), while cutting pooled OOD MAE by 44.0\% (0.3184 to 0.1783~eV; paired difference $+0.1401$~eV, 95\% CI $[0.1360, 0.1443]$~eV) and pooled OOD MedAE by 69.7\% (0.2317 to 0.0703~eV). The fraction of OOD reactions predicted within 0.20~eV increases by 28.9 percentage points from 44.5\% (Chemprop-CGR) to 73.4\% (CatPass-Unified). Domain stratification (Supplementary Fig.~\ref{fig:s12}) reveals that generative-accelerated simulation delivers its steepest relative advantage under simultaneous chemical and compositional shift: CatPass-Unified reduces MAE by 43.5\% on unseen H~transfer (0.3099 to 0.1751~eV), 39.4\% on unseen dissociation intermediates (0.3360 to 0.2035~eV), 40.7\% on unseen alloy element pairs (0.2406 to 0.1426~eV), and 47.9\% on the joint OOD domain (0.3121 to 0.1627~eV). This widening OOD margin reflects a structural advantage of physics-grounded generation: direct regressors must compress highly nonlinear short-range repulsion, bond-cleavage rearrangement, and surface relaxation into a single scalar map from endpoints, whereas CatPass decouples three-dimensional saddle navigation from energy evaluation---using an $O(3)$-equivariant flow guided by online forces to place atoms in the saddle basin and delegating energetic scoring to the transferable MLIP surface.

\paragraph{Multi-regime accuracy--speed Pareto frontier.}
To place generative-accelerated simulation quantitatively between direct barrier predictors and explicit trajectory optimization on identical hardware, we timed the two leading direct predictors (Chemprop-CGR and Graph Transformer~S) on the exact 64-pathway H800 PCIe panel in identical atom-count order and batch size~16 (median of three warmed runs starting from prepared endpoint arrays and reduced cells, including periodic graph construction, feature assembly, host--device transfer, inference, and scalar barrier output), alongside the three CatPass models including final DPA4-Beta energy scoring (Supplementary Table~\ref{tab:s7}a) and explicit CI-NEB references. On this unified scored-barrier axis, the computational regimes partition into three cleanly separated tiers: (i) sub-millisecond direct barrier regressors---Chemprop-CGR (0.39~ms/path, 0.2067~eV validation MedAE, 0.3184~eV OOD MAE) and Graph Transformer~S (0.47~ms/path, 0.1760~eV validation MedAE, 0.2703~eV ID MAE)---which emit scalar estimates without 3D transition-state geometries; (ii) generative-accelerated simulation---CatPass-Fast (71.32~ms/path, 0.0901~eV validation MedAE) and CatPass-Unified (105.74~ms/path, 0.0505~eV validation MedAE, 0.0703~eV OOD MedAE; CatPass-Cascade lies closely at 106.21~ms and 0.0632~eV)---which establishes a newly occupied non-dominated Pareto operating region returning both near-CI-NEB barrier accuracy and explicit 3D geometries ready for local Hessian and IRC verification; and (iii) explicit path-optimization references---historical RTX~4090 CI-NEB production (64.34~s/path; supplementary matched-H800 CI-NEB control in Supplementary Section~S3) and cross-study DFT CI-NEB ($\approx 24$~h/path\cite{wander2025cattsunami}). Minimizing both scored-barrier latency and validation MedAE across the five predictive workflows yields four non-dominated Pareto points: Chemprop-CGR, Graph Transformer~S, CatPass-Fast, and CatPass-Unified. Within-paradigm generative Pareto projections isolating coordinate-generation latency, RMSD, barrier MedAE, and deployed parameter count across all 12 generative architectures follow in Supplementary Section~S6 (Supplementary Figs.~\ref{fig:s13}--\ref{fig:s15}).

\begin{table}[tbp]
\centering
\scriptsize
\renewcommand{\arraystretch}{1.16}
\setlength{\tabcolsep}{3.0pt}
\begin{threeparttable}
\caption{\textbf{Direct barrier-prediction baselines versus generative CatPass-Unified across ID test ($n=5{,}000$) and four-domain OOD ($n=30{,}678$).}}
\label{tab:s9}
\begin{tabularx}{\textwidth}{Y|r|rrr|rrr|rrrr}
\toprule
\multirow{2}{*}{\textbf{Model}} & \textbf{Val} & \multicolumn{3}{c|}{\textbf{ID test ($n=5{,}000$)}} & \multicolumn{3}{c|}{\textbf{Pooled OOD ($n=30{,}678$)}} & \multicolumn{4}{c}{\textbf{OOD domain MAE (eV)}} \\
 & MAE & MAE & MedAE & $\le 0.2$\,\% & MAE & MedAE & $\le 0.2$\,\% & H-tr. & Interm. & Alloy & Joint \\
\midrule
\tblbanner{12}{tblBlue}{Periodic-adapted direct barrier-prediction baselines\;\normalfont(\textit{trained on identical 198,322 paths; eV, all errors retained})} \\
EquiReact-M\cite{vangerwen20243dreact} & 0.3119 & 0.3128 & 0.2170 & 47.24 & 0.3543 & 0.2624 & 40.11 & 0.3543 & 0.4006 & 0.2776 & 0.3731 \\
GAME-Net-UQ\cite{morandi2026gamenet}\textsuperscript{,}\tnote{a} & 0.3099 & 0.3196 & 0.2235 & 46.54 & 0.3491 & 0.2563 & 40.62 & 0.3606 & 0.3829 & 0.2848 & 0.3639 \\
AE-RE CatBoost\cite{verma2026aere}\textsuperscript{,}\tnote{b} & 0.3330 & 0.3341 & 0.2531 & 40.86 & 0.3371 & 0.2590 & 40.45 & 0.3286 & 0.3600 & 0.3064 & 0.3391 \\
Graph Transformer~S\cite{ying2021graphormer}\textsuperscript{,}\tnote{c} & \textbf{0.2649} & \textbf{0.2703} & \textbf{0.1755} & \textbf{54.72} & 0.3399 & 0.2424 & 42.65 & \textbf{0.3099} & 0.4105 & \textbf{0.2406} & 0.3926 \\
Grambow D-MPNN\cite{grambow2020deep} & 0.2895 & 0.2882 & 0.1934 & 51.34 & 0.3314 & 0.2451 & 42.48 & 0.3693 & 0.3559 & 0.2637 & 0.3452 \\
Chemprop-CGR\cite{heid2022cgr} & 0.2989 & 0.3017 & 0.2057 & 48.66 & \textbf{0.3184} & \textbf{0.2317} & \textbf{44.54} & 0.3449 & \textbf{0.3360} & 0.2725 & \textbf{0.3121} \\
\midrule
\tblbanner{12}{tblMint}{Explicit transition-state generation + MLIP scoring\;\normalfont(\textit{5+5 flow evaluations, Refiner, DPA4-Beta scoring})} \\
\textbf{CatPass-Unified} & \textbf{0.1639} & \textbf{0.1748} & \textbf{0.0535} & \textbf{74.88} & \textbf{0.1783} & \textbf{0.0703} & \textbf{73.41} & \textbf{0.1751} & \textbf{0.2035} & \textbf{0.1426} & \textbf{0.1627} \\
\rowcolor{tblRowHi}
\textbf{Reduction vs.\ best direct} & \textbf{$-$38.1\%} & \textbf{$-$35.3\%} & \textbf{$-$69.5\%} & \textbf{+20.2\,pp} & \textbf{$-$44.0\%} & \textbf{$-$69.7\%} & \textbf{+28.9\,pp} & \textbf{$-$43.5\%} & \textbf{$-$39.4\%} & \textbf{$-$40.7\%} & \textbf{$-$47.9\%} \\
\bottomrule
\end{tabularx}
\begin{tablenotes}
\scriptsize
\item[a] Multi-element periodic barrier-regression adaptation of GAME-Net-UQ (260,352 params, epoch~26) without CARE species enumeration.
\item[b] CatBoost (900 depth-2 trees, learning rate 0.083) additionally receiving exact DPA4-Beta reaction energy $\Delta E_{\mathrm{rxn}}$.
\item[c] Local 6-layer, width-128 periodic Graph Transformer (1.09M params, epoch~17) with Graphormer-style directional periodic edge-distance attention biases; bold entries in the upper block denote the best direct predictor per column. Paired 2,000-resample MAE differences vs.\ CatPass-Unified are $+0.0955\,[0.0860, 0.1050]$~eV on ID (vs.\ Graph Transformer~S) and $+0.1401\,[0.1360, 0.1443]$~eV on pooled OOD (vs.\ Chemprop-CGR).
\end{tablenotes}
\end{threeparttable}
\end{table}

\clearpage\suppressfloats[t]
% =============================================================================
\section*{S6. Pareto Frontiers, Inference Optimization, Refiner Transfer, and Width Scaling}
% =============================================================================

\subsection*{6.1 Standardized H800 batch-16 latency and unique parameter-count protocol}

Practical deployment of generative transition-state models requires balancing four competing axes: amortized coordinate-generation latency, geometric fidelity (median periodic adsorbate RMSD), energetic accuracy (median absolute barrier error), and model size (unique deployed parameters). To map this multi-objective trade-off across all 12 generative models on identical hardware (Supplementary Table~\ref{tab:s1} and Supplementary Figs.~\ref{fig:s13}--\ref{fig:s15}), we timed every model at batch size~16 on a single NVIDIA H800 PCIe GPU across the exact same 64 matched validation pathways sorted by atom count (median across three warmed runs). All timings start from prepared relaxed endpoints and known endpoint energies, include online graph/feature construction, coordinate reconstruction (such as periodic L-BFGS in TS-DFM), and CatPass Refiner execution, and end at CPU coordinate output (excluding final DPA4-Beta barrier scoring and Sella so that coordinate generation is isolated cleanly; Supplementary Fig.~\ref{fig:s7} adds final energy scoring on the same 64 pathways). In Supplementary Figs.~\ref{fig:s13}--\ref{fig:s15}, marker areas scale linearly with unique deployed parameter count (including Refiner parameters and UMA-S-1.2 weights inside SaddleFlow, while excluding frozen external DPA4-Beta calculators and training-only auxiliary heads), and dashed teal curves trace the empirical Pareto frontier over all 12 periodic generative architectures evaluated under this shared protocol (complementing the broader cross-paradigm scored-barrier frontier against direct predictors and CI-NEB in Supplementary Section~S5.3).

\subsection*{6.2 Latency--error and joint accuracy Pareto frontiers}

\begin{figure}[tbp]
  \centering
  \includegraphics[width=0.84\linewidth, keepaspectratio]{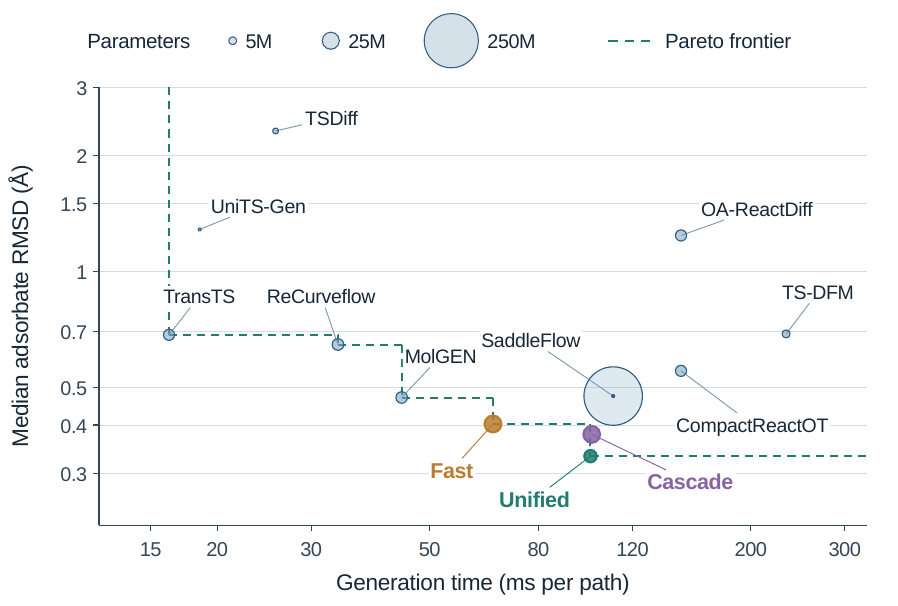}
  \caption{\textbf{Pareto frontier of coordinate-generation latency versus median structural error across 12 generative models.}
  Amortized H800 PCIe batch-16 coordinate-generation time (64 matched paths sorted by atom count; median of three warmed runs, including online features and CatPass refinement while excluding final energy scoring) versus median periodic adsorbate RMSD across 5,000 validation reactions (log--log axes). Circle area scales linearly with unique deployed parameters; the dashed teal curve marks the five non-dominated models (TransTS, ReCurveflow, MolGEN-PBC, CatPass-Fast, and CatPass-Unified).}
  \label{fig:s13}
\end{figure}

In the latency--structure plane (Supplementary Fig.~\ref{fig:s13}), five models define the non-dominated Pareto frontier spanning a 6.2-fold speed range: TransTS (16.24~ms, 0.6851~\AA{}), ReCurveflow (33.67~ms, 0.6466~\AA{}), MolGEN-PBC (44.33~ms, 0.4714~\AA{}), CatPass-Fast (65.73~ms, 0.4026~\AA{}), and CatPass-Unified (100.12~ms, 0.3323~\AA{}). Among the three CatPass models, CatPass-Fast reduces batch-16 coordinate-generation latency by 34.3\% relative to CatPass-Unified (65.73 vs.\ 100.12~ms) while maintaining 0.4026~\AA{} median RMSD, whereas CatPass-Unified pushes median structural error down by another 17.5\% to 0.3323~\AA{} with 45.5\% fewer parameters (13.26M vs.\ 24.34M).

\begin{figure}[tbp]
  \centering
  \includegraphics[width=0.84\linewidth, keepaspectratio]{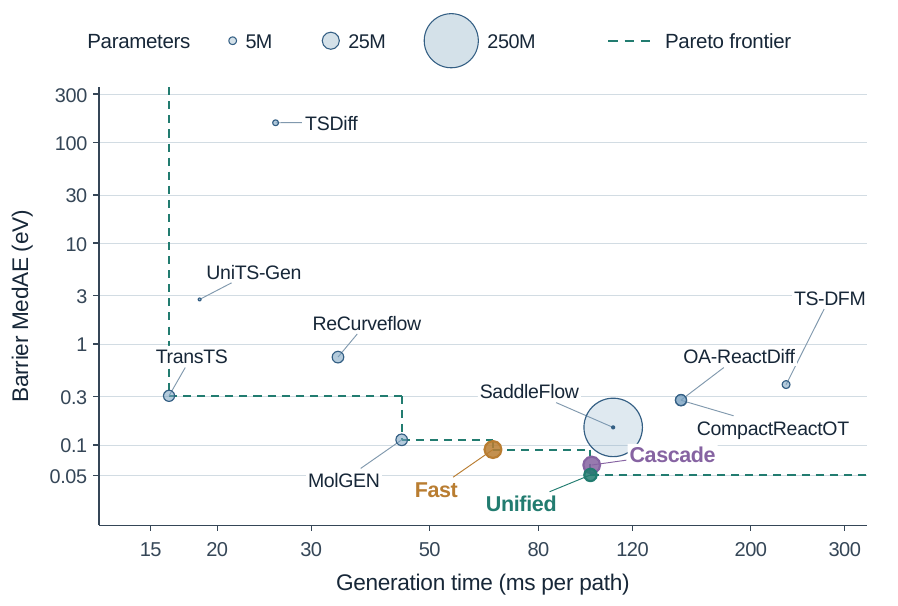}
  \caption{\textbf{Pareto frontier of coordinate-generation latency versus median barrier error across 12 generative models.}
  Same H800 batch-16 latency axis and parameter-proportional bubble scaling as Supplementary Fig.~\ref{fig:s13}, plotted against validation barrier MedAE relative to DPA4-Beta CI-NEB (log--log axes; CompactReactOT at 147.97~ms / 0.2771~eV and OA-ReactDiff at 147.95~ms / 0.2784~eV overlap closely near 148~ms). Four models lie on the empirical Pareto frontier: TransTS, MolGEN-PBC, CatPass-Fast, and CatPass-Unified.}
  \label{fig:s14}
\end{figure}

In the latency--barrier plane (Supplementary Fig.~\ref{fig:s14}), four models compose the empirical Pareto frontier: TransTS (16.24~ms, 0.3067~eV), MolGEN-PBC (44.33~ms, 0.1124~eV), CatPass-Fast (65.73~ms, 0.0901~eV), and CatPass-Unified (100.12~ms, 0.0505~eV). ReCurveflow drops off this energetic frontier because its spline trajectory yields higher barrier errors (0.7415~eV MedAE, 46 failures $>100$~eV) despite fast sampling. Notably, CatPass-Cascade (100.65~ms, 0.0632~eV, 0.3783~\AA{}, 23.93M parameters) is strictly dominated by CatPass-Unified on latency, structural accuracy, barrier accuracy, and parameter count simultaneously, demonstrating that shared-weight multi-pass recycling with path supervision outperforms two-network cascading on every practical axis.

\begin{figure}[tbp]
  \centering
  \includegraphics[width=0.84\linewidth, keepaspectratio]{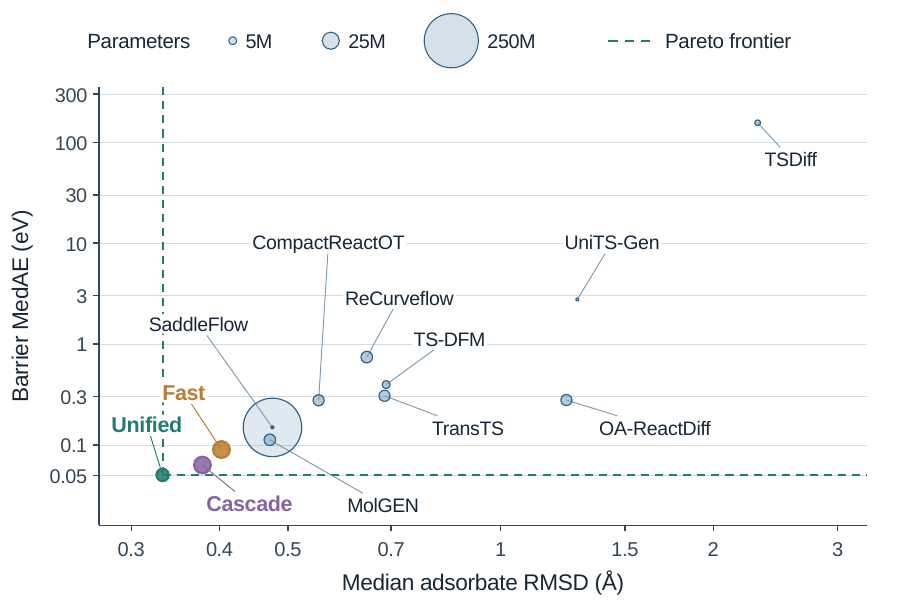}
  \caption{\textbf{Joint structural and barrier-accuracy Pareto frontier across 12 generative models.}
  Median periodic adsorbate RMSD versus median absolute barrier error across all 5,000 validation reactions (log--log axes; bubble area proportional to unique deployed parameters). CatPass-Unified (13.26M) is the unique non-dominated model on this frontier (0.3323~\AA{} median RMSD, 0.0505~eV MedAE).}
  \label{fig:s15}
\end{figure}

Projecting out runtime to inspect geometric and energetic accuracy jointly (Supplementary Fig.~\ref{fig:s15}) confirms that CatPass-Unified is the unique Pareto-optimal model across all 12 generative architectures, simultaneously attaining the lowest median adsorbate RMSD (0.3323~\AA{}) and the lowest median barrier error (0.0505~eV). Comparing marker areas highlights parameter efficiency: CatPass-Unified achieves 2.95-fold lower barrier MedAE (0.0505 vs.\ 0.1492~eV) and 30.1\% lower median adsorbate RMSD (0.3323 vs.\ 0.4754~\AA{}) than UMA-backed SaddleFlow (epoch~90) while deploying 22-fold fewer unique parameters (13.26M vs.\ 291.62M), and cuts barrier MedAE by 55.1\% relative to similarly sized MolGEN-PBC (11.63M) at the cost of online MLIP force queries during recycling and refinement.

\FloatBarrier
\subsection*{6.3 Full 5,000-reaction validation timing and lossless inference optimization}

\begin{figure}[tbp]
  \centering
  \includegraphics[width=0.60\linewidth, keepaspectratio]{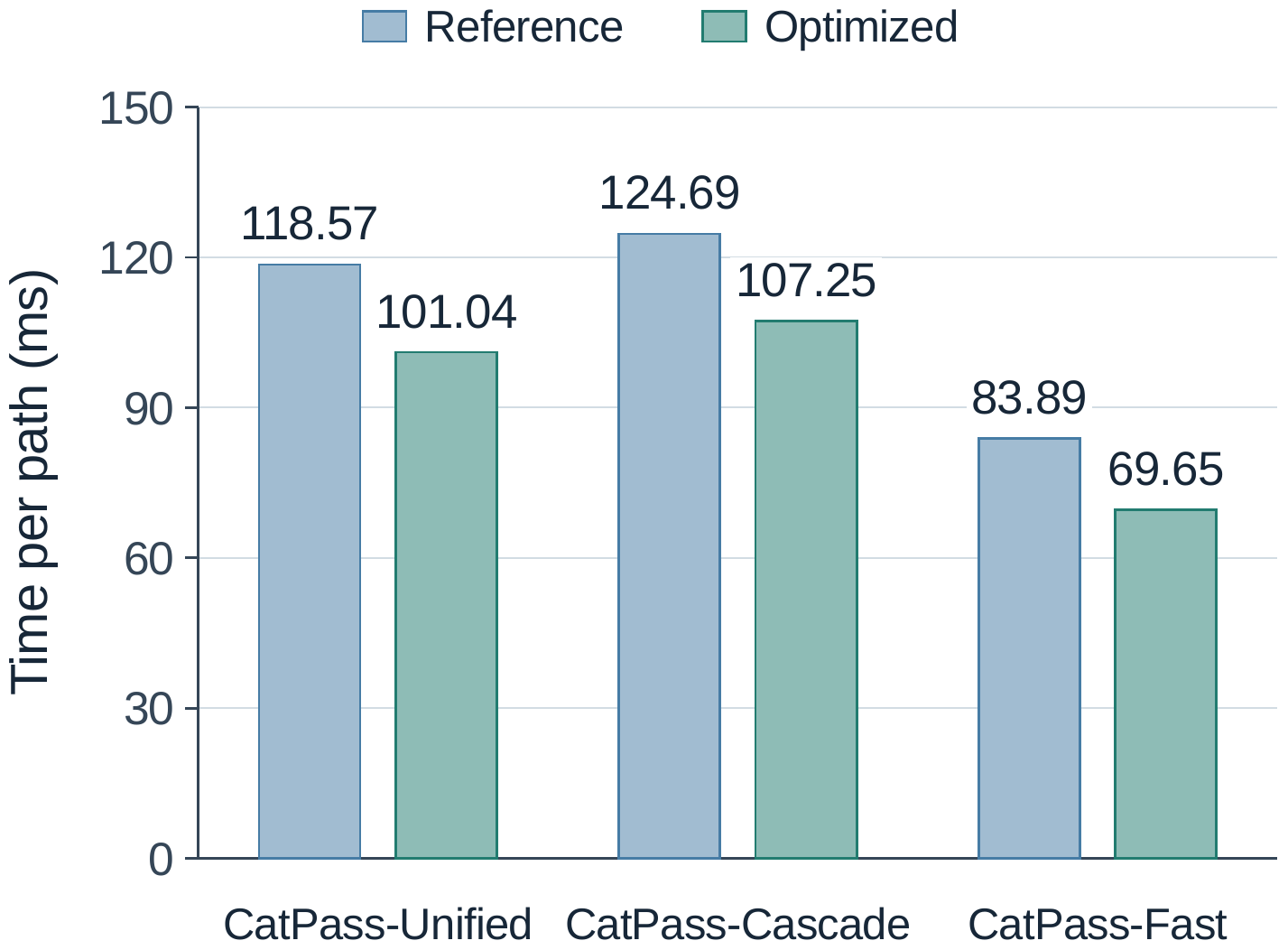}
  \caption{\textbf{End-to-end barrier-prediction latency across all 5,000 validation reactions before and after inference optimization.}
  Amortized milliseconds per reaction on one H800 PCIe GPU at batch size~16 (including online features, generation, refinement, and final DPA4-Beta energy scoring) comparing the reference implementation against atom-count packing, descriptor reuse, and energy-only final scoring. MAE shifts remain $<10^{-6}$~eV with unchanged $\le 0.20$~eV hit rates for all three models (distinct from the 64-path production benchmark in Supplementary Fig.~\ref{fig:s7}).}
  \label{fig:s16}
\end{figure}

To verify throughput and numerical fidelity at full screening scale independently of the 64-pathway production comparison, we benchmarked all three CatPass models across all 5,000 validation reactions on one NVIDIA H800 PCIe GPU at batch size~16 before and after three weight-preserving runtime optimizations: atom-count sorted packing with dummy-atom padding, single-pass reuse of DPA4 atomic descriptors from the fitting layer, and energy-only final DPA4-Beta barrier readout preserving exact short-range repulsion and atom masks (Supplementary Fig.~\ref{fig:s16} and Supplementary Table~\ref{tab:s10}a). End-to-end barrier-prediction latency drops from 118.57 to 101.04~ms per reaction for CatPass-Unified ($1.17\times$ faster; coordinate generation 95.45~ms), from 124.69 to 107.25~ms for CatPass-Cascade ($1.16\times$), and from 83.89 to 69.65~ms for CatPass-Fast ($1.20\times$). Across all three variants, absolute MAE shifts remain below $10^{-6}$~eV (99th-percentile single-path energy difference $\le 0.11$~meV, maximum 8.05~meV) while preserving identical $\le 0.20$~eV hit rates. Because this 5,000-reaction benchmark uses a different reaction pool from the 64 matched production paths, 101.04~ms is reported separately and is not divided into the 64-path CI-NEB denominator.

\subsection*{6.4 Zero-shot frozen Refiner transfer to external MolGEN-PBC candidates}

\begin{figure}[tbp]
  \centering
  \includegraphics[width=0.70\linewidth, keepaspectratio]{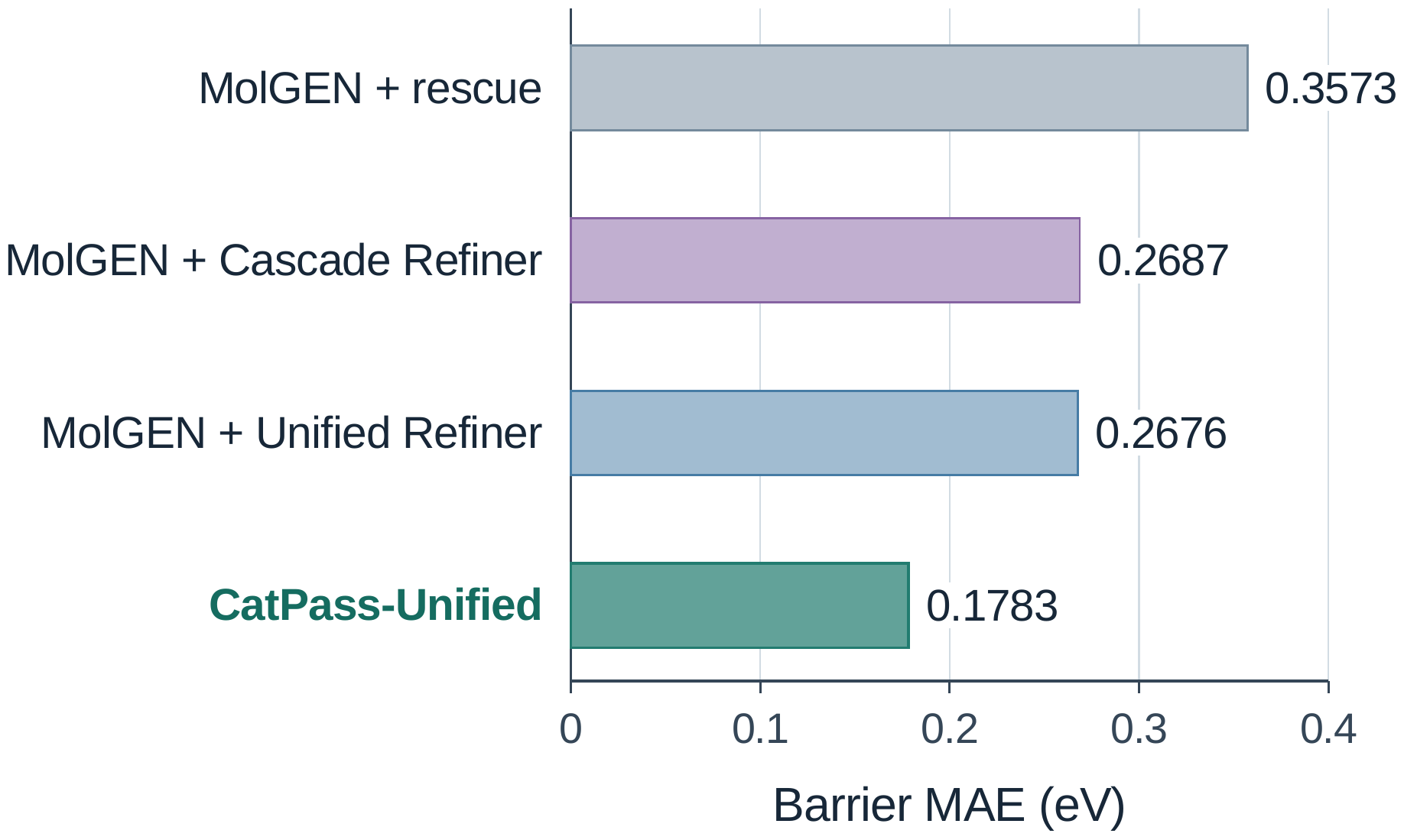}
  \caption{\textbf{Zero-shot transfer of frozen CatPass Refiners to MolGEN-PBC candidates across 30,678 OOD reactions.}
  Pooled four-domain OOD barrier MAE (eV, all pathways retained) starting from identical MolGEN-PBC (epoch~100) geometries after rescuing two extreme short-contact OOD structures, comparing zero-shot application of frozen Cascade and Unified Refiners (no retraining) against full CatPass-Unified (33.4\% lower OOD MAE with the identical frozen Refiner).}
  \label{fig:s17}
\end{figure}

To test whether our distilled polar-vector Refiner generalizes zero-shot to transition-state candidates produced by an external generative backbone---and to separate generator quality from Refiner quality---we applied the frozen CatPass-Cascade (width~128) and CatPass-Unified (width~256) Refiners directly to completed MolGEN-PBC (epoch~100) outputs without any retraining, using identical starting candidates and midpoint reference $Q = M$ across validation ($n=5{,}000$), held-out ID test ($n=5{,}000$, 1 short-contact rescue), and all four OOD domains ($n=30{,}678$, 2 short-contact rescues; Supplementary Fig.~\ref{fig:s17} and Supplementary Table~\ref{tab:s10}b). On validation, the frozen Unified Refiner cuts MolGEN-PBC MAE by 22.8\% ($0.3188 \to 0.2462$~eV, improving 3,613/5,000 paths) and MedAE from 0.1124 to 0.0845~eV (lifting $\le 0.20$~eV hit rate from 63.0\% to 68.1\%). Across all 30,678 OOD reactions, applying the frozen Cascade or Unified Refiner cuts MolGEN-PBC MAE (after rescuing two short-contact structures) from 0.3573~eV to 0.2687~eV and 0.2676~eV ($-25.1\%$), respectively, and lowers MedAE from 0.1672 to 0.1220~eV. Crucially, even when both generators share the exact same frozen Unified Refiner, CatPass-Unified still achieves 33.4\% lower OOD MAE (0.1783 vs.\ 0.2676~eV) and 42.4\% lower OOD MedAE (0.0703 vs.\ 0.1220~eV), confirming that force-guided multi-pass generation and Refiner distillation provide distinct, complementary accuracy gains.

\subsection*{6.5 Refiner width scaling ablation (widths 128, 256, and 512)}

\begin{figure}[tbp]
  \centering
  \includegraphics[width=0.84\linewidth, keepaspectratio]{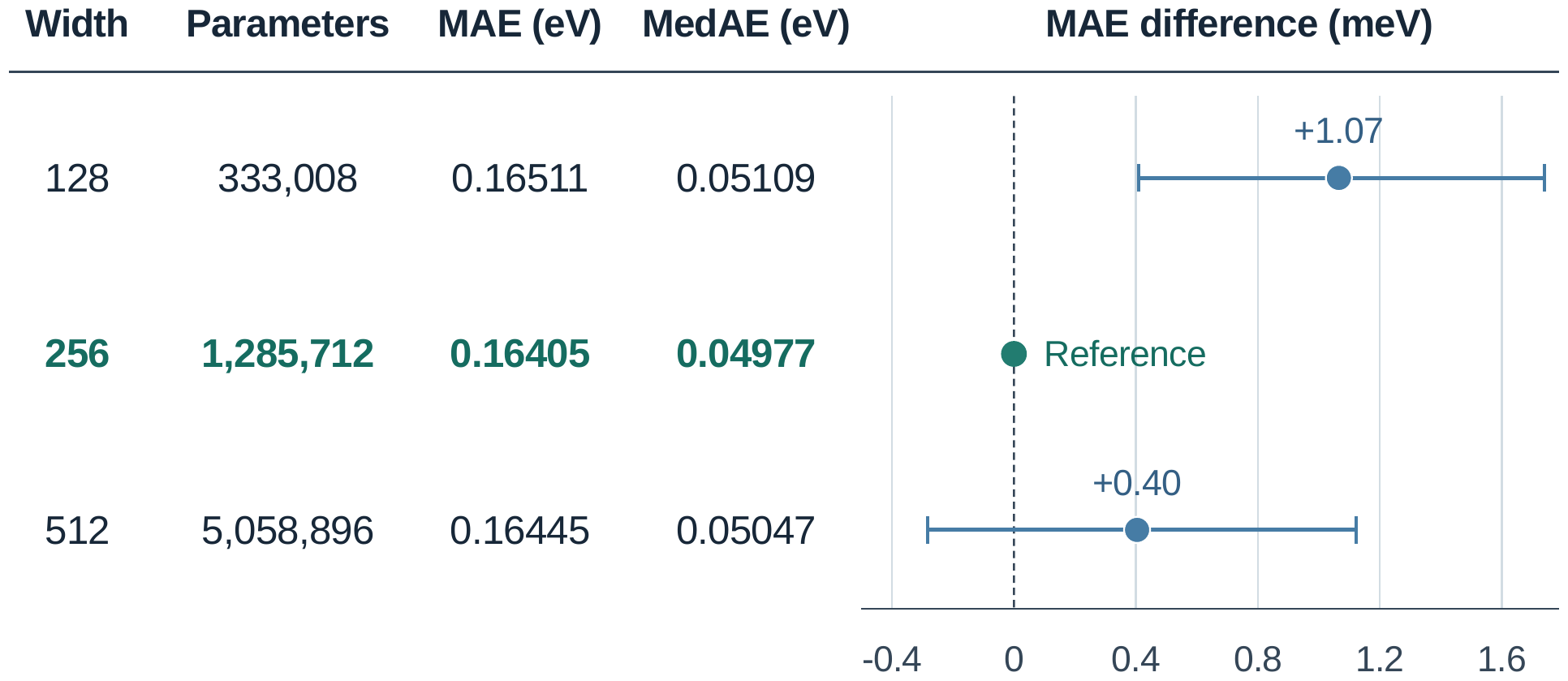}
  \caption{\textbf{Refiner width scaling ablation on 5,000 validation reactions (widths 128, 256, and 512).}
  Matched five-epoch Refiner checkpoints trained from the identical frozen epoch-32 generator, reporting Refiner-only parameter count, validation MAE and MedAE, and paired 95\% material-cluster confidence intervals for MAE differences relative to the deployed width-256 architecture (positive values indicate higher error).}
  \label{fig:s18}
\end{figure}

Finally, to validate the deployed width-256 Refiner capacity against smaller and larger alternatives under strictly matched training conditions, we trained three $E(3)$ polar-vector Refiners at widths 128 (333,008 parameters), 256 (1,285,712 parameters), and 512 (5,058,896 parameters) for five identical epochs from the same frozen epoch-32 shared generator (Supplementary Fig.~\ref{fig:s18} and Supplementary Table~\ref{tab:s10}c). Paired 3,000-resample material-cluster contrasts relative to width~256 (0.16405~eV MAE, 0.04977~eV MedAE, 76.84\% $\le 0.20$~eV) show that width~128 incurs a statistically significant $+1.07$~meV MAE penalty (95\% CI $[+0.41, +1.74]$~meV; 0.16511~eV MAE), whereas quadrupling Refiner parameters to width~512 produces a $+0.40$~meV difference whose 95\% CI ($[-0.28, +1.12]$~meV) spans zero (0.16445~eV MAE, 0.05047~eV MedAE). Width~256 therefore captures the full Refiner accuracy at 1.29M parameters (deployed CatPass-Unified uses the original epoch-4 width-256 checkpoint).

\begin{table}[tbp]
\centering
\scriptsize
\renewcommand{\arraystretch}{1.16}
\setlength{\tabcolsep}{4pt}
\begin{threeparttable}
\caption{\textbf{Summary metrics for full-validation inference optimization (Fig.~\ref{fig:s16}), zero-shot Refiner transfer (Fig.~\ref{fig:s17}), and Refiner width scaling (Fig.~\ref{fig:s18}).}}
\label{tab:s10}
\begin{tabularx}{\textwidth}{Y|rrrrrr}
\toprule
\textbf{a.\ Full 5,000-path validation timing (H800, batch 16)} & \textbf{Ref.\ ms} & \textbf{Opt.\ ms} & \textbf{Speedup} & \textbf{$|\Delta\mathrm{MAE}|$ (eV)} & \textbf{P99 $|\Delta E|$} & \textbf{Max $|\Delta E|$} \\
\midrule
\tblbanner{7}{tblBlue}{Weight-preserving optimization (packing + descriptor reuse + energy-only readout)\;\normalfont(\textit{identical $\le 0.2$~eV hit rates})} \\
\rowcolor{tblRowHi}
\textbf{CatPass-Unified} (coord.\ 95.45~ms) & 118.57 & \textbf{101.04} & 1.17$\times$ & $5.9\times 10^{-7}$ & 0.10~meV & 8.05~meV \\
CatPass-Cascade (coord.\ 101.65~ms) & 124.69 & 107.25 & 1.16$\times$ & $7.1\times 10^{-7}$ & 0.10~meV & 4.09~meV \\
CatPass-Fast (coord.\ 64.03~ms) & 83.89 & \textbf{69.65} & 1.20$\times$ & $1.5\times 10^{-7}$ & 0.11~meV & 1.06~meV \\
\bottomrule
\end{tabularx}
\vspace{4pt}
\begin{tabularx}{\textwidth}{Y|rr|rr|rrr}
\toprule
\multirow{2}{*}{\textbf{b.\ Zero-shot Refiner transfer to MolGEN-PBC}} & \multicolumn{2}{c|}{\textbf{Val ($n=5{,}000$)}} & \multicolumn{2}{c|}{\textbf{ID test ($n=5{,}000$)\tnote{a}}} & \multicolumn{3}{c}{\textbf{Pooled OOD ($n=30{,}678$)\tnote{a}}} \\
 & MAE & MedAE & MAE & MedAE & MAE & MedAE & $\le 0.2$\,\% \\
\midrule
\tblbanner{8}{tblCream}{Identical MolGEN-PBC (E100) starting structures; frozen Refiners without retraining\;\normalfont(\textit{eV})} \\
MolGEN after geometry rescue & 0.3188 & 0.1124 & 0.3268 & 0.1141 & 0.3573 & 0.1672 & 54.60 \\
MolGEN + frozen Cascade Refiner & 0.2472 & 0.0871 & 0.2480 & 0.0837 & 0.2687 & 0.1249 & 62.07 \\
MolGEN + frozen Unified Refiner & 0.2462 & 0.0845 & 0.2477 & 0.0832 & 0.2676 & 0.1220 & 62.41 \\
\rowcolor{tblRowHi}
\textbf{CatPass-Unified (same Unified Refiner)} & \textbf{0.1639} & \textbf{0.0505} & \textbf{0.1748} & \textbf{0.0535} & \textbf{0.1783} & \textbf{0.0703} & \textbf{73.41} \\
\bottomrule
\end{tabularx}
\vspace{4pt}
\begin{tabularx}{\textwidth}{Y|r|rrrr|c}
\toprule
\textbf{c.\ Refiner width (epoch 5)} & \textbf{Params} & \textbf{MAE (eV)} & \textbf{MedAE (eV)} & \textbf{$\le 0.2$\,\%} & \textbf{RMSD (\AA{})} & \textbf{$\Delta$MAE vs.\ 256 [95\% CI] (meV)} \\
\midrule
\tblbanner{7}{tblMint}{Matched 5-epoch Refiner capacity sweep from frozen epoch-32 generator\;\normalfont(\textit{n = 5,000 validation paths})} \\
Width 128 & 333,008 & 0.16511 & 0.05109 & 76.62 & 0.5527 & $+1.07\,[+0.41, +1.74]$ \\
\rowcolor{tblRowHi}
\textbf{Width 256 (deployed width)} & \textbf{1,285,712} & \textbf{0.16405} & \textbf{0.04977} & \textbf{76.84} & \textbf{0.5523} & \textbf{Reference} \\
Width 512 & 5,058,896 & 0.16445 & 0.05047 & 76.60 & 0.5524 & $+0.40\,[-0.28, +1.12]$ \\
\bottomrule
\end{tabularx}
\begin{tablenotes}
\scriptsize
\item[a] Short-contact geometry rescue corrected 1 held-out ID test structure and 2 OOD structures (0 on validation) prior to frozen Refiner evaluation; all pathways are retained. Panel~c reports matched epoch-5 checkpoints across all widths (deployed CatPass-Unified uses the epoch-4 width-256 checkpoint selected by minimum validation MAE; see Supplementary Table~\ref{tab:s3}).
\end{tablenotes}
\end{threeparttable}
\end{table}

\clearpage\suppressfloats[t]
% =============================================================================
\section*{S7. Complete 14-Step Literature DFT Benchmark Census}
% =============================================================================

\subsection*{7.1 Exhaustive evaluation protocol and Fig.~8a,b display criteria}

To eliminate any selection bias in the elementary-step literature benchmarks shown in Fig.~\ref{fig:chemistry}a,b, Supplementary Table~\ref{tab:s11} reports all 14 elementary surface-reaction steps that could be matched to CatPass-239k reaction templates across the two reference alloy-catalysis studies: seven steps over five L1$_2$ \ce{Pt3M}(111) intermetallics ($M = \text{Nb, Ta, Ti, Zr, Hf}$; 500~K DFT activation free energies $G^\ddagger$ from Akpe et~al.\cite{akpe2025pt3m}, SI Tables~S5--S9) and seven steps over four ordered \ce{Pt-Sn} surface-alloy models (\ce{Pt3Sn/Pt(100)}, \ce{Pt2Sn/Pt(211)}, \ce{Pt3Sn/Pt(111)}, and \ce{PtSn/Pt(100)}; 792~K BEEF-vdW DFT $G^\ddagger$ from Fricke et~al.\cite{fricke2023ptsn}, SI Tables~S.5--S.6). All 14 steps were evaluated zero-shot using identical frozen CatPass-Unified weights (built-in Refiner, zero Sella optimization, zero weight calibration on literature barriers, all predictions and negative-$\rho$ cases retained).

For every surface and step, endpoints were relaxed on frozen DPA4-Beta ($\le 80$ L-BFGS steps, maximum residual force $\le 0.08$~eV~\AA{}$^{-1}$; 12 initial geometries per \ce{Pt3M} surface, 8 local product starts per \ce{Pt-Sn} surface built from the authors' reactant slabs without accessing literature TS coordinates). Each surface was scored by $\min E_{\mathrm{DPA4}}(Y) - \min E_{\mathrm{DPA4}}(R)$ across qualifying geometries and compared against two endpoint controls: thermodynamic reaction energy ($\Delta E_{\mathrm{rxn}} = \min E_{\mathrm{DPA4}}(P) - \min E_{\mathrm{DPA4}}(R)$) and a template-specific order-invariant ExtraTrees regressor trained on CatPass-239k endpoint descriptors. To complement these small-sample literature panels ($n = 4\text{--}5$), Supplementary Table~\ref{tab:s11} also reports CatPass-Unified versus $\Delta E_{\mathrm{rxn}}$ on the matched all-metal CatPass-239k Test-ID cohorts ($n = 14\text{--}67$ alloys per step) for the exact same 14 reaction templates. The two Main Text display cases (W2 in Fig.~\ref{fig:chemistry}a and R126 in Fig.~\ref{fig:chemistry}b) are the two steps among all 14 that jointly satisfy three display criteria: exact literature Top-1 and 3/3 Top-3 recovery, at least 30 all-metal alloys in the matched Test-ID cohort, and exact 1--2--3 Test-ID ordering.

\subsection*{7.2 Complete 14-step results}

Across all 14 literature reaction steps (equal-weight mean; Supplementary Table~\ref{tab:s11}), frozen CatPass-Unified achieves a mean Spearman rank correlation of $\rho = 0.572$ (0.247~eV MAE against 500--792~K DFT $G^\ddagger$, 8/14 Top-1 accuracy, 35.5/42 Top-3 hits), exceeding both thermodynamic reaction energy ($\rho = 0.443$, 8/14 Top-1, 35.5/42 Top-3) and endpoint-feature trees ($\rho = 0.300$). Individual small-sample literature steps show expected variance from thermal free-energy corrections, functional differences (DPA4-Beta OC20M vs.\ PBE/BEEF-vdW), and endpoint reconstruction (including negative or near-zero $\rho$ on S60, S70, and R108). Across the larger matched all-metal CatPass-239k Test-ID cohorts for the identical 14 templates, CatPass-Unified maintains a mean $\rho = 0.897$ and recovers 31/42 Top-3 alloys (73.8\%), compared with $\rho = 0.732$ and 14/42 (33.3\%) for $\Delta E_{\mathrm{rxn}}$.

\begin{table}[tbp]
\centering
\scriptsize
\renewcommand{\arraystretch}{1.16}
\setlength{\tabcolsep}{3.0pt}
\begin{threeparttable}
\caption{\textbf{Complete zero-shot evaluation across all 14 matched literature DFT reaction steps (Akpe et~al.\ and Fricke et~al.) and corresponding all-metal CatPass-239k Test-ID cohorts.}}
\label{tab:s11}
\begin{tabularx}{\textwidth}{lY|r|rrrr|rr|rrr}
\toprule
\multirow{2}{*}{\textbf{Step}} & \multirow{2}{*}{\textbf{Elementary reaction}} & \multirow{2}{*}{\textbf{$n$}} & \multicolumn{4}{c|}{\textbf{Literature DFT (CatPass-Unified)\tnote{a}}} & \multicolumn{2}{c|}{\textbf{Lit.\ controls ($\rho$)}} & \multicolumn{3}{c}{\textbf{Matched Test-ID (metal)\tnote{b}}} \\
 & & & $\rho$ & Top-1\tnote{c} & Top-3 & MAE (eV) & $\Delta E_{\mathrm{rxn}}$ & Tree & $n_{\mathrm{ID}}$ & $\rho_{\mathrm{Uni}}$ / $\rho_{\Delta E}$ & Top-3 \\
\midrule
\tblbanner{12}{tblMint}{a.\ \ce{Pt3M}(111) intermetallics ($M = \text{Nb, Ta, Ti, Zr, Hf}$; Akpe et~al.\cite{akpe2025pt3m}, SI Tables~S5--S9, 500~K DFT $G^\ddagger$)} \\
\rowcolor{tblRowHi}
\textbf{W2}\tnote{d} & \textbf{\ce{OH^* -> O^* + H^*}} & \textbf{5} & \textbf{+1.00} & \textbf{1} & \textbf{3/3} & \textbf{0.089} & +1.00 & +0.70 & 56 & \textbf{0.947} / 0.824 & \textbf{3/3} \\
Hp & \ce{H^* + H^* -> H2^*} & 5 & +1.00 & 1 & 3/3 & 0.300 & +0.90 & +1.00 & 16 & 0.921 / 0.947 & 3/3 \\
S68 & \ce{CH2O^* -> CHO^* + H^*} & 5 & +0.90 & 1 & 2/3 & 0.231 & +0.70 & +0.80 & 32 & 0.696 / 0.547 & 1/3 \\
S58 & \ce{CHOCHO^* -> CHO^* + CHO^*} & 5 & +0.60 & 3 & 3/3 & 0.271 & $-$0.10 & $-$0.90 & 14 & 0.701 / 0.886 & 2/3 \\
S62 & \ce{COCHO^* -> CO^* + CHO^*} & 5 & +0.60 & 1 & 2/3 & 0.336 & +0.70 & $-$0.50 & 31 & 0.862 / 0.453 & 2/3 \\
S60 & \ce{COCOH^* -> COH^* + CO^*} & 5 & $-$0.10 & 2 & 2/3 & 0.585 & $-$0.40 & $-$0.40 & 47 & 0.888 / 0.742 & 2/3 \\
S70 & \ce{CHO^* -> CO^* + H^*} & 5 & $-$0.10 & 2 & 1/3 & 0.282 & +0.30 & $-$0.20 & 42 & 0.935 / 0.556 & 2/3 \\
\textit{Mean (7)} & \textit{\ce{Pt3M}(111) equal-weight mean} & \textit{5} & \textbf{+0.557} & \textit{4/7} & \textit{16.0/21} & \textit{0.299} & \textit{+0.443} & \textit{+0.071} & \textit{34} & \textit{0.850 / 0.708} & \textit{15/21} \\
\midrule
\tblbanner{12}{tblBlue}{b.\ \ce{Pt-Sn} surface-alloy models (4 surfaces; Fricke et~al.\cite{fricke2023ptsn}, SI Tables~S.5--S.6, 792~K BEEF-vdW DFT $G^\ddagger$)} \\
R121 & \ce{CHCH2^* -> CH^* + CH2^*} & 4 & +1.00 & 1 & 3/3 & 0.273 & +0.80 & +1.00 & 46 & 0.937 / 0.765 & 2/3 \\
\rowcolor{tblRowHi}
\textbf{R126}\tnote{d} & \textbf{\ce{CHCH^* -> CH^* + CH^*}} & \textbf{4} & \textbf{+0.80} & \textbf{1} & \textbf{3/3} & \textbf{0.236} & +0.20 & +0.20 & 35 & \textbf{0.955} / 0.788 & \textbf{3/3} \\
R106 & \ce{CH3^* -> CH2^* + H^*} & 4 & +0.80 & 1 & 3/3 & 0.194 & +0.80 & +0.80 & 59 & 0.922 / 0.690 & 2/3 \\
R107 & \ce{CH2^* -> CH^* + H^*} & 4 & +0.80 & 1 & 2/3 & 0.190 & +0.80 & +0.80 & 50 & 0.964 / 0.779 & 2/3 \\
R125 & \ce{CCH2^* -> CCH^* + H^*} & 4 & +0.40 & 2 & 3/3 & 0.160 & +0.20 & +0.40 & 50 & 0.953 / 0.701 & 2/3 \\
R130 & \ce{CC^* -> C^* + C^*} & 4 & +0.20 & 3 & 3/3 & 0.175 & +0.20 & +0.40 & 48 & 0.904 / 0.745 & 2/3 \\
R108\tnote{e} & \ce{CH^* -> C^* + H^*} & 4 & +0.11 & 2 & 2--3/3 & 0.138 & +0.11 & +0.11 & 67 & 0.977 / 0.832 & 3/3 \\
\textit{Mean (7)} & \textit{\ce{Pt-Sn} equal-weight mean} & \textit{4} & \textbf{+0.586} & \textit{4/7} & \textit{19.5/21} & \textit{0.195} & \textit{+0.444} & \textit{+0.529} & \textit{51} & \textit{0.945 / 0.757} & \textit{16/21} \\
\midrule
\rowcolor{tblRowHi}
\textbf{All 14} & \textbf{Equal-weight mean / total (14 steps)} & -- & \textbf{+0.572} & \textbf{8/14} & \textbf{35.5/42} & \textbf{0.247} & +0.443 & +0.300 & -- & \textbf{0.897} / 0.732 & \textbf{31/42}\tnote{f} \\
\bottomrule
\end{tabularx}
\begin{tablenotes}
\scriptsize
\item[a] Frozen CatPass-Unified (built-in Refiner, zero Sella optimization) reporting electronic potential-energy barriers against published 500~K (\ce{Pt3M}) or 792~K (\ce{Pt-Sn}) DFT activation free energies $G^\ddagger$; all Spearman $\rho$ assign average ranks to ties.
\item[b] Matched all-metal CatPass-239k Test-ID subsets (excluding non-metal host slabs) for the identical 14 reaction templates: $n_{\mathrm{ID}}$ distinct materials, CatPass-Unified vs.\ $\Delta E_{\mathrm{rxn}}$ Spearman $\rho$, and CatPass-Unified Top-3 recovery.
\item[c] Predicted rank assigned by CatPass-Unified to the literature lowest-barrier catalyst (1 indicates exact Top-1 match; summary rows list Top-1 match count).
\item[d] Highlighted rows mark the two steps displayed in Fig.~\ref{fig:chemistry}a,b (jointly satisfying literature Top-1 and 3/3 Top-3 recovery, $n_{\mathrm{ID}} \ge 30$, and exact 1--2--3 Test-ID ordering). Note that the dedicated DPA4-relaxed 12-site W2 evaluation plotted in Fig.~\ref{fig:chemistry}a gives 0.074~eV MAE (identical $\rho = 1.00$ and 3/3 Top-3), while the uniform 14-step protocol here gives 0.089~eV MAE.
\item[e] In Fricke et~al., ranks~3 and~4 are tied on R108, yielding 2--3/3 (expected 2.5/3) Top-3 hits.
\item[f] Across all 14 matched Test-ID cohorts, $\Delta E_{\mathrm{rxn}}$ recovers 14/42 Top-3 alloys versus 31/42 for CatPass-Unified.
\end{tablenotes}
\end{threeparttable}
\end{table}

\end{document}